\documentclass[%
 reprint, 
 amsmath,amssymb,
 aps, physrev,
]{revtex4-2}

\usepackage{graphicx}% Include figure files
\usepackage{dcolumn}% Align table columns on decimal point
\usepackage{bm}% bold math
\newcommand{\vq}{\mathbf}
\newcommand{\gprime}{\Gamma^\prime}

\newcommand{\B}{\textrm{B}}
\newcommand{\D}{\textrm{D}}
\newcommand{\M}{\textrm{M}}
\newcommand{\eq}{\textrm{eq}}
\begin{document}

\preprint{APS/123-QED}

\title{\textbf{A kinetic theory of plasmas with memory} 
}% 

\author{Jarett LeVan}
\email{Contact author: jarettl@umich.edu}

\author{Scott D. Baalrud}%
\affiliation{%
 Applied Physics, University of Michigan, Ann Arbor, Michigan 48109, USA
}%
\affiliation{
 Nuclear Engineering \& Radiological Sciences, University of Michigan, Ann Arbor, Michigan 48109, USA
}%

\

\date{\today}% It is always \today, today,

\begin{abstract}  
Conventional plasma kinetic theories approximate collisions as instantaneous and therefore neglect memory associated with the finite duration of microscopic interactions. This approximation breaks down in moderately coupled and strongly magnetized plasmas. In this work, we derive a kinetic equation from the BBGKY hierarchy that retains memory effects, treats moderate coupling through equilibrium spatial correlations, and accounts for strong magnetization by including the magnetic field in the collisional dynamics. The resulting collision operator enables the direct, parameter-free calculation of time correlation functions. Quantitative agreement is demonstrated with experimental measurements of the velocity autocorrelation function in ultracold neutral plasmas, as well as molecular dynamics simulations of cross-field diffusion in a strongly magnetized plasma and electrical conductivity in a two-component plasma. Notably, it is shown that for strongly magnetized plasmas, finite-duration collision dynamics influence cross-field transport even in the static (zero-frequency) limit. This theory provides a microscopic framework for studying correlations in extreme plasmas beyond the conventional scale-separation assumptions.
%A kinetic equation that retains memory effects is derived from the BBGKY hierarchy and used to calculate equilibrium time correlation functions in plasmas. Emphasis is placed on strongly coupled and strongly magnetized plasmas, where these correlation functions exhibit nontrivial behavior associated with memory. Strong coupling is modeled by retaining static correlations in the BBGKY hierarchy. Strong magnetization is modeled by including the magnetic field self-consistently in the collision operator. Results are benchmarked against experimental measurements of self-diffusion in an ultracold plasma, as well as molecular dynamics simulations of electrical conductivity in moderately coupled plasmas, and cross field diffusion in strongly magnetized plasmas. Good agreement is obtained in all cases. Beyond providing a practical tool for studying high-frequency phenomena in plasmas, the model offers insights into the dynamical effects that govern strong coupling. It also enables the calculation of cross-field transport coefficients in strongly magnetized plasmas that are influenced by memory effects even in the low-frequency limit.
\end{abstract}

\maketitle

%\tableofcontents

\section{Introduction}
The microscopic dynamics of a classical plasma are described exactly by the Liouville equation for the phase-space probability density ($N$-particle distribution function) $f^{[N]}$, given by~\cite{hansen-mcdonald}
\begin{equation}
    \frac{\partial f^{[N]}(\bm \Gamma^N;t)}{\partial t} = -i \mathcal{L}f^{[N]}(\bm \Gamma^N;t),
\end{equation}
where $\bm \Gamma^N = (\vq r_1,\dots \vq r_N,\vq p_1,\dots ,\vq p_N)$ denotes the full $6N$-dimensional phase space coordinate and $\mathcal{L}$ is the Liouville operator. Although exact, this equation is computationally intractable for macroscopic systems due to its high dimensionality. Practical kinetic theories therefore rely on reduced descriptions in terms of the one-particle distribution function. For small perturbations about a spatially homogeneous equilibrium, it obeys a formally exact linear kinetic equation of form~\footnote{
This equation is only exact for a one-body additive initial perturbation. It can be derived using projection operator techniques, see e.g. Refs.~\cite{nakajima-1958} and ~\cite{zwanzig-1960}, or directly from the BBGKY hierarchy. The first to study in detail a classical kinetic equation of this form appears to be Akcasu and Duderstadt~\cite{akcasu-duderstadt-1969}.}
\begin{equation}
    \left(\frac{\partial}{\partial t} + i \mathcal{L}_{\vq k}^{(1)} \right)f_{\vq k}(\vq p;t) = \int _0^tds [{\Lambda}_{\vq k}(t-s) f_{\vq k }(s)](\vq p)
\end{equation}
where $\vq k$ is the wavevector conjugate to spatial coordinate $\vq r$, $i \mathcal{L}_{\vq k}^{(1)}$ is a one-particle operator accounting for free-streaming and mean-field effects,  and $\Lambda_{\vq k}(t)$ is the memory operator. The dependence of the one-particle distribution function's evolution on its previous values, as expressed by the time convolution integral, is a generic feature of reduced descriptions in nonequilibrium statistical mechanics commonly referred to as \textit{memory}~\cite{zwanzig-text}.

Standard plasma kinetic theories, such as the Landau, Boltzmann, and Lenard-Balescu equations, are memoryless. Although memory emerges naturally in the derivation of these kinetic equations from the Liouville equation~\cite{balescu-text}, a Markovian limit is usually invoked. This amounts, in essence, to approximating the time-dependence of $\Lambda_{\vq k}(t)$ as $\delta(t)$. It is valid so long as the timescale over which $\Lambda_{\vq k}(t)$ significantly influences $f_{\vq k}$, which we call the correlation time $\tau_{\mathrm{corr}}$, is fast compared to the timescale over which the distribution function changes $\tau_{\mathrm{kin}}$.

There are, however, many important plasma regimes where this separation of timescales breaks down. One example is the moderately coupled regime, where the Coulomb coupling parameter 
\begin{equation}
    \Gamma \equiv \frac{q^2}{4\pi \epsilon_0 ak_\B T} 
\end{equation}
approaches order unity ($0.1 \lesssim \Gamma \lesssim 1$). Here $q$ is the electric charge, $\epsilon_0$ is the permittivity of free space, $a\equiv (3/4\pi n)^{1/3}$ is the average inter-particle spacing at density $n$, $k_\B$ is Boltzmann's constant, and $T$ is the temperature. Because the correlation time scales with the inverse plasma frequency $\tau_{\mathrm{corr}} \sim \omega_p^{-1}$ and the kinetic time scales like $\tau_{\mathrm{kin}} \sim \omega_p^{-1} \Gamma^{-3/2}$ (neglecting logarithmic factors), it is clear that the two timescales merge as $\Gamma$ approaches order unity. Moderately coupled plasmas arise naturally in a variety of dense astrophysical objects~\cite{chabrier-2006}, as well as in laboratory settings such as inertial confinement fusion implosions~\cite{lindl-2004} and ultracold neutral plasmas~\cite{lyon-2017}. 

Memory effects are also important, even at weak coupling ($\Gamma \ll 1$), in strongly magnetized plasmas, which satisfy~\cite{baalrud-2017}
\begin{equation}
    r_\textrm{L} \lesssim r_c \lesssim \lambda_\D
\end{equation}
where $r_\textrm{L}\equiv a\Gamma$ is the Landau length, $r_c\equiv \omega_c^{-1}\sqrt{k_\B T/m}$ is the gyroradius and $\omega_c \equiv qB/m$ is the gyrofrequency, and $\lambda_\D\equiv (\epsilon_0k_\B T/q^2n)^{1/2}$ is the Debye length. In this regime, the Lorentz force rotates the distribution function on a timescale $\omega_c^{-1} \lesssim \tau_{\mathrm{corr}}$, invalidating the Markovian assumption that the distribution function is constant over a collision duration. These plasmas are created in laboratory experiments, including in trapped antimatter experiments~\cite{dubin-1999}, magnetized ultracold neutral plasmas~\cite{baker-2026}, and pulsed power experiments~\cite{bennett-2021}. 

Finally, even in weakly coupled and weakly magnetized regimes, an accurate description of high-frequency phenomena satisfying $\omega \tau_{\mathrm{corr}} \gtrsim 1$ requires retaining memory effects in kinetic theory. This is relevant for describing radiation transport~\cite{turnbull-2023} and x-ray scattering experiments~\cite{glenzer-2009}.

In this work, we derive a linearized kinetic equation which retains memory effects and is therefore applicable across all timescales. The equation also retains spatial non-locality ($\vq k$-dependence) to accommodate small spatial scales, though a detailed analysis of this effect is deferred to future work. Furthermore, the equation remains accurate from weak to moderate coupling and from weak to strong magnetization, meaning for
\begin{equation}
    \Gamma \lesssim 1 \quad \mathrm{and} \quad r_c \gtrsim \mathrm{min}(r_\textrm{L}, a).
\end{equation}
Standard plasma kinetic theories are restricted to weakly coupled ($\Gamma \ll 1$) and weakly magnetized ($\lambda_\textrm{D}/r_c \ll 1 $) regimes. 

The kinetic equation is derived directly from the BBGKY hierarchy and can be viewed as a generalization of the Boltzmann equation. The extension to shorter space and timescales is achieved simply by avoiding the Markovian limit and local approximation one usually makes when deriving the Boltzmann equation~\cite{balescu-text}. 
Strong coupling is accounted for by linearizing the BBGKY hierarchy and retaining the exact static correlations. This leads to the desirable property of radial distribution function weighted collisions mediated by a statically screened potential. Strong magnetization is accounted for by retaining the magnetic field in the collision operator. 
These properties lead to modified collisional invariants. The linear momentum is an invariant only in the limit $k \to 0$, reflecting non-local momentum transport, and kinetic energy in the limits $k\to 0$ and $\omega \to 0$, which results from non-local energy transport and the fact that it is total energy, rather than kinetic alone, which is conserved during a collision.

We apply the kinetic equation to the evaluation of equilibrium time correlation functions. Results for the velocity autocorrelation function (VACF) in a strongly coupled ultracold plasma ($\Gamma \approx 3$), perpendicular diffusion in a strongly magnetized one-component plasma ($\Gamma =0.25, \beta = 3.0$), and dynamic conductivity in an ion-electron plasma ($\Gamma = 0.1, 1$) are compared with experimental measurements and molecular dynamics (MD) simulations. Excellent agreement is obtained in all cases. 

These applications highlight some of the unique capabilities of the kinetic equation. The VACF in the ultracold neutral plasma measurements displays non-Markovian behavior at early-times. The strongly magnetized plasma calculation, in addition to displaying non-Markovian behavior, predicts that memory influences even the zero frequency limit of the perpendicular diffusion. Existing theories cannot accurately calculate perpendicular momentum transport due to the simultaneous existence of both velocity diffusion and a gyrocenter shift during collisions. These are missed by local, Markovian theories. The dynamic conductivity calculation illustrates the applicability of the theory to mixtures and also shows the breakdown of Markovian (Drude) scaling at high frequencies.  

Together, these applications demonstrate that memory effects are important not only for describing high-frequency phenomena, as one might expect, but also for understanding transport processes in moderately coupled and strongly magnetized plasmas. The kinetic equation presented here provides a microscopic framework for describing these effects with quantitative accuracy across a broad range of coupling strengths, magnetization strengths, and across all frequencies. 

The remainder of this work is outlined as follows: existing kinetic equations are reviewed in Section \ref{sec:review}. The novel kinetic equation is derived and analyzed in Sections~\ref{sec:derivation} and \ref{sec:analysis}. Applications to equilibrium time correlation functions are discussed in Sections~\ref{sec:etcfs} and \ref{sec:app}. Concluding comments are provided in Section~\ref{sec:conclusions}.

\section{Review of existing kinetic theories\label{sec:review}}

Kinetic theories have previously been developed to treat memory effects, strong magnetization, and moderate coupling, so it is important to assess how these differ from the approach developed here, both in terms of the regime of applicability and rigor of underlying assumptions. We restrict our attention to theories developed specifically for describing transport in classical plasmas near equilibrium.

\subsection{Kinetic equations with memory effects}
Memory is an intrinsic feature of reduced descriptions in nonequilibrium statistical mechanics. Although a system's underlying dynamics may be Markovian (memoryless), meaning knowledge of the system's state at time $t$ is sufficient to determine the state at all times, memory is introduced into a theoretical description when one eliminates a subset of the microscopic degrees of freedom. That is to say,  eliminating degrees of freedom produces effective equations of motion for the remaining variables that depend on their previous history. This mechanism can be illustrated using a simple toy model, borrowed from Zwanzig~\cite{zwanzig-text}. 

Consider two coupled variables, $A$ and $B$, obeying the linear equations of motion
\begin{equation}
    \frac{dA(t)}{dt} = a_{11}A(t) + a_{12}B(t)
\end{equation}
\begin{equation}
    \frac{dB(t)}{dt} = a_{21}A(t) + a_{22}B(t).
\end{equation}
where the $a_{ij}$ coefficients are scalars.
Suppose we are only interested in the evolution of $A(t)$. Then, we can solve the equation for $B(t)$ and substitute the result into the equation for $A(t)$ to obtain
\begin{multline}
    \frac{dA(t)}{dt} = a_{11} A(t) + a_{12}\int_0^t ds\, e^{a_{22}(t-s)}a_{21} A(s) \\ + a_{12} e^{a_{22}t}B(0).
\end{multline}
The eliminated variable enters only through its initial value, $B(0)$, which in many physical descriptions is either treated as a fluctuating noise term or averages to zero. However, eliminating $B$ renders the effective dynamics of $A(t)$ non-Markovian. The instantaneous value of $A(t)$ no longer evolves solely according to its current state but also depends on its entire history through the memory integral. 

If $a_{22} < 0$ and $|a_{22}|^{-1} \ll \tau_A$ where $\tau_A$ is the characteristic timescale over which we are interested in studying $A(t)$, then a Markovian approximation for the memory term is warranted:
\begin{equation}
    a_{12}\int_0^t ds\, e^{a_{22}(t-s)}a_{21}A(s) \approx - \frac{a_{12} a_{21}}{a_{22}}A(t).
\end{equation}
The traditional plasma kinetic equations are Markovian. While memory enters the kinetic theories naturally, it is eliminated via a Markovian approximation like the one above. It is the characteristic timescale of two-body (and higher) correlations which are assumed small in comparison to the timescale over which the one-particle distribution function evolves~\cite{balescu-text}. The traditional equations therefore cannot describe short-timescale (high-frequency) phenomena in plasmas.  

Beginning in the late 1960s, considerable effort was devoted to developing non-Markovian kinetic theories for time correlation functions in dense gases and liquids (see Ref.~\cite{yip-review} for a review). These ideas were extended to plasmas, most notably by Gould and Mazenko~\cite{gould-1977} and  by Wallenborn and Baus~\cite{wallenborn-1978,wallenborn-1985}. Their formulations can be viewed as generalizations of the Lenard-Balescu equation that remain valid on arbitrarily short timescales through the inclusion of memory effects, while also incorporating strong coupling via static correlations. These theories achieved qualitative agreement with molecular dynamics (MD) simulations of equilibrium time correlation functions for coupling strengths as large as $\Gamma \sim 100$~\cite{gould-1977}. However, the numerical implementation was heavily constrained by the computational resources available at the time. Practical calculations required assuming functional forms for various quantities and interpolation schemes, making it difficult to assess the predictive power of the underlying theory. In contrast to their work, the kinetic equation derived here is best viewed as a generalization of the Boltzmann equation. Furthermore, we aim for quantitative agreement with MD simulations and focus only on the weak to moderately coupled regime $\Gamma \lesssim 1$. 

To our knowledge, the aforementioned work is the only such one derived with the goal of describing non-Markovian transport and equilibrium time correlation functions in classical plasmas. However, it is worth noting that plasma kinetic equations with memory have been developed in other contexts, most notably in the kinetic theory of turbulence~\cite{balescu-2000} and quantum kinetic theory~\cite{bonitz-2016}. 

\subsection{Kinetic theories of strongly magnetized plasmas}
A plasma in an external magnetic field $\vq B$ is said to be strongly magnetized if the gyroradius lies between the Landau length $r_\textrm{L}$ and the Debye length $\lambda_\D$ ($r_\textrm{L} \lesssim r_c \lesssim \lambda_\D$), and extremely magnetized if $r_c \lesssim \mathrm{min}\{r_\textrm{L}, a/\sqrt{2},\lambda_{\mathrm{col}}\}$ where $\lambda_{\mathrm{col}}$ is the collisional mean free path~\cite{baalrud-2017}. It is useful to distinguish between these regimes because they have fundamentally different transport properties, but it is worth noting that the distinction is relatively new and historically both regimes were grouped together under strong magnetization ($\beta > 1$, where $\beta \equiv \lambda_\D/r_c$). In both regimes, particle trajectories during collisions are modified by the magnetic field, so the traditional kinetic equations, which neglect $\vq B$ in the collision operator, are insufficient to accurately describe the resulting dynamics. Examples of strongly (or extremely) magnetized plasmas include trapped antimatter plasmas~\cite{dubin-1999}, magnetized ultracold neutral plasmas~\cite{baker-2026}, and pulsed power experiments~\cite{bennett-2021}.

An early kinetic theory for single-component extremely magnetized plasmas was developed by O'Neil~\cite{oneil-1983,oneil-1985}, and was later extended to span from weak to extreme magnetization by Glinsky et al~\cite{glinsky-1992}. Their theory treats temperature relaxation using a generalized Boltzmann collision operator, and has yielded excellent agreement with experimental measurements of temperature anisotropy relaxation rates~\cite{glinsky-1992}. A related collision operator was later developed by Dubin to calculate the perpendicular diffusion coefficient in strongly and extremely magnetized plasmas. He proposed that a cross-field gyrocenter shift from collisions, rather than conventional velocity diffusion, was the dominant mechanism for perpendicular diffusion in these regimes~\cite{Dubin-1997}. The initial calculation failed to match experimental data, but quantitative agreement was obtained upon multiplying by a factor of $3$, which was motivated by recollision physics~\cite{Dubin-1997}.

A more general kinetic equation capable of describing mixtures and spanning the weak to extremely magnetized regime was later developed by Jose and Baalrud~\cite{jose-2020}. Like the earlier work of O'Neil and Glinsky~\cite{oneil-1983, oneil-1985, glinsky-1992}, it treats strong magnetization through a Boltzmann collision operator in which binary collisions are computed in the presence of an external magnetic field. However, it removes assumptions about the collision volume that break down in mixtures. The theory also accounts for strong coupling by incorporating the mean force kinetic theory~\cite{baalrud-2019} concept of computing binary collisions with the potential of mean force rather than the bare Coulomb potential. It has been tested against temperature relaxation rates in one-component systems~\cite{jose-2025} and mixtures~\cite{welch-2026}, showing good agreement with MD simulations and experimental measurements across all magnetization regimes. 

Like these previous works, our treatment of strong magnetization relies on a generalization of the Boltzmann collision operator that retains the magnetic field. However, several key differences make the present theory more general, though also more computationally expensive. First, no assumptions are made regarding the shape or size of the collision volume, and the notions of ``pre'' and ``post-collision'' properties are never invoked. In a magnetic field, two charged particles accelerate even when separated by more than the range of their interaction and thus these notions, which are often postulated on the basis of intuition rather than derived, are subtle in a strongly magnetized plasma. Second, the numerical implementation of the earlier theories relied on a first-order moment expansion and therefore neglects higher order corrections, which can modify transport coefficients and relaxation rates by factors of order unity. The method developed here can account for these corrections. 

Perhaps most importantly, we show here that memory effects are significant for magnetized transport even in the low-frequency limit. In particular, as noted by Dubin~\cite{Dubin-1997}, there exist two contributions to perpendicular diffusion: velocity diffusion and spatial displacement. Both effects are accounted for self-consistently here. Velocity diffusion is the standard contribution captured by kinetic theories, and the spatial shift appears as a time-dependent velocity shift \textit{during} a collision. Both effects are significant at strong magnetization, so Dubin's formula is accurate only in the extreme magnetization limit. We therefore present what is, to our knowledge, the first accurate calculation of perpendicular diffusion in a strongly magnetized plasma.

Finally, we note that other approaches to strongly magnetized plasma kinetic theory include generalized Lenard-Balescu and Fokker-Planck formulations~\cite{rostoker-1960,montgomery-1974,ware-1989}. To our knowledge, these kinetic theories have not been benchmarked with experimental or MD data, so it is difficult to assess their validity. However, they inherently rely on the assumption of small-angle collisions, which likely limits their accuracy in the strongly and extremely magnetized regimes where large angle collisions are known to play an important role~\cite{oneil-1983,baalrud-2025}.

\subsection{Kinetic equations which extend to moderate and strong coupling}
Moderate to strongly coupled plasmas, spanning from $\Gamma \sim 0.1$ into the $\Gamma \gtrsim 1$ regime, arise in ultracold plasmas~\cite{lyon-2017}, planetary interiors~\cite{chabrier-2006}, and warm dense matter created during inertial confinement fusion experiments~\cite{lindl-2004}. A characteristic feature of these plasmas is the onset of many-body correlations which present a formidable challenge for reduced theoretical descriptions. The field has therefore relied heavily on MD simulations and other brute-force methods to calculate transport quantities~\cite{hansen-1975,donko-2000,daligault-2014,scheiner-2019,stanek-2024}. However, dense plasmas are often modeled with hydrodynamics equations that require on the fly evaluation of transport quantities. There is significant interest in fast, reduced theoretical descriptions for calculating these quantities, because many fluid codes still rely on crude empirical formulas. 

The traditional plasma kinetic equations are restricted to $\Gamma \ll 1$ owing to their neglect of many-body correlations when closing the BBGKY hierarchy~\cite{balescu-text, daligault-2011}. Much literature exists on attempts to overcome this restriction, with most efforts targeting the strongly coupled regime ($\Gamma > 1$). Because there is no small parameter once $\Gamma$ approaches or exceeds unity, all of these approaches inevitably rely on uncontrolled closures or contain free parameters. Here, the former approach is taken. There are no free parameters, but we assume account of memory and static correlations is sufficient to extend the Boltzmann equation with quantitative accuracy to moderate coupling.

A highly successful kinetic theory of strongly coupled plasmas was developed in the 70s by Mazenko~\cite{Mazenko-1974, gould-1977} and Wallenborn and Baus~\cite{wallenborn-1978, wallenborn-1985}, already mentioned in the section on memory. They derived and evaluated a non-Markovian generalization of the Lenard-Balescu equation which accounted for static correlations. Mazenko considered a symmetric renormalization of the collision operator, in which all forces which appeared were statically screened, while Wallenborn and Baus considered an asymmetric renormalization in which both bare and screened forces appear. The asymmetric renormalization showed better agreement with MD for weak to moderate coupling strengths and has the desirable property of preserving exactly certain sum rules of the correlation functions. Tanaka and Ichimaru, starting from a different framework, recovered essentially an identical kinetic equation to Wallenborn and Baus, but with the neglect of memory effects~\cite{tanaka-1986}. While this prevents treatment of high frequency phenomena, it allows for direct numerical evaluation (unlike in the Wallenborn and Baus theory, which relied on comparatively crude assumptions in order to make numerical evaluation feasible). In comparison to molecular dynamics simulations of the one-component plasma for shear viscosity and thermal conductivity, these theories perform well for $\Gamma \lesssim  10$, with Ichimaru's values in particular being within $\sim50\%$ of the simulated values at these coupling strengths~\cite{daligault-2014, scheiner-2019}.  

In this work, our extension to moderate coupling is made by accounting for the exact static correlations in the BBGKY hierarchy, and this leads to a collision operator which also contains an asymmetric renormalization where both the mean force and bare Coulomb force are present. The biggest difference between our treatment of strong coupling compared to these previous works is that we work with a generalization of the Boltzmann equation rather than Lenard-Balescu equation. This means our theory can account for large scattering angle collisions, which are known to be important~\cite{baalrud-2014}, but fails to describe dynamic screening, which is also known to be important~\cite{gould-1977, wallenborn-1978, wallenborn-1985, tanaka-1986}. It is obviously desirable to construct a theory which can self-consistently account for both effects. But while such a theory can be written down in straightforward fashion by retaining the relevant terms in the BBGKY hierarchy, it is not clear how to evaluate or approximate the result in a manner which makes it useful as a reduced model. 

Some of the more recent approaches to transport in strongly coupled plasmas have prioritized practicality for use in fluid codes. One example is mean force kinetic theory, which generalizes the Boltzmann collision operator by computing cross-sections from the potential of mean force, rather than the Coulomb potential, and through the inclusion of an Enskog correction factor~\cite{baalrud-2019}. Another is the Stanton-Murillo model, which uses a Yukawa potential in the Boltzmann collision operator~\cite{stanton-2016}. Both of these approaches demonstrate good agreement with MD simulations of transport coefficients up to $\Gamma \sim 20$. However, each requires some amount of MD data as input to the theory. In mean force kinetic theory, the Enskog factor is constructed to maximize agreement with OCP MD data, and in the Stanton-Murillo model, the screening length is fit to MD data of the self-diffusion coefficient. Because it is known that mode-coupling effects, which are not described by binary collision theories, are important at $\Gamma \gtrsim 1$~\cite{gould-1977,stanton-2016}, one can attribute the agreement up to $\Gamma \sim 20$ to be due, at least in part, to the MD input. Nevertheless, these approaches provide useful, computationally efficient models for transport coefficients in strongly coupled plasmas.

\section{Derivation of the kinetic equation \label{sec:derivation}}
\subsection{Review of nonequilibrium statistical mechanics}
To establish notation and keep the derivation self-contained, we begin with a brief review of some topics from classical nonequilibrium statistical mechanics. More comprehensive treatments can be found in standard textbooks~\cite{balescu-text, hansen-mcdonald, resibois-text, evans-morriss}.

The state of a system composed of $N$ classical particles is, at any time $t$, completely characterized by the $3N$ positions and $3N$ momenta of its constituent particles. The evolution of the system defines a trajectory through phase space
\begin{equation}
    \bm \Gamma^N(t;\bm \Gamma_0^N) \equiv (\vq r_1(t),\cdots, \vq r_N(t), \vq p_1(t),\dots,\vq p_N(t)),
\end{equation}
where $\bm \Gamma_0^N=\bm \Gamma^N(0)$ denotes the initial phase-space point. When no ambiguity arises, the dependence on $\bm \Gamma_0^N$ will be suppressed. A point in the phase space is denoted
\begin{equation}
    \bm \Gamma^N \equiv (\vq r_1,\cdots, \vq r_N, \vq p_1,\dots,\vq p_N).
\end{equation}
Here $\vq p_i=m_i\vq v_i$ is the mechanical momentum. We work with the Newton-Lorentz equations rather than a Hamiltonian formulation in canonical variables. The Newton-Lorentz equations are
\begin{gather}
    \dot{\vq r}_i(t) = \frac{\vq p_i(t)}{m_i} ,\\
    \dot{\vq p}_i(t) = \sum_{j \neq i}^N \vq F_{ij}(\vq r_i(t),\vq r_j(t)) + \frac{q_i}{m_i} \vq p_i(t) \times \vq B.
\end{gather}
where $m_i$ is the mass of particle $i$, $\vq F_{ij}$ is the pair-force between particle $i$ and $j$, and $\vq B$ is the external magnetic field. 

The goal of nonequilibrium statistical mechanics is to calculate the evolution of dynamical properties in a many-body system. Consider an arbitrary function of the phase space variables $B(\bm \Gamma^N)$. As the system evolves, its phase space trajectory $\bm \Gamma^N(t)$ changes with time, and hence the value of $B$ changes. It is useful to distinguish the phase-space function $B(\bm \Gamma^N)$, or $B$ for short, from its value evaluated along a trajectory, $B(\bm \Gamma^N(t))$, which will sometimes be abbreviated $B(t)$. 

The time evolution of $B(t)$ is determined via the chain rule
\begin{equation}
\label{eq:Bevolution}
    \frac{d B(\bm \Gamma^N(t))}{d t} = \sum_i\left( \dot{\vq r}_i(t) \cdot \frac{\partial B}{\partial \vq r_i} + \dot{\vq p}_i(t)\cdot \frac{\partial B}{\partial \vq p_i}\right)\Big|_{\bm \Gamma^N(t)},
\end{equation}
which, upon substituting the equations of motion for $\dot{\vq r}_i(t)$ and $\dot{\vq p}_i(t)$, motivates defining the Liouville operator $\mathcal{L}$ as
\begin{equation}
    i \mathcal{\mathcal{L}} \equiv \sum_{i=1}^N \left( \frac{\vq p_i}{m_i} \cdot \frac{\partial}{\partial \vq r_i}  + \frac{q_i}{m_i} \vq p_i \times \vq B \cdot \frac{\partial}{\partial \vq p_i} \right)+ \sum_{i,j \neq i}^N \vq F_{ij} \cdot \frac{\partial}{\partial \vq p_i}.
\end{equation}
Then the evolution equation for $B(t)$ is
\begin{equation}
    \frac{dB(\bm \Gamma^N(t))}{dt} = (i \mathcal{L}B)(\bm \Gamma^N(t)),
\end{equation}
which can be formally solved to obtain
\begin{equation}
\label{eq:Bt}
    B(\bm \Gamma^N(t)) = (\exp(i \mathcal{L}t) B)(\bm \Gamma^N_0),
\end{equation}
where $\exp(i \mathcal{L}t)$ is called the propagator.

One is generally not concerned with the value of $B$ along a single trajectory, but rather its ensemble average over many realizations of the system. An ensemble is characterized by the phase space probability distribution function $f^{[N]}(\bm \Gamma^N;t)$, defined such that $f^{[N]}(\bm \Gamma^N;t)d\bm \Gamma^N$ is the probability of finding the system in the phase-space volume $d\bm \Gamma^N$ about $\bm \Gamma^N$ at time $t$. Since each member of the ensemble evolves from a different initial phase-space point according to the same microscopic dynamics, the expectation value of $B$ at time $t$ is obtained by averaging $B(\bm \Gamma(t;\bm \Gamma_0))$ over the distribution of initial conditions, 
\begin{align}
    \langle B(t)\rangle = & \int d\bm \Gamma_0^N\, f^{[N]}(\bm \Gamma_0^N;0) B(\bm \Gamma^N(t;\bm \Gamma_0^N)) \\ =& \int d\bm \Gamma_0^N\, f^{[N]}(\bm \Gamma_0^N;0) (e^{i \mathcal{L}t} B)(\bm \Gamma_0^N).
\end{align}
This is the Heisenberg picture of nonequilibrium statistical mechanics, in which the observable $B$ evolves in time. Alternatively, one may work in the Schrodinger picture, in which the distribution function evolves. Since Newton-Lorentz dynamics are phase-space incompressible, the distribution function satisfies Liouville's equation
\begin{equation}
    \frac{\partial f^{[N]}(\bm \Gamma^N;t)}{\partial t} = - i \mathcal{L} f^{[N]}(\bm \Gamma^N;t),
\end{equation}
which has the formal solution
\begin{equation}
    f^{[N]}(\bm \Gamma^N;t) = \exp(-i \mathcal{L}t) f^{[N]}(\bm \Gamma^N;0).
\end{equation}
Note the sign change of the propagator compared to Eq.~(\ref{eq:Bt}). In this picture, the expectation value of $B$ at time $t$ is written
\begin{align}
    \langle B(t) \rangle =& \int d\bm \Gamma^N f^{[N]}(\bm \Gamma^N;t) B(\bm \Gamma^N) \\ =&\int d\bm \Gamma^N (e^{-i \mathcal{L}t}f^{[N]}(\bm \Gamma^N;0)) B(\bm \Gamma^N).
\end{align}
The expectation value of $B$ in the Heisenberg and Schr\"odinger pictures are of course equivalent. Kinetic theory is typically formulated in the Schr\"odinger picture. Whenever the arguments of a distribution function are suppressed, it is to be interpreted as the distribution function in the Schr\"odinger picture. 

The full phase space probability distribution function contains more information than is necessary for most applications. Reduced distribution functions, found by integrating over $f^{[N]}$, are more practical. If all $N$ particles are identical, we define the $n$-particle reduced distribution function to be
\begin{equation}
    f^{(n)}(\bm \Gamma_1,\dots,\bm \Gamma_n;t) \equiv \frac{N!}{(N-n)!} \int f^{[N]} d\bm \Gamma_{n+1}...d\bm \Gamma_N,
\end{equation}
where $N!/(N-n)!$, which sets the normalization of $f^{(n)}$, represents the number of ordered selections of $n$ particles from $N$, and $\bm \Gamma_i \equiv (\vq r_i ,\vq p_i)$.

An evolution equation for $f^{(n)}$ can be found by taking the integral $\int d\bm \Gamma_{n+1}...d\bm \Gamma_N$ over the Liouville equation. One finds 
\begin{equation}
    \left( \frac{\partial}{\partial t} + i \mathcal{L}^{(n)}\right)f^{(n)} = - \sum_{i=1}^n \int d\bm \Gamma_{n+1} \, \vq F_{i, n+1} \cdot \frac{\partial f^{(n+1)}}{\partial \vq p_i},
\end{equation}
where 
\begin{equation}
    i \mathcal{\mathcal{L}}^{(n)} = \sum_{i=1}^n \left( \frac{\vq p_i}{m_i} \cdot \frac{\partial}{\partial \vq r_i}  + \frac{q_i}{m_i} \vq p_i \times \vq B \cdot \frac{\partial}{\partial \vq p_i} \right)+ \sum_{i,j\neq i}^n \vq F_{ij} \cdot \frac{\partial}{\partial \vq p_i},
\end{equation}
i.e., $\mathcal{L}^{(n)}$ is the Liouville operator for a collection of $n$ particles. 
This system of coupled equations is the BBGKY hierarchy, discovered independently by Bogoliubov, Born and Green, Kirkwood, and Yvon. Kinetic theories are often derived by closing the hierarchy at the $n=1$ or $n=2$ level through some assumption on the form of $f^{(2)}$ or $f^{(3)}$.

\subsection{Nonequilibrium statistical mechanics of mixtures}
In mixtures, it is convenient to assign species labels to the phase-space coordinates. For an arbitrary mixture of $S$ species ($s_1,\dots,s_S$), a point in phase space is denoted
\begin{gather}
    \bm \Gamma= (\bm \Gamma^1_{s_1},\dots,\bm \Gamma^{N_1}_{s_1}, \dots, \bm \Gamma^1_{s_S},\dots,\bm \Gamma^{N_S}_{s_S}).
\end{gather}
Here, superscripts index particle number and subscripts index the species. When performing sums or products, Greek letters will always be used to index species while $i,j,k$ will be used for particle number. 

With this, reduced distribution functions may be defined as
\begin{equation}
    f^{(n_{1},\dots, n_{S})} \equiv \left[ \prod_{\alpha}\frac{N_\alpha!}{(N_\alpha - n_\alpha)!}\right] \int f^{[N]} \prod_\alpha \prod_{i=n_\alpha + 1}^{N_\alpha} d\bm \Gamma^i_{\alpha}
\end{equation}
where $d \bm \Gamma^i_\alpha \equiv d\vq r^i_\alpha d\vq p^i_\alpha$. A BBGKY hierarchy is obtained by taking integrals like the one above over the Liouville equation. It is straightforward to obtain
\begin{multline}
\label{eq:bbgky_mixture}
    \left( \frac{\partial}{\partial t} + i \mathcal{L}^{(n_1, \dots, n_S)}\right) f^{(n_1, \dots, n_S)} = \\- \sum_{\alpha, \beta} \sum_{i=1}^{n_\alpha} \int d\bm \Gamma^{n_\beta + 1}_\beta \vq F^{i,n_\beta + 1}_{\alpha\beta} \cdot \frac{\partial f^{(n_1, \dots,n_\beta+1,\dots, n_S)}}{\partial \vq p^i_\alpha}.
\end{multline}
For the purposes of deriving a kinetic equation, we do not need distribution functions which characterize more than three particles. We will therefore use a simpler notation for the one, two, and three-particle distribution functions respectively:
\begin{equation}
\begin{gathered}
    f^i_\alpha\equiv f_\alpha^i(\bm \Gamma_\alpha^i;t), \quad f^{ij}_{\alpha \beta}\equiv f^{ij}_{\alpha \beta}(\bm \Gamma_\alpha^i, \bm \Gamma_\beta^j;t), \\f^{ijk}_{\alpha \beta \gamma} \equiv f^{ijk}_{\alpha \beta \gamma}(\bm\Gamma_\alpha^i, \bm \Gamma_\beta^j,\bm\Gamma_\gamma^k;t).
    \end{gathered}
\end{equation}
The subscripts and superscripts index the particles which the distribution function describes. The same notation will be used for the Liouville operators. The one-particle Liouville operator is therefore 
\begin{equation}
    i \mathcal{L}_\alpha^i\equiv \frac{\vq p_\alpha^i}{m_\alpha} \cdot \frac{\partial}{\partial \vq r_\alpha^i} + \frac{q_\alpha}{m_\alpha}\vq p_\alpha^i \times \vq B \cdot \frac{\partial}{\partial \vq p_\alpha^i},
\end{equation}
and the two-particle Liouville operator
\begin{equation}
    i \mathcal{L}_{\alpha \beta}^{ij} \equiv  i \mathcal{L}_\alpha^i +  i \mathcal{L}_\beta^j + i \mathcal{L}_{I,\alpha \beta}^{ij},
\end{equation}
where the interaction term 
\begin{equation}
    i \mathcal{L}^{ij}_{I,\alpha \beta} \equiv \vq F^{ij}_{\alpha \beta}(\vq r_\alpha^i - \vq r_\beta^j)\cdot \left( \frac{\partial}{\partial \vq p^i_\alpha} - \frac{\partial}{\partial \vq p^j_\beta}\right).
\end{equation}
In order to understand our closure, it is worth recalling the derivation of the traditional plasma kinetic equations from the BBGKY hierarchy. 
The first step is to perform a cluster expansion of the distribution functions. Higher order distribution functions are split into reducible and irreducible parts as
\begin{gather}
\label{eq:cluster2}
    f^{ij}_{\alpha\beta} = f^i_\alpha f^j_\beta + g^{ij}_{\alpha\beta},\\ \label{eq:cluster3}
    f^{ijk}_{\alpha \beta \gamma} = f^i_\alpha f^j_\beta f^k_\gamma  + f^i_\alpha g^{jk}_{\beta \gamma} + f^j_\beta g^{ik}_{\alpha \gamma} + f^k_\gamma g^{ij}_{\alpha \beta} + g^{ijk}_{\alpha \beta \gamma},
\end{gather}
where $g^{ij}_{\alpha \beta}$ and $g^{ijk}_{\alpha \beta \gamma}$ represent the irreducible two and three particle distribution functions respectively. 

Plugging the cluster expansion into the lowest order BBGKY hierarchy equation yields 
\begin{equation}
\label{eq:bbgky_n1}
    \left( \frac{\partial}{\partial t} + i \mathcal{L}^i_\alpha\right) f^i_\alpha = - \sum_{\beta}\int d\bm \Gamma^j_\beta \, i \mathcal{L}_{I,\alpha \beta}^{ij}(f^i_\alpha f^j_\beta + g^{ij}_{\alpha \beta}),
\end{equation}
where $j$ can be taken to index any particle number except $i$ (to avoid a term like $\mathcal{L}_{I,\alpha \alpha}^{ii}$).

An evolution equation for the irreducible two-particle distribution function is found by plugging in the cluster expansion to the second BBGKY hierarchy equation, and using Eq.~(\ref{eq:bbgky_n1}) to simplify:
\begin{subequations}
\label{eq:g2}
\begin{align}
    \label{eq:g2a}
    \Bigl( \frac{\partial}{\partial t}& + i \mathcal{L}^{ij}_{\alpha \beta} \Bigl) g^{ij}_{\alpha \beta}+ i \mathcal{L}^{ij}_{I,\alpha \beta} f^i_\alpha f^j_\beta = \\
    \label{eq:g2b}
    &- \sum_\gamma \int d\bm \Gamma^k_\gamma \, \left( i \mathcal{L}^{ik}_{I,\alpha \gamma} + i \mathcal{L}^{jk}_{I,\beta \gamma}\right) f^k_\gamma g^{ij}_{\alpha \beta} 
    \\ \label{eq:g2c}&- \sum_\gamma \int d\bm \Gamma^k_\gamma \left( i \mathcal{L}^{ik}_{I,\alpha \gamma} f^i_\alpha g^{jk}_{\beta \gamma}+ i \mathcal{L}^{jk}_{I,\beta \gamma} f^j_\beta g^{ik}_{\alpha \gamma}\right) \\\label{eq:g2d}
    &- \sum_\gamma \int d\bm \Gamma^k_\gamma \, \left(i \mathcal{L}^{ik}_{I,\alpha \gamma} + i \mathcal{L}^{jk}_{I,\beta \gamma}\right)g^{ijk}_{\alpha \beta \gamma} .
\end{align}
\end{subequations}
Here, $k$ can be taken to index any particle except $i$ and $j$.

The Landau, Boltzmann, and Lenard-Balescu equation can each be derived by keeping a subset of the terms in Eq.~(\ref{eq:g2}), then making several assumptions on top of the closure~\cite{balescu-text}. To derive the Landau equation, one keeps only Eq.~(\ref{eq:g2a}) but neglects the interaction term in the two-particle Liouville operator (replaces $i \mathcal{L}_{\alpha \beta}^{ij}$ with $i \mathcal{L}_\alpha^i + i \mathcal{L}_\beta^j$). Formally, this stems from an expansion in the weakness of interactions (small Coulomb coupling parameter)~\cite{balescu-text}. To derive the Lenard-Balescu equation, that same approximation on Eq.~(\ref{eq:g2a}) is made, but Eq.~(\ref{eq:g2b}) and Eq.~(\ref{eq:g2c}) are also retained. This is also an expansion in the weakness of interactions, but with $e^2 n$ assumed finite  to recover screening~\cite{balescu-text}. The Boltzmann equation is obtained by keeping Eq.~(\ref{eq:g2a}) only, but without approximating the two-particle Liouville operator. The small parameter is $n l_C^3$ where $l_C$ is the characteristic length scale of two-body correlations~\cite{balescu-text}. 

On top of these closures, to obtain the conventional plasma kinetic equations one must assume~\cite{balescu-text}: 
\begin{itemize}
    \item Lengthscale ordering: $l_\textrm{C} \ll l_\textrm{mfp} \ll l_\textrm{H}$
    \item Timescale ordering: $\tau_\textrm{C} \ll \tau_\textrm{mft}\ll \tau_\textrm{H}$ 
    \item Asymptotic treatment of the time evolution: $t \gg \tau_\textrm{C}$.
    \item Unmagnetized collisions: $\omega_c \tau_\textrm{C} \ll 1$.
\end{itemize}
Here $l_\textrm{mfp}$ is the mean free path, $\tau_\textrm{C}$ is the correlation time, $\tau_\textrm{mft}$ is the mean free time, and $l_\textrm{H}$ and $\tau_\textrm{H}$ are the hydrodynamic length and timescales respectively. These assumptions are necessary to obtain the familiar Markovian, local collision operators without a magnetic field. In the next section, we develop a kinetic equation which relaxes each of these bulleted assumptions. 

\subsection{Closure}
In order to extend the validity of plasma kinetic theory to stronger coupling, we seek a closure that accounts for the exact static correlations to all orders in the BBGKY hierarchy. To this end, rather than performing a traditional cluster expansion like in Eq.~(\ref{eq:cluster2}) and Eq.~(\ref{eq:cluster3}), we perform a linearized cluster expansion about the exact equilibrium. Static (equilibrium) correlations are left unapproximated:
\begin{align}
    f^i_\alpha &= f^{i}_{\eq,\alpha} (1 + \Phi_\alpha^i), \\ \label{eq:f2-lin-cluster}
    f^{ij}_{\alpha \beta} &= f^{ij}_{\eq,\alpha\beta} (1 + \Phi^i_\alpha + \Phi^j_\beta + \Phi^{ij}_{\alpha \beta}), \\ \label{eq:f3-lin-cluster}
    f^{ijk}_{\alpha \beta \gamma} &= f^{ijk}_{\eq,\alpha\beta\gamma} (1 + \Phi^i_\alpha + \Phi^j_\beta + \Phi^k_\gamma \\ \nonumber 
    &+ \Phi^{ij}_{\alpha \beta} + \Phi^{jk}_{\beta\gamma} + \Phi^{ik}_{\alpha \gamma} + \Phi^{ijk}_{\alpha \beta \gamma}),
\end{align}
where $\Phi^i_\alpha$, $\Phi^{ij}_{\alpha \beta}$, and $\Phi^{ijk}_{\alpha \beta \gamma}$ are the perturbed parts of the one-particle distribution function, irreducible two-particle distribution function, and irreducible three-particle distribution function, respectively. 

The equilibrium one-particle distribution function is~\cite{hansen-mcdonald}
\begin{equation}
    f^{i}_{\eq,\alpha}(\vq p^i_\alpha) = n_\alpha f_{\textrm{M},\alpha}^i(\vq p^i_\alpha),
\end{equation}
where $n_\alpha$ is the number density of species $\alpha$ and
\begin{equation}
    f_{\M,\alpha}^i(\vq p^i_\alpha) = \left( \frac{1}{2\pi m_\alpha k_\B T}\right)^{3/2} \exp\left( -\frac{(p^i_\alpha)^2}{2m_\alpha k_\B T}\right)
\end{equation}
is the Maxwellian distribution function. The equilibrium two-particle distribution function is
\begin{equation}
    f^{ij}_{\eq,\alpha\beta} = n_\alpha n_\beta f^{i}_{\M,\alpha} f^{j}_{\M,\beta} \, g^{ij}_{\eq,\alpha \beta}(|\vq r^i_\alpha - \vq r^j_\beta|),
\end{equation}
where $g^{ij}_{\eq,\alpha \beta}$ is the radial distribution function, and the equilibrium three-particle distribution function is
\begin{equation}
    f^{ijk}_{\eq,\alpha\beta\gamma} = n_\alpha n_\beta n_\gamma f_{\M,\alpha}^i f_{\M,\beta}^j f_{\M,\gamma}^k \, g^{ijk}_{\eq,\alpha \beta \gamma},
\end{equation}
where $g^{ijk}_{\eq,\alpha \beta \gamma}$ is the triplet spatial distribution function, which depends only on the three pairwise particle separations.

On plugging in this expansion, the lowest order BBGKY hierarchy equation can be written
\begin{widetext}
\begin{multline}
\label{eq:phi1}
    \left( \frac{\partial}{\partial t} + i \mathcal{L}^i_\alpha\right) \Phi^i_\alpha = \sum_\beta n_\beta\frac{\vq p_\alpha^i}{m_\alpha k_\B T} \cdot \int d\bm \Gamma_\beta^j \, f_{\M,\beta}^j \, g_{\eq,\alpha \beta}^{ij} \vq F_{\alpha \beta}^{ij} \Phi_\beta^j \\ - \sum_\beta n_\beta \int d\bm \Gamma^j_\beta \,  f_{\M,\beta}^j g^{ij}_{\eq,\alpha \beta}\left(\vq F^{ij}_{\alpha \beta} \cdot \frac{\partial}{\partial \vq p^{i}_\alpha}- \frac{\vq p^{i}_\alpha \cdot \vq F^{ij}_{\alpha \beta}}{m_\alpha k_\B T}\right) \Phi^{ij}_{\alpha \beta}.
\end{multline}
Obtaining this requires eliminating several terms that vanish due to spherical symmetry.

The closure that leads to the Boltzmann equation drops all terms in the evolution equation for $g_{\alpha \beta}^{ij}$ which contain a distribution function $f$ that depends on a third particle (labeled $k$ of species $\gamma$). A similar principle will be taken here, but instead applied to the perturbed distribution functions $\Phi$. In the evolution equation for $\Phi_{\alpha \beta}^{ij}$, only terms that depend on $\Phi_\alpha^i$, $\Phi_\beta^j$, and $\Phi_{\alpha \beta}^{ij}$ will be retained. Physically, this closure can be interpreted as assuming each particle may only be dynamically correlated with one other particle at any given point in time. Such an approximation cannot be valid for arbitrarily large coupling strengths, but we postulate it is sufficient for agreement up to a Coulomb coupling strength of order unity. Upon substituting the linearized cluster expansion [Eq.~(\ref{eq:f2-lin-cluster}) and Eq.~(\ref{eq:f3-lin-cluster})], using Eq.~(\ref{eq:phi1}) to simplify, and dropping all dynamic correlations with a third particle, the second BBGKY hierarchy equation is approximated as
\begin{equation}
\label{eq:n2closed}
    \left( \frac{\partial}{\partial t}+ i \mathcal{L}^{ij}_{\alpha \beta}\right) \Phi^{ij}_{\alpha \beta} = - i \mathcal{L}^{ij}_{I,\alpha \beta} (\Phi^i_\alpha + \Phi^j_\beta) - \sum_\gamma n_\gamma \int d\bm \Gamma^k_\gamma f^{k}_{\M,\gamma} \frac{g^{ijk}_{\eq,\alpha \beta \gamma}}{g^{ij}_{\eq,\alpha \beta}} \left( \vq F^{ik}_{\alpha \gamma} \cdot \frac{\partial}{\partial \vq p^i_\alpha} + \vq F^{jk}_{\beta \gamma} \cdot \frac{\partial}{\partial \vq p^j_\beta} \right)(\Phi^i_\alpha + \Phi^j_\beta + \Phi^{ij}_{\alpha \beta}).
\end{equation}
\end{widetext}
The Maxwellian $f^{k}_{\M,\gamma}$ in the rightmost term can be integrated out, since it is the only part of the integrand which depends on $\vq{p}^k_\gamma$. Then, defining the mean force
\begin{equation}
\label{eq:mf}
    \overline{\vq F}^{ij}_{\alpha \beta} \equiv \vq F^{ij}_{\alpha \beta} + \sum_\gamma n_\gamma \int d\vq r^k_\gamma \frac{g^{ijk}_{\eq,\alpha \beta \gamma}}{g^{ij}_{\eq,\alpha \beta}} \vq F^{ik}_{\alpha \gamma},
\end{equation}
and recalling the structure of the two-particle Liouville operators, Eq.~(\ref{eq:n2closed}) becomes
\begin{equation}
     \left( \frac{\partial}{\partial t}+ i \overline{\mathcal{L}}^{ij}_{\alpha \beta}\right) \Phi^{ij}_{\alpha \beta} = - i \overline{\mathcal{L}}^{ij}_{I,\alpha \beta} (\Phi^i_\alpha + \Phi^j_\beta),
\end{equation}
where $\overline{\mathcal{L}}^{ij}_{\alpha \beta}$ and $\overline{\mathcal{L}}^{ij}_{I,\alpha \beta}$ are the two-particle and interacting two-particle Liouville operators respectively, but with the mean force $ \overline{\vq F}^{ij}_{\alpha \beta}$ instead of the bare force. Explicitly, 
\begin{equation}
    i \overline{\mathcal{L}}^{ij}_{\alpha \beta} \equiv i \mathcal{L}_\alpha^i + i \mathcal{L}_\beta^j + i\overline{\mathcal{L}}^{ij}_{I,\alpha \beta},
\end{equation}
where 
\begin{equation}
    i \overline{\mathcal{L}}^{ij}_{I,\alpha \beta} \equiv  \overline{\vq F}^{ij}_{\alpha \beta}\cdot \left( \frac{\partial}{\partial \vq p^i_\alpha} - \frac{\partial}{\partial \vq p^j_\beta}\right).
\end{equation}
Appendix~\ref{app:pmf} shows that
\begin{equation}
\label{eq:mf2}
    \overline{\vq F}^{ij}_{\alpha \beta} = -\nabla_{\vq r^i_\alpha} \, \phi^{ij}_{\textrm{MF},\alpha\beta},
\end{equation}
where 
\begin{equation}
\label{eq:mf3}
    \phi^{ij}_{\textrm{MF},\alpha\beta} = -k_\B T \, \ln g^{ij}_{\eq,\alpha \beta}
\end{equation}
is the potential of mean force~\cite{hansen-mcdonald}. We note that $i\overline{\mathcal{L}}_{\alpha \beta}^{ij}$ has the physically appealing property
\begin{equation}
    i\overline{\mathcal{L}}_{\alpha \beta}^{ij} f_{\eq,\alpha \beta}^{ij}=0,
\end{equation}
meaning the dynamics generated by $i\overline{\mathcal{L}}_{\alpha \beta}^{ij}$ preserve the exact two-particle equilibrium. The two-particle Liouville operator with the bare force $i \mathcal{L}_{\alpha \beta}^{ij}$ does not satisfy this condition.

The evolution equation for $\Phi^{ij}_{\alpha \beta}$ can be formally solved. On taking a Laplace transform in time, we find
\begin{equation}
\label{eq:phi2-evolution}
    \Phi^{ij}_{\alpha \beta}(z) = \overline{\mathcal{G}}^{ij}_{\alpha \beta} \Phi^{ij}_{\alpha \beta}(t=0) - \overline{\mathcal{G}}^{ij}_{\alpha \beta}i \overline{\mathcal{L}}^{ij}_{I,\alpha \beta} (\Phi^i_\alpha(z) + \Phi^j_\beta(z)),
\end{equation}
where $z$ is the frequency (Laplace variable) and 
\begin{equation}
    \overline{\mathcal{G}}^{ij}_{\alpha \beta}(z) \equiv (z+i \overline{\mathcal{L}}^{ij}_{\alpha \beta})^{-1}, \quad \quad \Re z > 0,
\end{equation}
is the Laplace transform of an effective two-particle propagator $\exp(-i \overline{\mathcal{L}}^{ij}_{\alpha \beta}t)$. 

To obtain a kinetic equation for $\Phi_\alpha^i$, we first drop the initial, irreducible two-particle correlation $\Phi^{ij}_{\alpha \beta}(t=0)$ in Eq.~(\ref{eq:phi2-evolution}). This assumption is intimately linked to the origin of irreversibility in kinetic theory~\cite{resibois-text}. However, for the class of one-body additive correlation functions considered in this work, this term vanishes identically (see Sec.~\ref{sec:oba}). More generally, a nonzero $\Phi_{\alpha \beta}^{ij}(t=0)$ gives rise to a source term in the kinetic equation that can be evaluated in a manner analogous to the collision operator.

With this in mind, we plug Eq.~(\ref{eq:phi2-evolution}) into the Laplace transform of Eq.~(\ref{eq:phi1}) and drop the irreducible two-particle initial correlation  to obtain
\begin{widetext}
    \begin{multline}
        \left( z + i \mathcal{L}^i_{\alpha}\right) \Phi^i_\alpha(z) = \Phi^i_\alpha(t=0) + \sum_\beta n_\beta\frac{\vq p_\alpha^i}{m_\alpha k_\B T} \cdot \int d\bm \Gamma_\beta^j \, f_{\M,\beta}^j \, g_{\eq,\alpha \beta}^{ij} \vq F_{\alpha \beta}^{ij} \Phi_\beta^j \\ + \sum_\beta  n_\beta \int d\bm \Gamma^j_\beta\,  f^{j}_{\M,\beta} g^{ij}_{\eq,\alpha \beta}\left(\vq F^{ij}_{\alpha \beta} \cdot \frac{\partial}{\partial \vq p^{i}_\alpha}- \frac{\vq p^{i}_\alpha \cdot \vq F^{ij}_{\alpha \beta}}{m_\alpha k_\B T}\right)  \overline{\mathcal{G}}^{ij}_{\alpha \beta}(z) i \overline{\mathcal{L}}^{ij}_{I,\alpha \beta}(\Phi^{i}_\alpha(z) + \Phi^{j}_\beta(z)).
    \end{multline}
This is a closed kinetic equation for $\Phi^i_\alpha$. 
With the kinetic equation derived, a simpler notation can be adopted. To this point, we have distinguished the phase-space variables of different particles. However, the 
``particle number'' label (superscript) is no longer relevant because the only place in which a second particle appears is the collision operator. To account for this, the second particle in the collision operator will be labeled with a primed variable. Another simplification is that the species label on the phase space variables is not necessary. All species-specific physics is contained within quantities like the mass or inter-particle force, rather than the phase space variables themselves. Thus each $\vq r_\alpha$ and $\vq p_\alpha$ may be replaced by global phase space variables $\vq r$ and $\vq p$. The symbol $\bm \Gamma$ should be interpreted as a point in the reduced phase space $\bm \Gamma \equiv(\vq r, \vq p)$. With this, the kinetic equation is, on inverting the Laplace transform,
\begin{multline}
    \left(\frac{\partial}{\partial t} + \frac{\vq p}{m_\alpha}\cdot \frac{\partial}{\partial \vq r} + \frac{q_\alpha}{m_\alpha} (\vq p \times \vq B)\cdot \frac{\partial}{\partial \vq p}\right)  \Phi_\alpha(\bm \Gamma;t) = \frac{\vq p}{m_\alpha k_\B T} \cdot \sum_\beta n_\beta \int d\bm \gprime f_{\M,\beta}(\vq p') g_{\eq,\alpha \beta}(|\vq r - \vq r'|) \vq F_{\alpha \beta}(\vq r,\vq r') \Phi_\beta(\bm \gprime;t)   \\ +\sum_\beta n_\beta\int_0^td\tau  \int d\bm \gprime\,  f_{\M,\beta}(\vq p') g_{\eq,\alpha \beta}(|\vq r - \vq r'|) \mathcal{T}_{\alpha \beta}(\vq r, \vq r', \vq p, \vq p';t-\tau)[\Phi_\alpha(\bm \Gamma;\tau) + \Phi_\beta(\bm \gprime;\tau)],
\end{multline}
where the pair interaction operator is
\begin{equation}
\label{eq:bcollop}
    \mathcal{T}_{\alpha \beta}(\vq r ,\vq r', \vq p, \vq p';t) \equiv \left[\vq F_{\alpha \beta}(\vq r- \vq r') \cdot \frac{\partial}{\partial \vq p}- \frac{\vq p \cdot \vq F_{\alpha \beta}(\vq r-\vq r')}{m_\alpha k_\B T}\right] e^{-i \overline{\mathcal{L}}_{\alpha \beta}t} \, \overline{\vq F}_{\alpha \beta}(\vq r- \vq r') \cdot \left(\frac{\partial }{\partial \vq p} - \frac{\partial}{\partial \vq p'}\right).
\end{equation}
It is to be understood that in this new notation, the propagator $e^{-i \overline{\mathcal{L}}_{\alpha \beta}t}$ is defined such that it evolves unprimed variables as if they were of species $\alpha$ and primed variables as species $\beta$.

In the kinetic equation, the first term to the right of the equality is a mean-field effect. It is identical to the linearized Vlasov mean-field term, but with a correction due to the static correlations via $g_{\eq, \alpha \beta}$. The second term is the collision operator. For any arbitrary phase-space function $B(\vq r, \vq p;t)$, it is convenient to define the mean-field operator 
\begin{equation}
    [\mathcal{M}_{\alpha \beta}B(t)](\bm \Gamma) = n_\beta\frac{\vq p}{m_\alpha k_\B T} \cdot  \int d\bm \gprime f_{\M,\beta}(\vq p') g_{\eq,\alpha \beta}(|\vq r - \vq r'|) \vq F_{\alpha \beta}(\vq r-\vq r') B_\beta(\bm \gprime;t) 
\end{equation}
and the partial linearized collision operators
\begin{gather}
\label{eq:coll_gam}
     [\Lambda_{\alpha \beta}^{\Gamma}(t) B(t')](\bm \Gamma) \equiv  n_\beta\int d\bm \gprime\, f_{\M,\beta}(\vq p') g_{\eq,\alpha \beta}(|\vq r - \vq r'|)\mathcal{T}_{\alpha \beta}(\vq r, \vq r', \vq p, \vq p';t) B_\alpha(\bm \Gamma;t^\prime),\\ \label{eq:coll-gprime}
     [\Lambda_{\alpha \beta}^{\Gamma^\prime}(t) B(t')](\bm \Gamma) \equiv  n_\beta \int d\bm \gprime\, f_{\M,\beta}(\vq p') g_{\eq,\alpha \beta}(|\vq r - \vq r'|)\mathcal{T}_{\alpha \beta}(\vq r, \vq r', \vq p, \vq p';t) B_\beta(\bm \gprime;t^\prime).
\end{gather}
Also defining the ``complete'' $\Gamma$ collision operator $\Lambda_{\alpha}^{\Gamma} \equiv \sum_\beta \Lambda_{\alpha \beta}^{\Gamma}$,
the kinetic equation may be written
\begin{multline}
     \left(\frac{\partial}{\partial t} + \frac{\vq p}{m_\alpha}\cdot \frac{\partial}{\partial \vq r} + \frac{q_\alpha}{m_\alpha} (\vq p \times \vq B)\cdot \frac{\partial}{\partial \vq p}\right)  \Phi_\alpha(\bm \Gamma;t) =  \sum_\beta [\mathcal{M}_{\alpha \beta} \Phi_{\beta}](\bm \Gamma,t) +  \int_0^td\tau [\Lambda_{\alpha }^{\Gamma}(t-\tau) \Phi_\alpha(\tau)](\bm \Gamma) \\ + \sum_\beta \int_0^td\tau [\Lambda_{\alpha \beta}^{\gprime}(t-\tau) \Phi_\beta(\tau)](\bm \Gamma).
\end{multline}
This is the final form of the kinetic equation. It is both non-Markovian and non-local, and therefore remains accurate on all temporal and spatial scales. The magnetic field is self-consistently included in the collision operators (in the propagator $e^{-i \overline{\mathcal{L}}_{\alpha \beta}t}$). The exact static correlations are retained, and lead to the correlation corrected mean-field term, the radial distribution function weighting of the collision operator, and the mean force in the Liouville operator $\overline{\mathcal{L}}_{\alpha \beta}$. 

Formal manipulations are often easiest with a Fourier transform in space and Laplace transform in time. In Fourier-Laplace space, the kinetic equation is
\begin{multline}
     \left(z + i \mathcal{L}_{\alpha,\vq k}\right)  \Phi_\alpha(\vq k,\vq p;z) =  \Phi_\alpha(\vq k, \vq p;t=0)+\sum_\beta [\mathcal{M}_{\alpha \beta,\vq k} \Phi_{\beta}(\vq k,z)](\vq p) +  [\Lambda_{\alpha, \vq k}^{\Gamma}(z) \Phi_\alpha(\vq k,z)](\vq p) \\ + \sum_\beta [\Lambda_{\alpha \beta,\vq k}^{\gprime}(z) \Phi_\beta(\vq k, z)](\vq p),
\end{multline}
where 
\begin{equation}
    i \mathcal{L}_{\alpha,\vq k} = \frac{\vq p}{m_\alpha}\cdot i \vq k + \frac{q_\alpha}{m_\alpha} (\vq p \times \vq B)\cdot \frac{\partial}{\partial \vq p},
\end{equation}
\begin{equation}
    [ \mathcal{M}_{\vq k,\alpha \beta}B(\vq k,z)](\vq p) = n_\beta\frac{\vq p \cdot \hat{\vq F}_{\alpha \beta}(\vq k)}{m_\alpha k_\B T}   \int d \vq p^\prime  f_{\M,\beta}(\vq p')  B_\beta(\vq k, \vq p^\prime;z) \quad \mathrm{with} \quad   \hat{\vq F}_{\alpha \beta }(\vq k) = \int d\bm \rho\, e^{-i \vq k\cdot \bm \rho}g_{\eq,\alpha \beta}(\rho) \vq F_{\alpha \beta}(\bm \rho)
\end{equation}
the relative position is $\bm \rho \equiv \vq r - \vq r^\prime$, and the collision operators are
\begin{multline}
     [ \Lambda_{\alpha,\vq k}^\Gamma(z) B(\vq k, z)](\vq p) =  \sum_\beta \frac{n_\beta}{V}\iint d\vq r\, d\bm \gprime\, e^{-i \vq k \cdot \vq r} f_{\M,\beta}(\vq p') g_{\eq,\alpha \beta}(|\vq r - \vq r'|)\left[\vq F_{\alpha \beta}(\vq r- \vq r') \cdot \frac{\partial}{\partial \vq p}- \frac{\vq p \cdot \vq F_{\alpha \beta}(\vq r-\vq r')}{m_\alpha k_\B T}\right] \\ \times \overline{\mathcal{G}}_{\alpha \beta}(z) \, e^{i \vq k \cdot \vq r} \overline{\vq F}_{\alpha \beta}(\vq r- \vq r') \cdot \frac{\partial B_\alpha(\vq k,\vq p;z)}{\partial \vq p},
\end{multline}
\begin{multline}
     [ \Lambda_{\alpha\beta,\vq k}^{\gprime}(z) B(\vq k, z)](\vq p) = -\frac{n_\beta}{V}\iint d\vq r\, d\bm \gprime\, e^{-i \vq k \cdot \vq r} f_{\M,\beta}(\vq p') g_{\eq,\alpha \beta}(|\vq r - \vq r'|)\left[\vq F_{\alpha \beta}(\vq r- \vq r') \cdot \frac{\partial}{\partial \vq p}- \frac{\vq p \cdot \vq F_{\alpha \beta}(\vq r-\vq r')}{m_\alpha k_\B T}\right] \\ \times \overline{\mathcal{G}}_{\alpha \beta}(z) \, e^{i \vq k \cdot \vq r'} \overline{\vq F}_{\alpha \beta}(\vq r- \vq r') \cdot \frac{\partial B_\beta(\vq k,\vq p^\prime;z)}{\partial \vq p^\prime}.
\end{multline}
Here, $V \equiv \int d\vq r$ is the volume. Proof of these collision operator expressions are found in Appendix~\ref{app:FLproof}. Importantly, all operators in the kinetic equation are diagonal in $\vq k$, reflecting translational invariance. 
\end{widetext}

\section{Analysis of the kinetic equation \label{sec:analysis}}
\subsection{The single-particle mixture space}
The system of kinetic equations can be conveniently written in bra-ket notation~\cite{krommes-2018}. An arbitrary ket will be written
\begin{equation}
    | \Psi\rangle = \begin{pmatrix}
         \Psi_\alpha(\vq p) \\
          \Psi_\beta(\vq p) \\
         \vdots \\
          \Psi_\gamma(\vq p) 
    \end{pmatrix} ,
\end{equation}
and the inner product
\begin{equation}
\label{eq:innerproduct}
    \langle  \chi |  \Psi\rangle = \sum_\alpha x_\alpha \int d\vq p \, f_{\M,\alpha}(\vq p)  \chi_\alpha^*(\vq p) \cdot  \Psi_\alpha(\vq p),
\end{equation}
where $x_\alpha \equiv n_\alpha/n$ is the number fraction of species $\alpha$, and $\chi$ and $\Psi$ may be tensors of any rank, so long as the scalar product operation is interpreted appropriately. 

It is sometimes useful to isolate the contribution of individual species to a given ket. For this we introduce a projection operator $\mathcal{P}_\alpha$, defined such that
\begin{equation}
    \mathcal{P}_\alpha |\Psi\rangle \equiv |\Psi\rangle_\alpha = \begin{pmatrix}
         0 \\
          \vdots \\
         \Psi_\alpha(\vq p) \\ \vdots \\
          0
    \end{pmatrix}.
\end{equation}
One readily verifies that $\mathcal{P}_\alpha$ satisfies the defining properties of a projection operator: idempotence $\mathcal{P}_\alpha^2 = \mathcal{P}_\alpha$ and hermiticity $\mathcal{P}_\alpha^\dagger=\mathcal{P}_\alpha$. Furthermore, it is evident that any ket can be decomposed as $|\Psi\rangle = \sum_\alpha |\Psi\rangle_\alpha$, and any inner product as $\langle \chi|\Psi\rangle = \sum_\alpha \langle \chi|\Psi\rangle_\alpha$ where from Eq.~(\ref{eq:innerproduct}),
\begin{equation}
    \langle  \chi |  \Psi\rangle_\alpha =  x_\alpha \int d\vq p \, f_{\M,\alpha}(\vq p)  \chi_\alpha^*(\vq p) \cdot  \Psi_\alpha(\vq p).
\end{equation}

With this, the system of kinetic equations may be written simply as
\begin{equation}
\label{eq:sys-ket}
    [z + i \mathcal{L}_{\vq k}^{(1)} - \mathcal{M}_{\vq k}-\Lambda_{\vq k}(z)]| \Phi_{\vq k}(z)\rangle =  |\Phi_{\vq k}(t=0)\rangle
\end{equation}
where the single-particle Liouville operator is diagonal
\begin{equation}
    i \mathcal{L}_{\vq k}^{(1)} = \begin{pmatrix}
        i \mathcal{L}_{\alpha,\vq k} & 0 & \dots & 0 \\ 
        0 & i \mathcal{L}_{\beta,\vq k} & \dots & 0\\
        \vdots & \vdots & \ddots & \vdots \\
        0 & 0 & \dots & i \mathcal{L}_{\gamma,\vq k}
    \end{pmatrix},
\end{equation}
the mean-field operator is
\begin{equation}
    \mathcal{M}_{\vq k} = \begin{pmatrix}
        \mathcal{M}_{\alpha \alpha,\vq k}  &  \mathcal{M}_{\alpha \beta,\vq k} & \dots &  \mathcal{M}_{\alpha \gamma,\vq k} \\
         \mathcal{M}_{\beta \alpha,\vq k} &  \mathcal{M}_{\beta \beta,\vq k} & \dots &  \mathcal{M}_{\beta\gamma,\vq k} \\
        \vdots & \vdots & \ddots & \vdots \\
         \mathcal{M}_{\gamma \alpha,\vq k} &  \mathcal{M}_{\gamma \beta,\vq k} & \dots & \mathcal{M}_{\gamma \gamma,\vq k}
    \end{pmatrix},
\end{equation}
the $\Gamma$ collision operator is
\begin{equation}
    \Lambda_{\vq k}^{\Gamma}(z) = \begin{pmatrix}
        \Lambda^{\Gamma}_{\alpha,\vq k}(z) & 0 & \dots & 0 \\ 
        0 &  \Lambda^{\Gamma}_{\beta,\vq k}(z) & \dots & 0\\
        \vdots & \vdots & \ddots & \vdots \\
        0 & 0 & \dots &  \Lambda^{\Gamma}_{\gamma,\vq k}(z)
    \end{pmatrix},
\end{equation}
the $\gprime$ collision operator is
\begin{equation}
    \Lambda^{\gprime}_{\vq k}(z) = \begin{pmatrix}
        \Lambda_{\alpha \alpha,\vq k}^{\gprime}(z)  &  \Lambda_{\alpha \beta,\vq k}^{\gprime}(z) & \dots &  \Lambda_{\alpha \gamma,\vq k}^{\gprime}(z) \\
        \Lambda_{\beta \alpha,\vq k}^{\gprime}(z) &  \Lambda_{\beta \beta,\vq k}^{\gprime}(z) & \dots &  \Lambda_{\beta \gamma,\vq k}^{\gprime}(z) \\
        \vdots & \vdots & \ddots & \vdots \\
         \Lambda_{\gamma \alpha,\vq k}^{\gprime}(z) &  \Lambda_{\gamma \beta,\vq k}^{\gprime}(z) & \dots & \Lambda_{\gamma \gamma,\vq k}^{\gprime}(z)
    \end{pmatrix},
\end{equation}
and the total collision operator 
\begin{equation}
\label{eq:tot-col}
    \Lambda_{\vq k}(z) \equiv \Lambda^{\Gamma}_{\vq k}(z) + \Lambda^{\gprime}_{\vq k}(z).
\end{equation}
Of course, for Eq.~(\ref{eq:sys-ket}) to make sense the frequency $z$ on the left-hand side must be multiplied by the identity matrix. Throughout this work, scalar quantities in matrix equations are understood to multiply the identity matrix when required by dimensional consistency.

The kinetic equation may be formally solved. For $\Re z > 0$, we assume the operator $z+i \mathcal{L}_{\vq k}^{(1)} - \mathcal{M}_{\vq k} - \Lambda_{\vq k}(z)$ is invertible and find
\begin{equation}
    |\Phi_{\vq k}(z)\rangle = \frac{1}{z+i \mathcal{L}_{\vq k}^{(1)} - \mathcal{M}_{\vq k} - \Lambda_{\vq k}(z)} |\Phi_{\vq k}(t=0)\rangle.
\end{equation}
The evolution of any observable $|\chi\rangle$ is then given simply by
\begin{equation}
    \langle \chi|\Phi_{\vq k}(z)\rangle =\langle \chi| \frac{1}{z+i \mathcal{L}_{\vq k}^{(1)} - \mathcal{M}_{\vq k} - \Lambda_{\vq k}(z)} |\Phi_{\vq k}(t=0)\rangle,
\end{equation}
and therefore one can reduce any problem to evaluating the matrix elements of $[z+i \mathcal{L}_{\vq k}^{(1)} - \mathcal{M}_{\vq k} - \Lambda_{\vq k}(z)]^{-1}$. This operator (the inverse) may be regarded as the effective propagator for the reduced single-particle mixture space. We will refer to it as the ``reduced propagator''.

\subsection{Matrix elements of the reduced propagator\label{sec:galerkin}}
This section will focus on a general method for evaluating the matrix elements
\begin{equation}
    \langle \chi| \frac{1}{z+i \mathcal{L}_{\vq k}^{(1)} - \mathcal{M}_{\vq k} - \Lambda_{\vq k}(z)} |\Psi\rangle .
\end{equation}
Attention will be restricted to $\chi$ and $\Psi$ that are independent of $\vq k$ and $z$. This should not be seen as a restriction, but rather the only relevant case for evaluating equilibrium time correlation functions.   

For brevity, we will define
\begin{equation}
    \mathcal{K}_{\vq k}(z) \equiv i \mathcal{L}_{\vq k}^{(1)} - \mathcal{M}_{\vq k} - \Lambda_{\vq k}(z).
\end{equation}
The matrix elements can be evaluated using a Galerkin method~\cite{kress-text}, which is the same projection approach underlying standard Sonine polynomial expansions in the Chapman-Enskog solution of a kinetic equation~\cite{ferziger-kaper}. Here, it is applied to invert $z+\mathcal{K}_{\vq k}(z)$ rather than a local, Markovian collision operator. The method works by expanding the action of the reduced propagator on $|\Psi\rangle$ in a finite set of polynomials in $\vq p$. To keep this discussion general, we will not choose a particular basis. The most convenient set is problem-dependent. The general expansion is 
\begin{equation}
    \frac{1}{z+ \mathcal{K}_{\vq k}(z) } |\Psi\rangle \approx \sum_\alpha\sum_{n,l,m} c_{\alpha,nlm}(\vq k, z) | nlm\rangle_\alpha,
\end{equation}
where $nlm$ indexes some arbitrary set of polynomials in $\vq p$ and $c_{\alpha,nlm}$ is a scalar coefficient defined for each $\vq k$ and $z$. Here $\approx$ reflects truncation to a finite (incomplete) set of basis functions. 

For brevity, it is convenient to introduce the generalized index
\begin{equation}
    a\equiv(\alpha, n,l,m) \quad \mathrm{and} \quad |a\rangle \equiv |nlm\rangle_\alpha,
\end{equation}
so that 
\begin{equation}
\label{eq:exp}
    \frac{1}{z+ \mathcal{K}_{\vq k}(z) } |\Psi\rangle \approx \sum_{a} c_{a}(\vq k, z) | a\rangle.
\end{equation}
To find $c_{a}$, act with $z+\mathcal{K}_{\vq k}(z)$ and take $\langle a^\prime|$ from the left to obtain
\begin{equation}
\label{eq:coeff_system}
    \langle a^\prime|\Psi\rangle \approx \sum_{a} c_{a}(\vq k, z)\langle a^\prime|z+ \mathcal{K}_{\vq k}(z)|a\rangle.
\end{equation}
This defines a system of equations which can be solved for each $c_{a}(\vq k, z)$. The primed indices index the rows, and are understood to take the same finite set of values that the unprimed indices take. The usefulness of the Galerkin method is that we need only evaluate the action of the operator $z+\mathcal{K}_{\vq k}(z)$, rather than its inverse. This completes the general prescription for calculating the matrix elements of the reduced propagator. One solves Eq.~(\ref{eq:coeff_system}) for $c_{a}(\vq k, z)$ and plugs the result into the expansion in Eq.~(\ref{eq:exp}).

\subsection{Matrix elements of the collision operator \label{sec:matrix_elements}}
To solve the system of equations in Eq.~(\ref{eq:coeff_system}), the action of $z+i \mathcal{L}_{\vq k}^{(1)} - \mathcal{M}_{\vq k} - \Lambda_{\vq k}^\Gamma(z)- \Lambda_{\vq k}^{\gprime}(z)$ on an arbitrary projected ket must be evaluated. The single-particle Liouville operator and mean-field operator are easily handled, but the matrix elements of the collision operators requires some care. Written out, they are
\begin{multline}
    \langle \chi|_\alpha \Lambda_{\vq k}^\Gamma(z)|\Psi\rangle_\beta = \delta_{\alpha \beta }x_{\alpha} \int d\vq p\, f_{\M,\alpha}(\vq p) \chi_\alpha^*(\vq p) \cdot[\Lambda_{\alpha,\vq k}^\Gamma(z) \Psi_{\alpha}](\vq p),
\end{multline}
and
\begin{multline}
      \langle \chi|_\alpha \Lambda_{\vq k}^{\gprime}(z)|\Psi\rangle_\beta = x_{\alpha} \int d\vq p\, f_{\M,\alpha}(\vq p) \chi_\alpha^*(\vq p) \cdot[\Lambda_{\alpha\beta,\vq k}^{\gprime}(z) \Psi_{\beta}](\vq p).
\end{multline}
Recall that $\Lambda_{\alpha,\vq k}^\Gamma(z)\equiv \sum_\beta \Lambda_{\alpha\beta,\vq k}^\Gamma(z)$. In order to isolate species-specific collisional contributions to the $\Lambda_{\vq k}^\Gamma(z)$ matrix element, it is useful to define the ``partial bracket integral''
\begin{equation}
\label{eq:bi1}
    [ \chi, \Psi]_{\alpha\beta}^\Gamma \equiv x_\alpha \int d\vq p \, f_{\M\alpha}(\vq p)\,  \chi_\alpha^*(\vq p)\cdot[\Lambda_{\alpha \beta,\vq k}^\Gamma(z) \Psi_\alpha](\vq p),
\end{equation}
such that
\begin{equation}
     \langle \chi|_\alpha \Lambda_{\vq k}^\Gamma(z)|\Psi\rangle_\beta = \delta_{\alpha \beta}\sum_\gamma  [ \chi, \Psi]_{\alpha\gamma}^\Gamma.
\end{equation}
For notational consistency, a $\gprime$ bracket integral is also defined:
\begin{equation}
\label{eq:bi2}
     [ \chi, \Psi]_{\alpha\beta}^{\gprime} \equiv \langle \chi|_\alpha \Lambda_{\vq k}^{\gprime}(z)|\Psi\rangle_\beta
\end{equation}
These bracket integrals are, up to some normalization constant, $\vq k$ and $z$ dependent generalizations of the usual Boltzmann bracket integrals~\cite{ferziger-kaper}. The $\Gamma$ bracket integral, defined in Eq.~(\ref{eq:bi1}), describes the change in property $\chi_\alpha$ due to collisions between species $\alpha$ and $\beta$ for a particular perturbation in the $\alpha$ distribution function $ \Phi_\alpha =  \Psi_\alpha$. Similarly, Eq.~(\ref{eq:bi2}) describes the change in property $ \chi_\alpha$ due to collisions between species $\alpha$ and $\beta$, but for a particular perturbation in the $\beta$ distribution function $ \Phi_\beta =  \Psi_\beta$. It should be clear that for one-component systems, the bracket integrals are notationally redundant since in this case the $\Gamma$ bracket integral reduces to the matrix elements of the $\Gamma$ collision operator.

The matrix elements of the total collision operator with respect to unprojected kets, which are relevant for analyzing the total change in a quantity due to collisions, can be written in terms of these bracket integrals as
\begin{equation}\label{eq:total-bracket}
    \langle \chi|\Lambda_{\vq k}(z)|\Psi\rangle = \sum_{\alpha,\beta}\left( [\chi,\Psi]_{\alpha \beta}^\Gamma + [\chi,\Psi]_{\alpha \beta}^{\gprime}\right).
\end{equation}
Next, several key properties of the matrix elements and bracket integrals are outlined. Derivations involve lengthy algebra and are deferred to Appendix~\ref{app:invar}. 

First, consider the traditional collisional invariants: mass $m$, momentum $\vq p$, and kinetic energy $\frac{p^2}{2m}$. The mass of each species is a collisional invariant, implying
\begin{equation}
    [m,\Psi]_{\alpha\beta}^\Gamma = 0=[m,\Psi]_{\alpha\beta}^{\gprime},
\end{equation}
and hence the total mass is conserved by collisions:
\begin{equation}
    \langle m |\Lambda_{\vq k}(z)|\Psi\rangle = 0.
\end{equation}
Linear momentum is also a collisional invariant, but only in the long-wavelength limit, meaning
\begin{equation}\label{eq:species-mom-cons}
    \lim_{\vq k \to 0} \left([p_j,\Psi]_{\alpha\beta}^\Gamma +[p_j,\Psi]_{\beta \alpha}^{\gprime}\right) = 0,
\end{equation}
for any Cartesian component $j$.
This equation carries the interpretation that for a given perturbation in the $\alpha$ distribution function, the change in momentum of species $\alpha$ due to collisions with species $\beta$ is equal and opposite to the change in momentum of species $\beta$. The restriction $\vq k \rightarrow 0$ arises because momentum is transported nonlocally by particles interacting through a continuous potential. It follows from Eqs.~(\ref{eq:total-bracket}) and (\ref{eq:species-mom-cons}) that the total linear momentum is conserved by collisions
\begin{equation}
    \lim_{\vq k \to 0}\langle p_j|\Lambda_{\vq k}(z)|\Psi\rangle = 0.
\end{equation}
One may have expected the pseudomomentum $(\vq{p}_\alpha - q_\alpha \vq{r} \times \vq{B})$ to be the relevant invariant for a plasma in an external magnetic field since pseudomomentum, not linear momentum, is conserved in an isolated binary collision. However, the \textit{exact} collision operator in the BBGKY hierarchy conserves linear momentum. This reflects the fact that the collision operator describes only the contribution of the interparticle interaction to the dynamics. While the kinetic equation as a whole conserves pseudomomentum, the collision operator contains only the indirect effects of the magnetic field, which do not impact the linear momentum conservation. 

Kinetic energy is a collisional invariant only in the long wavelength, low-frequency limit,
\begin{equation}\label{eq:species-eng-cons}
     \lim_{\substack{\vq k \to 0 \\z\to 0}}\left([\frac{p^2}{2m},\Psi]_{\alpha\beta}^\Gamma +[\frac{p^2}{2m},\Psi]_{\beta \alpha}^{\gprime}\right) = 0.
\end{equation}
The static limit $z\to 0$ is required because total energy, rather than kinetic alone, is conserved over finite collision durations. Similar to the momentum, the limit $\vq k \rightarrow 0$ accounts for non-local energy exchange. It follows directly that the total kinetic energy is conserved by collisions in these limits
\begin{equation}
     \lim_{\substack{\vq k \to 0 \\z\to 0}}\langle \frac{p^2}{2m}|\Lambda_{\vq k}(z)|\Psi\rangle = 0.
\end{equation}
Expressions for dynamic transport coefficients and equilibrium time correlation functions will be written in terms of the bracket integrals, so they are written in detail here. As shown in Appendix~\ref{app:invar}, one has in the time domain
\begin{multline}
    [ \chi, \Psi]_{\alpha\beta}^\Gamma(\vq k, t)=    -\frac{1}{N}\iint  d\bm \Gamma d \bm{\gprime}\, f_{\eq,\alpha\beta}  \\\times  \left(e^{-i \vq k \cdot \vq r}\,\vq F_{\alpha \beta} \cdot \frac{\partial \chi_\alpha^*}{\partial \vq p}\right) \cdot   e^{-i \overline{\mathcal{L}}_{\alpha \beta}t}\left[e^{i \vq k \cdot \vq r}\,\overline{\vq F}_{\alpha \beta}\cdot \frac{\partial \Psi_\alpha}{\partial \vq p} \right],
\end{multline}
\begin{multline}
     [ \chi, \Psi]_{\alpha\beta}^{\gprime}(\vq k, t)=    \frac{1}{N}\iint  d\bm \Gamma d \bm{\gprime}\, f_{\eq,\alpha\beta}\\ \times \left(e^{-i \vq k \cdot \vq r}\,\vq F_{\alpha \beta} \cdot \frac{\partial \chi_\alpha^*}{\partial \vq p}\right) \cdot e^{-i \overline{\mathcal{L}}_{\alpha \beta}t}\left[e^{i \vq k \cdot \vq r^\prime}\,\overline{\vq F}_{\alpha \beta}\cdot \frac{\partial \Psi_\beta}{\partial \vq p'} \right],
\end{multline}
where $N$ is the total number of particles. By definition, the backwards (with respect to phase functions) propagator  $e^{-i \overline{\mathcal{L}}_{\alpha \beta}t}$ acts in such a way that everything to its right is evaluated at a time $(-t)$ along a trajectory generated by the two-particle Newton-Lorentz equations of motion, where the particles interact through the potential of mean force and the initial conditions are set by the differential $d\bm \Gamma d\bm \Gamma^\prime$. Arguments have been suppressed for brevity, but one should recall that functions with subscript $\beta$ are functions of the primed variables and subscript $\alpha$ of the unprimed variables. 

A different form in terms of the forward propagator $e^{i \overline{\mathcal{L}}_{\alpha \beta}t}$ can be found by exploiting the property $i \overline{\mathcal{L}}_{\alpha \beta} f_{\eq,\alpha \beta} = 0$. One finds
\begin{multline}
     [ \chi, \Psi]_{\alpha\beta}^\Gamma(\vq k, t)=    -\frac{1}{N}\iint  d\bm \Gamma d \bm{\gprime}\, f_{\eq,\alpha\beta} \\ \times  \left(e^{i \vq k \cdot \vq r}\,\overline{\vq F}_{\alpha \beta}\cdot \frac{\partial \Psi_\alpha}{\partial \vq p} \right)\cdot  e^{i \overline{\mathcal{L}}_{\alpha \beta}t} \left[e^{-i \vq k \cdot \vq r}\,\vq F_{\alpha \beta} \cdot \frac{\partial \chi_\alpha^*}{\partial \vq p}\right]
\end{multline}
\begin{multline}
    [ \chi, \Psi]_{\alpha\beta}^{\gprime}(\vq k, t)=    \frac{1}{N}\iint  d\bm \Gamma d \bm{\gprime}\, f_{\eq,\alpha\beta} \\ \times \left(e^{i \vq k \cdot \vq r^\prime}\,\overline{\vq F}_{\alpha \beta}\cdot \frac{\partial \Psi_\beta}{\partial \vq p'} \right) \cdot e^{i \overline{\mathcal{L}}_{\alpha \beta}t}\left[e^{-i \vq k \cdot \vq r}\,\vq F_{\alpha \beta} \cdot \frac{\partial \chi_\alpha^*}{\partial \vq p}\right].
\end{multline}
This can be interpreted as a switch to the Heisenberg picture, though we will refrain from changing notation.

The bracket integrals are straightforward to evaluate numerically. So long as one has a model for the radial distribution function $g_{\eq,\alpha \beta}$, the integral consists of momentum gradients which can be evaluated analytically and a propagator whose effects can be evaluated via the Newton-Lorentz equations of motion. The present forms are computationally expensive (12D integral), but symmetry arguments can be used to greatly reduce the dimensionality. This is shown in Sec.~\ref{sec:app}, where equilibrium time correlation functions are solved for a few example problems.

An interesting feature of the bracket integrals is the asymmetry in the integrand, where both the bare force $\vq F$ and mean force $\overline{\vq F}$ appear. In many ways this is unappealing. It prevents one from writing the integrals in a Boltzmann-like form, with ``post'' and ``pre'' collision properties, and also implies $[\chi, \Psi] \neq [\Psi,\chi]$. However, the asymmetry is a direct result of preserving the exact static correlations, which are known to play an important role at strong coupling~\cite{wallenborn-1985}. A similar asymmetry has been observed previously in generalized Lenard-Balescu equations~\cite{wallenborn-1978, wallenborn-1985, tanaka-1986}.

The asymmetry also sheds light on a common trick in plasma kinetic theory, where one uses a screened potential rather than a bare Coulomb to calculate the cross-section in Boltzmann's equation~\cite{liboff-1959, kihara-1959,muchmore-1984,baalrud-2013, baalrud-2019, stanton-2016}. This approximation is motivated by the equilibrium theory of screening, rather than a self-consistent generalization of Boltzmann's equation, as is done here. Appendix~\ref{app:boltzmann} shows that in the weakly coupled, low-frequency ($z\to0$), long wavelength ($\vq k \to 0$) limits, the bracket integrals presented here are equivalent to the Boltzmann bracket integrals. Hence, in the weakly coupled limit, there is little issue with using a screened potential. However, at moderate and strong coupling conditions, the Boltzmann bracket integrals with a screened potential can only be recovered if the bare force is replaced in an ad hoc manner by a screened (mean) force. This leads to a double counting of certain interactions, as the interaction between any two particles is accounted for once through a binary collision and a second time through static screening. For this reason, the Markovian limit of the kinetic theory presented here differs from the mean force kinetic theory~\cite{baalrud-2019}. 

\section{Equilibrium time correlation functions \label{sec:etcfs}}
Time correlation functions provide a natural framework for describing fluids~\cite{zwanzig-review} as they connect hydrodynamics with experiment, molecular dynamics simulations, and kinetic theory~\cite{kadanoff-1963,hansen-mcdonald}. The equilibrium time correlation function between two phase functions $A$ and $B$ is defined as~\cite{hansen-mcdonald}
\begin{equation}
    \langle B^* A(t)\rangle_{\eq} = \int d\bm \Gamma_0^N f_{\eq}^{[N]} B^*(\bm \Gamma^N_0) [e^{i \mathcal{L}t}A](\bm \Gamma_0^N).
\end{equation}
The quantities that $A$ and $B$ represent will always be defined relative to their equilibrium average, so $\langle A\rangle_{\eq}=0=\langle B\rangle_{\eq}$. To understand how to calculate a time correlation function in kinetic theory, recall that the expectation value of an observable in the Schrodinger picture is
\begin{equation}
    \langle A(t)\rangle = \int d\bm \Gamma^N A(\bm \Gamma^N) e^{-i \mathcal{L}t}f^{[N]}(\bm \Gamma^N;0).
\end{equation}
For a system near equilibrium, the distribution function may be linearized $f^{[N]} = f_{\eq}^{[N]}(1+\Phi^{[N]})$, so that
\begin{equation}
\label{eq:istep}
    \langle A(t)\rangle= \int d\bm \Gamma^N f_{\eq}^{[N]}(\bm \Gamma^N)A(\bm \Gamma^N) e^{-i \mathcal{L}t}\Phi^{[N]}(\bm \Gamma^N;0).
\end{equation}
Here, the facts $\langle A\rangle = 0$ and $\mathcal{L} f_{\eq}^{[N]} = 0$ have been used. Alternatively, one can transform to the Heisenberg picture in the usual way
\begin{equation}
    \langle A(t)\rangle= \int d\bm \Gamma_0^N f_{\eq}^{[N]}\Phi^{[N]}(\bm \Gamma_0^N;0) [e^{i \mathcal{L}t}A](\bm \Gamma_0^N).
\end{equation}
If the initial perturbed distribution function satisfies $\Phi^{[N]}= \lambda B^*$, where $\lambda$ is some constant that ensures $\Phi^{[N]}$ is dimensionless, then $\langle A(t)\rangle = \lambda\langle B^* A(t)\rangle_{\eq}$. Therefore, the equilibrium time correlation function $\langle B^* A(t)\rangle_{\eq}$ can be evaluated by solving the linearized Liouville equation subject to the initial condition $\Phi^{[N]} = \lambda B^*$. This is a fundamental result in linear response theory~\cite{hansen-mcdonald}.

\subsection{One-body additive correlation functions \label{sec:oba}}
A generic equilibrium time correlation function may be rewritten in terms of an initial value problem of the Liouville equation. In the special case $A$ and $B$ are one-body additive, meaning
\begin{equation}
    A(\bm \Gamma^N) = \sum_\alpha\sum_{i=1}^{N_\alpha} a_\alpha (\bm \Gamma_\alpha^i), \quad  B(\bm \Gamma^N) = \sum_\alpha \sum_{i=1}^{N_\alpha} b_\alpha(\bm \Gamma_\alpha^i),
\end{equation}
the correlation function may be written as an initial value problem for the perturbed single-particle distribution function and may therefore be solved with a linearized kinetic equation~\cite{resibois-text}. Examples of one-body additive correlation functions include the dynamic structure factor, kinetic parts of the Green-Kubo relations, and longitudinal and transverse correlation functions. 

The first step towards proving this is to use the fact that all particles of the same species are identical. Starting from Eq.~(\ref{eq:istep}) with $\Phi^{[N]}(\bm \Gamma^N;0)=\lambda B^*(\bm \Gamma^N)$,
\begin{align}
    \langle B^* A(t)\rangle_{\eq} &= \frac{1}{\lambda}\langle \sum_\alpha \sum_{i=1}^{N_\alpha}a_\alpha(\bm \Gamma_\alpha^i) e^{-i \mathcal{L}t} \Phi^{[N]}(\bm \Gamma^N;0)\rangle_{\eq} \\ \label{eq:onen}
    &= \frac{1}{\lambda}\sum_{\alpha} N_\alpha \langle a_\alpha(\bm \Gamma_{\alpha}^1) e^{-i \mathcal{L}t}   \Phi^{[N]}(\bm \Gamma^N;0)\rangle_{\eq}.
\end{align}
Notice that every integral in the ensemble average of Eq.~(\ref{eq:onen}) except the one over particle $1$ of species $\alpha$ may be moved onto $e^{-i \mathcal{L}t}   \Phi^{[N]}(\bm \Gamma^N;0)$:
\begin{equation}
\label{eq:avgn}
     \langle B^* A(t)\rangle_{\eq}  = \frac{1}{\lambda}\sum_\alpha  N_\alpha\int d\bm \Gamma_{\alpha}^1  \, a_\alpha(\bm \Gamma_\alpha^1) \langle e^{-i \mathcal{L}t} \Phi^{[N]}\rangle_{\eq,\not{\alpha}\not{1}}.
\end{equation}
Then, by definition of the reduced distribution functions, 
\begin{equation}
    N_\alpha\langle e^{-i \mathcal{L}t} \Phi^{[N]}(0)\rangle_{\eq,\not{\alpha}\not{1}} = n_\alpha f_{\M,\alpha}(\vq p_\alpha^1) \Phi_\alpha^1(\bm \Gamma_\alpha^1;t),
\end{equation}
where the initial value is
\begin{equation}
    \Phi_\alpha^1(\bm \Gamma_\alpha^1;0)   = \lambda \tilde b^*(\bm \Gamma_\alpha^1),
\end{equation}
 and $\tilde b^*(\bm \Gamma)$ is defined by
\begin{equation}\label{eq:oba-init}
    \tilde b_\alpha^*(\bm \Gamma) \equiv  b_\alpha^*(\bm \Gamma) + \sum_\beta n_\beta \int d\bm{\gprime} f_{M,\beta}(\vq p') h_{\eq,\alpha \beta}(|\vq r - \vq r'|) b_\beta^*(\bm \Gamma').
\end{equation}
Here, $h_{\eq,\alpha \beta} \equiv g_{\eq, \alpha \beta}-1$ is the total correlation function~\cite{hansen-mcdonald}.

For the correlation functions considered in this work, the Maxwellian average of $a_\alpha$ and $b_\alpha$ is zero at all positions and for each species. This implies $\tilde b_\alpha^*(\bm \Gamma) = b_\alpha^*(\bm \Gamma)$ and that all initial irreducible two-particle correlations (quantities like $\Phi_{\alpha \beta}^{ij}(t=0)$) are zero. Furthermore, owing to translational invariance, it is sufficient to consider one-body additive observables with plane-wave spatial dependence $e^{-i \vq k \cdot \vq r}$~\cite{hansen-mcdonald}. With these assumptions and considering a Laplace transform in time, one finds using Eq.~(\ref{eq:avgn}) that for a system of kinetic equations of form
\begin{equation}
    [z+\mathcal{K}_{\vq k}(z)]|\Phi_{\vq k}(z)\rangle = |\Phi_{\vq k}(t=0)\rangle,
\end{equation}
the Laplace transform of an equilibrium time correlation function between two one-body additive functions is
\begin{equation}
\label{eq:oba-cf}
     \langle B^* A(z)\rangle_{\eq}  = N \langle a_{\vq k}^*| \frac{1}{z+\mathcal{K}_{\vq k}(z)}| b_{\vq k}^*\rangle,
\end{equation}
where $a_{\vq k}(\vq p)$ and $b_{\vq k}(\vq p)$ are defined by the relation
\begin{equation}
    a(\bm \Gamma) = a_{\vq k}(\vq p)e^{-i \vq k \cdot \vq r} \quad \mathrm{and} \quad b(\bm \Gamma) = b_{\vq k}(\vq p)e^{-i \vq k \cdot \vq r}.
\end{equation}
As an example, consider the longitudinal current correlation function~\cite{hansen-mcdonald}
\begin{equation}
    C_L(\vq k, t) = \frac{1}{N} \langle j_L^*(\vq k)j_L(\vq k, t)\rangle_{\eq},
\end{equation}
where
\begin{equation}
    j_L(\vq k) = \sum_\alpha \sum_{i=1}^{N_\alpha} \frac{\hat{\vq k}\cdot \vq p_\alpha^i}{m_\alpha} e^{-i \vq k \cdot \vq r_\alpha^i}.
\end{equation}
From Eq.~(\ref{eq:oba-cf}), it follows that the Laplace transform of $C_L(k, t)$ is given exactly in terms of a kinetic equation by
\begin{equation}
    C_L(\vq k, z) = \left \langle \frac{\hat{\vq k}\cdot \vq p}{m}\Bigg|\frac{1}{z+\mathcal{K}_{\vq k}(z)}\Bigg| \frac{\hat{\vq k}\cdot \vq p}{m}\right \rangle.
\end{equation}
This can be evaluated using the Galerkin method outlined in Section~\ref{sec:galerkin}.

\subsection{Tagged-particle correlation functions \label{sec:tpc}}
Another important class of correlation functions are tagged-particle functions, where
\begin{equation}
    A= B = a(\bm \Gamma_\alpha^i).
\end{equation}
The most important correlation functions of this form are the velocity autocorrelation function, where $a=\vq p_\alpha^i/m_\alpha$, and self intermediate scattering function, where $a=e^{-i \vq k \cdot \vq r_\alpha^i}$. 

Importantly, we cannot identify $\Phi^{[N]}(0)= \lambda B(\bm \Gamma)$ within the original multi-species description because $B$ lacks exchange symmetry with respect to particles of species $\alpha$. This symmetry was used in deriving the multi-species BBGKY hierarchy and kinetic equation. A simple way around this problem is to relabel particle $i$ of species $\alpha$ to instead be the one and only member of a fictitious species $\alpha^\prime$ (with $n_{\alpha'}=1/V$). Exchange symmetry in the initial perturbation is then restored and all of the kinetic theory developed here remains valid. 

From here, one can follow essentially the same procedure as in Sec.~\ref{sec:oba}, but with several significant simplifications. Unlike the one-body additive case, in which spatial correlations influence the initial perturbation to the distribution function [Eq.~(\ref{eq:oba-init})], here one finds the simpler initial condition 
\begin{equation}
    \Phi_{\alpha'}^1(\bm \Gamma_{\alpha'}^1) = \lambda a^*(\bm \Gamma_{\alpha'}^1).
\end{equation}
Additionally, a perturbation in species $\alpha^\prime$ has a negligible impact on the remaining species in the system in the thermodynamic limit ($N,V\to \infty$ at fixed $n_\beta$). Therefore, the only collision term in the entire system of kinetic equations which is non-negligible is $\sum_{\beta \neq \alpha^\prime}\Lambda_{\alpha^\prime \beta}^\Gamma \Phi_{\alpha^\prime}$ in the evolution equation for $\Phi_{\alpha^\prime}$. The condition $\beta \neq \alpha^\prime$ is arises because the one particle of species $\alpha^\prime$ cannot collide with itself. Similarly, all mean-field terms are zero.

With these simplifications, we find 
\begin{equation}
\label{eq:tcf_ip}
    \langle  a^*(\bm \Gamma_\alpha^i)e^{i \mathcal{L}t} a(\bm \Gamma_\alpha^i) \rangle_{\eq} = x_\alpha^{-1}\langle a_{\vq k}^*| \frac{1}{z+\mathcal{K}_{\alpha,\vq k}^s(z)}| a_{\vq k}^*\rangle_\alpha
\end{equation}
where the tagged-particle operator
\begin{equation}
   \mathcal{K}_{\alpha,\vq k}^s(z) = i \mathcal{L}_{\alpha,\vq k} -  \sum_{\beta}\Lambda_{\alpha \beta,\vq k}^\Gamma(z).
\end{equation}
Note that all reference to the fictitious species $\alpha^\prime$ has been removed in favor of a modified $\mathcal{K}^s_{\alpha,\vq k}$ operator and the projected ket. 

\section{Applications\label{sec:app}}
In this section, the non-Markovian kinetic equation is applied to calculate the velocity autocorrelation function (VACF) in an ultracold neutral plasma, the VACF in a strongly magnetized one-component plasma, and the dynamic electrical conductivity in a two-component plasma. In all three cases, for numerical evaluation we choose a Sonine-spherical harmonic basis~\cite{kumar-1966}:
\begin{equation}
\label{eq:nlm-basis}
    \psi_{\alpha,nlm}(\vq p) = N_{nl}\,\tilde{p}_\alpha^l S_{l+1/2}^{(n)}(\tilde{p}_\alpha^2)  Y_l^m(\hat{\vq p})
  \end{equation}
  where $\tilde{p}_{\alpha} = p/\sqrt{2m_\alpha k_\B T}$, $Y_l^m$ are spherical harmonics, the Sonine polynomials are
  \begin{equation}
    S_{p}^{(q)}(x) = \sum_{s=0}^q \frac{\Gamma(p+q+1)}{(q-s)!s!\,\Gamma(p+s+1)}(-x)^s,
\end{equation}
  and the normalization is
  \begin{equation}
      N_{nl} = \sqrt{\frac{2\pi^{3/2}n!}{\Gamma(n+l+3/2)}}.
  \end{equation}
    This basis is a convenient choice for several reasons. The functions are orthonormal under the Maxwellian-weighted inner product
    \begin{equation}
      \langle n^\prime l^\prime m^\prime|nlm\rangle = \delta_{nn^\prime} \delta_{ll^\prime} \delta_{m m^\prime},
  \end{equation}
    the lowest order basis functions map directly onto the standard macroscopic fluid variables and fluxes, and rapid convergence in the polynomial expansion is often observed. Indeed, a large part of the motivation for Sonine polynomials is that they are exact eigenfunctions of the Boltzmann collision operator for the special case that the molecules interact through a $r^{-4}$ potential (Maxwell molecules)~\cite{ferziger-kaper}. 

    In addition to the basis representation, numerical evaluation of the kinetic equation requires a model for the radial distribution function. For this we use the hypernetted-chain (HNC) approximation, which is well-converged at the conditions studied here~\cite{ng-1974}.
    
    Throughout this section, we compare the results with predictions of the Boltzmann equation. We choose this comparison because our theory is a time-dependent generalization of the Boltzmann equation. However, any Markovian kinetic equation would exhibit similar scaling at high-frequencies. The Boltzmann predictions are obtained simply by replacing the collision operators $\Lambda^\Gamma(z)$ and $\Lambda^{\gprime}(z)$ in our expressions with the linearized, frequency-independent Boltzmann collision operators and evaluating in the standard manner~\cite{ferziger-kaper}.   
    
\subsection{Velocity autocorrelation function in an ultracold neutral plasma\label{sec:vacf_ultracold}}
In this section, we use the kinetic theory to predict the velocity autocorrelation function (VACF) in a strongly coupled ultracold neutral plasma and compare with the experimental measurements of Strickler et al~\cite{strickler-2016}. These plasmas are near-perfect realizations of the Yukawa one-component plasma model, in which ions interact through a screened potential $\phi(r)=\phi_C(r) e^{-\kappa r/a}$, where the screening parameter $\kappa=a/\lambda_\D$ and $\phi_C$ is the Coulomb potential. The electrons are not treated dynamically, but are responsible for setting the screening length in the effective ion-ion potential. The YOCP model is completely characterized by the coupling strength $\Gamma$ and screening parameter $\kappa$.

In an unmagnetized, single-component plasma, the velocity autocorrelation function $Z(t)$ is 
\begin{equation}
    Z(t) = \frac{1}{3}\langle \vq v_1(t) \cdot \vq v_1(0)\rangle_{\eq},
\end{equation}
and therefore its Laplace transform in terms of the kinetic equation and basis functions is
\begin{equation}
\label{eq:vacf_unsimplified}
  Z(z) =  \frac{k_\B T}{3m} \sum_{m=-1}^1\langle 01m| \frac{1}{z-\Lambda^\Gamma(z)}|  01m\rangle.
\end{equation}
The mass $m$ in the pre-factor on the left should not be confused with the spherical harmonic index $m$ which appears in the bra and ket. Throughout this section the distinction between these two quantities will not be made notationally but should be obvious in context. 

Neither the single-particle Liouville operator nor mean-field term appear in Eq.~(\ref{eq:vacf_unsimplified}) because they vanish in the limit $\vq k \rightarrow 0$, and it is to be understood that $\Lambda^\Gamma$ is simply $\lim_{\vq k \to 0}\Lambda_{\vq k}^\Gamma$. This definition coincides with Eq.~(\ref{eq:coll_gam}), so long as $B$ in Eq.~(\ref{eq:coll_gam}) is taken to be independent of $\vq r$. 

Rotational invariance can be used to simplify Eq.~(\ref{eq:vacf_unsimplified}) and the Galerkin system used to solve it. We first introduce the generator of rotations in phase-space
\begin{equation}
    \vq J = - i(\vq p \times \nabla_{\vq p}),
\end{equation}
defined such that $R(\theta, \hat{\vq n})|\Psi\rangle=e^{-i\theta \hat{\vq n}\cdot \vq J}|\Psi\rangle$ rotates $|\Psi\rangle$ by an angle $\theta$ about the $\hat{\vq n}$ axis. This definition was chosen so that $\vq J$ is Hermitian under the inner product. Then it is straightforward to prove that the commutator between the collision operator and $\vq J$ vanishes, i.e., that $[\Lambda^\Gamma(z), \bm{{J}}]=0$. To prove, one simply notes that in the absence of $\vq k$ and $\vq B$ the ``integrand'' of $\Lambda^\Gamma(z)$ (equilibrium weight and pair interaction operator) is invariant under a simultaneous rotation of the variables $\vq r, \vq r^\prime, \vq p, \vq p^\prime$, and the Jacobian of such a transformation is 1.

It follows directly from rotational invariance that the matrix elements of the collision operator are diagonal in $l$ and $m$, i.e.,
\begin{equation}
    \langle n^\prime l^\prime m^\prime | \Lambda^\Gamma(z)|nlm\rangle \propto \delta_{ll^\prime}\delta_{mm^\prime},
\end{equation}
and entirely independent $m$. The only non-trivial index is $n$. This greatly simplifies the Galerkin system, which was written out quite generally in Eq.~(\ref{eq:coeff_system}). It collapses into
\begin{equation}
\label{eq:vacf_ucnp_system}
    \delta_{n^\prime 0} = \sum_{n=0}^{n_{\mathrm{max}}} c_n(z)\langle n^\prime|[z-\Lambda^\Gamma(z)]|n\rangle
\end{equation}
where we have written for short-hand
\begin{equation}
    |n\rangle \equiv |n10\rangle.
\end{equation}
In Eq.~(\ref{eq:vacf_ucnp_system}), $n^\prime = 0,1,\dots,n_{\mathrm{max}}$. The system of equations can be solved for $c_0(z)$, which is then used to obtain 
 \begin{equation}
   Z(z)  = \frac{k_\B T}{m}c_0(z).
 \end{equation}
 The coefficient $c_0(z)$ is sensitive to the order $n_{\mathrm{max}}$. It is difficult to know a priori how large $n_{\mathrm{max}}$ must be for convergence. In general, it is highly problem-dependent, and therefore a standard strategy is to gradually increase $n_{\mathrm{max}}$ until one sees a negligible correction. For the specific correlation function and conditions relevant to Ref.~\cite{strickler-2016}, we have found simply through numerical evaluation that $n_{\mathrm{max}}=0$ is well converged. The relevant integrals for order $n_{\mathrm{max}}=1$ are worked out in Appendix~\ref{sec:app-cond} and will prove relevant for a later comparison with molecular dynamics simulations, but offer no observable correction to the experimental comparison. Such rapid convergence of the Sonine polynomial expansion seems to be a characteristic feature of strong coupling, as it has been observed in calculations of static transport coefficients with mean force kinetic theory as well~\cite{baalrud-2014,levan-2026}. 

To order $n_{\mathrm{max}}=0$,
\begin{equation}
\label{eq:vacf-def}
  Z(z) = \frac{k_\B T}{m} \frac{1}{z-\langle  0|\Lambda^\Gamma(z)| 0\rangle}.
\end{equation}
Inverting the Laplace transform, we find a memory function equation in the time domain
\begin{equation}
\label{eq:vacf_mem}
    \frac{\partial \tilde{Z}(t)}{\partial t} = - \int_0^td\tau M(t-\tau) \tilde Z(\tau),
\end{equation}
where
\begin{equation}
   \tilde Z(t) \equiv Z(t)/Z(0)= \frac{m}{k_\B T} Z(t)
\end{equation}
is the normalized velocity autocorrelation function, and the memory function is
\begin{equation}
    M(t) = -\langle  0|\Lambda^\Gamma(t)| 0\rangle.
\end{equation}
Appendix~\ref{app:coll_ultracold} shows that by applying various symmetries of two-body dynamics the memory function can be expressed as
\begin{multline}
\label{eq:ppbracket}
         M(t)=    \frac{8\pi^2 n}{3mk_\B T}\iiint  d\rho dp_\rho d\theta \,  f_{\M\mu}(p_\rho) g_{\eq}(\rho)   \\ \times \rho^2 p_\rho^2 \sin \theta \,  \overline{\vq F}(\bm \rho) \cdot \vq F ( \bm \rho(t)).
    \end{multline}
    where $\rho$ is the magnitude of the relative position, $p_\rho$ the magnitude of the relative momentum, and $\theta$ the angle between $\vq p_\rho$ and $\bm \rho$. The reduced mass Maxwellian is
    \begin{equation}
        f_{\M \mu}(p_\rho) = \left( 2\pi \mu k_\B T\right)^{-3/2} \exp(-p_\rho^2/2\mu k_\B T),
    \end{equation}
    where for this problem $\mu =m/2$. The initial value $M(0)$ predicted here recovers the exact, known sum rule~\cite{boon-text}. This is a direct result of preserving the exact static correlations in the BBGKY hierarchy.

    The time-dependence in Eq.~(\ref{eq:ppbracket}) was evaluated by solving Newton's equation of motion for the relative position $\mu \ddot{\bm \rho}(t)=\overline{\vq F}(\bm \rho(t))$, subject to the initial conditions $\rho(0)=\rho$, $p_\rho(0)=p_\rho$, and $\theta(0)=\theta$. The integrand is unaffected by the remaining three initial conditions. The velocity autocorrelation function is therefore calculated by first evaluating the memory function Eq.~(\ref{eq:ppbracket}), then using $M$ to solve for $\tilde{Z}(t)$ in Eq.~(\ref{eq:vacf_mem}). 
    
    Here, we perform this calculation for a strongly coupled Yukawa one-component plasma (YOCP) across four sets of ($\Gamma$, $\kappa$) parameters to compare with the experimental measurements of Strickler et al~\cite{strickler-2016}. In these experiments, an optical pump-probe technique was used to measure the time-resolved average velocity of a tagged set of ions, a quantity directly proportional to the velocity autocorrelation function provided that the initial perturbation to the distribution function satisfies
    \begin{equation}\label{eq:vacf-init}
        |\Phi(t=0)\rangle \propto |0\rangle, 
    \end{equation}
    as follows from the fluctuation-dissipation theorem~\cite{strickler-2016}. Because the plasma expands during each measurement, $\overline{\Gamma}$ and $\overline{\kappa}$ denote the coupling strength and screening parameter averaged over the duration of the experiment. Effects of the expansion are not treated in the theory calculation, since the expansion is likely relatively small over the timescale of the measurements (see Fig.~6 of Ref.~\cite{strickler-2016}). Accordingly, the bare force is taken to be the Yukawa force evaluated with the averaged screening parameter,
   \begin{equation}
       F_{\textrm{YOCP}}(\rho) = \frac{e^2}{4\pi \epsilon_0 \rho^2}\exp(-\overline \kappa \rho/a) (1+\overline \kappa \rho/a).
   \end{equation}
   The radial distribution function $g_{\eq}(\rho)$, which determines the mean force, is computed at $\overline \Gamma$ and $\overline \kappa$ using the hypernetted chain approximation (HNC)~\cite{ng-1974}. 
   
   \begin{figure}
       \centering
       \includegraphics[]{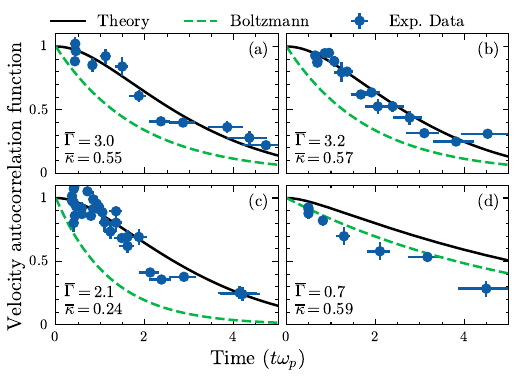}
       \caption{Normalized velocity autocorrelation function (VACF) in a strongly coupled ultracold neutral plasma. Black solid lines show the prediction of the kinetic theory developed in this work [Eq.~(\ref{eq:vacf_mem}) and Eq.~(\ref{eq:ppbracket})], green dashed lines show the Boltzmann equation prediction found from substituting the Boltzmann collision operator into Eq.~(\ref{eq:vacf-def}), and the blue data points are from the experimental measurements of Strickler et al. (Ref.~\cite{strickler-2016}).}
       \label{fig:ucnp-vacf}
   \end{figure}

   A comparison between the theory prediction, experimental data, and the Boltzmann equation is shown in Fig.~\ref{fig:ucnp-vacf}. Good agreement between theory and experimental measurements is observed for the moderate to strongly coupled conditions ($\overline{\Gamma}=2.1-3.2$) in panels (a)-(c). Particularly important is the agreement at early times, where non-Markovian behavior is evident in the delay over roughly one inverse plasma frequency ($\omega_p^{-1}$) before the VACF decays significantly. In contrast, the Boltzmann equation, like any Markovian kinetic theory, cannot capture this early-time behavior, predicting instead an immediate exponential decay starting from $t=0$. It also predicts too fast of a decay because the plasmas in panels (a)-(c) lie outside its regime of validity ($\Gamma \ll 1$). 

   Relatively poor agreement is shown between theory and experiment for the run at the weakest coupling strength ($\overline{\Gamma} = 0.7$) shown in panel (d). Unlike the more strongly coupled cases, this plasma was prepared using grating-induced ion-acoustic-wave heating~\cite{strickler-2016}. Residual (undamped) wave motion can introduce additional Doppler broadening into the spectra used to infer the ion temperature (and thus $\overline{\Gamma}$), and also excite higher-order velocity perturbations that violate the assumed initial condition in Eq.~(\ref{eq:vacf-init}). Together with the close agreement between theory and first-principles molecular dynamics simulations at weak coupling demonstrated below, these factors suggest the discrepancy in panel (d) stems from experimental complications not considered in the theory, rather than a breakdown of the theory itself at weaker coupling.

    To validate the theory at weak coupling and demonstrate its breakdown at strong coupling, we compare its predictions with first-principles molecular dynamics (MD) simulations of the YOCP across coupling regimes. Theory evaluation proceeds in the same manner as before, except that at $\Gamma = 0.1$ it is necessary to evaluate up to order $n_{\mathrm{max}}=1$ in Eq.~(\ref{eq:vacf_ucnp_system}). The dimensional reduction of the relevant bracket integrals is given in Appendix~\ref{sec:app-cond}.

\begin{figure}
        \centering
        \includegraphics[]{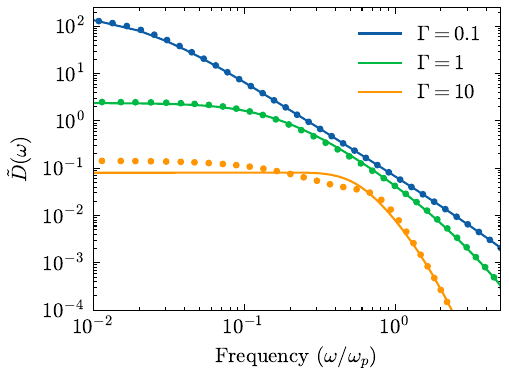}
        \caption{Dynamic, dimensionless self-diffusion coefficient in a YOCP at $\kappa =1$ as computed from the theory developed here (solid lines) and MD simulations (data points). Comparisons are shown at Coulomb coupling strengths of $\Gamma=0.1$ (blue) $\Gamma = 1$ (green) and $\Gamma = 10$ (orange).}
        \label{fig:D-gamma}
    \end{figure}

    A comparison between the theory and MD at $\Gamma = (0.1, 1,10)$ and $\kappa = 1$ for the dynamic, dimensionless self-diffusion coefficient, defined by
    \begin{equation}
        \tilde D(\omega) \equiv \Re\frac{ Z(z)}{a^2 \omega_p}|_{z=-i\omega + 0^+},
    \end{equation}
    is shown in Fig.~\ref{fig:D-gamma}. At weak to moderate coupling ($\Gamma = 0.1$ and $\Gamma = 1$), the theory shows excellent agreement with MD across the entire frequency spectrum. However, at $\Gamma = 10$, qualitatively different behavior is observed around $\omega \approx \omega_p$ and the theory underpredicts the $\omega \to 0$ value by $\sim43\%$. This breakdown of the theory at strong coupling stems from the closure to the BBGKY hierarchy. 

   To our knowledge, this is the first kinetic theory capable of describing correlation functions from weak to moderate coupling with quantitative accuracy. Previous kinetic theories accurately predict the static self-diffusion coefficient (time integral of the VACF) at moderate coupling~\cite{baalrud-2013, stanton-2016}, but since they are Markovian, they predict an early-time exponential decay of the velocity autocorrelation function that is not supported by the measurements. Sum-rule based approaches are also often used to analyze the time-dependence of correlation functions~\cite{nagano-1980, arkhipov-2010}, but these approaches are only valid at very early times and offer little physical insight.

   \subsection{Velocity autocorrelation function in a strongly magnetized one-component plasma}
   The results of the previous section will now be generalized to include a strong magnetic field so that a comparison with molecular dynamics simulations of the VACF in a strongly magnetized one-component plasma can be made~\cite{vidal-2021}. An immediate complication is that there are three independent velocity autocorrelation functions in a magnetized system. For a magnetic field $\vq B = B\hat{\vq z}$, one finds using Eqs.~(\ref{eq:tcf_ip}) and (\ref{eq:nlm-basis}) that
     \begin{equation}
    Z_\parallel(z) = \frac{k_\B T}{m}\langle 010| \frac{1}{z+\mathcal{K}(z)}|010\rangle,   
  \end{equation}
  \begin{multline}
     Z_\perp(z) = \frac{k_\B T}{2m}\biggl(\langle 011| \frac{1}{z+\mathcal{K}(z)}|011 \rangle \\ +\langle  01(-1)| \frac{1}{z+\mathcal{K}(z)}|01(-1) \biggr),
  \end{multline}
\begin{multline}
       Z_\wedge(z) = \frac{ik_\B T}{2m}\biggl(\langle01(-1)| \frac{1}{z+\mathcal{K}(z)}|01(-1) \rangle \\-\langle 011| \frac{1}{z+\mathcal{K}(z)}| 011\rangle\biggr).
   \end{multline}
  where
  \begin{equation}
      \mathcal{K}(z)=\frac{q}{m}(\vq p \times \vq B) \cdot \frac{\partial}{\partial \vq p} - \Lambda^\Gamma(z).
  \end{equation}
   It is necessary to consider the matrix elements of the reduced propagator with respect to the basis functions.
  The matrix $z$ is diagonal, and one can show
  \begin{equation}
      \langle n^\prime l^\prime m^\prime|\frac{q}{m}(\vq p \times \vq B) \cdot \nabla_{\vq p}|nlm\rangle = -\omega_c im\, \delta_{nn^\prime} \delta_{ll^\prime} \delta_{mm^\prime}
  \end{equation}
  where $\omega_c = qB/m$. All difficulty lies in the matrix elements of the collision operator. 
  
  It is first useful to derive a few properties of the matrix elements of the collision operator. The collision operator satisfies axial and parity symmetry:
  \begin{equation}
      [\Lambda^\Gamma(z),J_z] = 0 \quad \mathrm{and} \quad [\Lambda^\Gamma(z),P]=0
  \end{equation}
  where $P|\Psi\rangle = |\Psi(-\vq p)\rangle$ defines the parity operator $P$. These follow directly from the fact that the equilibrium weight and pair interaction operator contained in $\Lambda^\Gamma(z)$ are both invariant under a simultaneous rotation about $\hat{\vq z}$ or parity transformation of $\vq r, \vq r^\prime, \vq p, \vq p^\prime$, and that such a change in the dummy variables $\vq r, \vq r^\prime,$ and $\vq p^\prime$ leaves the differential $d\vq r d\bm \Gamma^\prime$ unchanged.
  Using $J_z|nlm\rangle = m|nlm\rangle$ and $P|nlm\rangle = (-1)^l|nlm\rangle$, one finds that axial symmetry implies
  \begin{equation}
      \langle n^\prime l^\prime m^\prime|\Lambda^\Gamma(z)|nlm\rangle \propto \delta_{mm^\prime}.
  \end{equation}
  and parity symmetry enforces $l+l^\prime$ is even. 
  
  Additionally, since the only complex quantities in the matrix elements of the collision operator are in the exponentials of the spherical harmonics and the frequency $z$, 
  \begin{equation}
      \langle n^\prime l^\prime m|\Lambda^\Gamma(z)|nlm\rangle = \langle n^\prime l^\prime (-m)|\Lambda^\Gamma(z^*)|nl(-m)\rangle^*.
  \end{equation}
  These relations can be used to greatly simplify the Galerkin system, which will be written in terms of the matrix 
  \begin{equation}
      M_{n^\prime l^\prime,nl}^{(m)}(z) = (z-im\omega_c) \delta_{nn^\prime} \delta_{ll^\prime} - \Lambda_{n^\prime l^\prime,nl}^{(m)}(z),
  \end{equation}
  where
  \begin{equation}
      \Lambda_{n^\prime l^\prime,nl}^{(m)}(z) = \langle n^\prime l^\prime m|\Lambda^\Gamma(z)|nlm\rangle.
  \end{equation}
  With these symmetry properties, the Galerkin method from Eq.~(\ref{eq:coeff_system}) yields
  \begin{gather}
     Z_\parallel (z) = \frac{k_\B T}{m} c_{01}^{(0)}(z)\\ \label{eq:zperp_c}
      Z_\perp(z) = \frac{k_\B T}{2m} \left(c_{01}^{(1)}(z) + [c_{01}^{(1)}(z^*)]^*\right) ,\\
      Z_\wedge(z) = \frac{ik_\B T}{2m} \left([c_{01}^{(1)}(z^*)]^*-c_{01}^{(1)}(z) \right) ,
  \end{gather}
  where $c_{01}^{(m)}(z)$ is determined from the system of equations
  \begin{equation}
      \sum_{n,l}M_{n^\prime l^\prime ,nl}^{(m)}(z) c_{nl}^{(m)}(z) = \delta_{n^\prime0} \delta _{l^\prime 1},
  \end{equation}
  for $l,l^\prime = 1,3,\dots,l_{\mathrm{max}}$ and $n,n^\prime = 0,1,\dots,n_{\mathrm{max}}$. 

Here we evaluate the frequency-dependent, dimensionless, perpendicular self-diffusion coefficient, defined by
\begin{equation}
    \tilde D_\perp(\omega) \equiv \Re\frac{ Z_\perp(z)}{a^2 \omega_p}|_{z=-i\omega + 0^+} .
\end{equation}
Similar to the case of strong coupling, we find that at strong magnetization, the lowest order approximation $l_{\mathrm{max}}=1$ and $n_{\mathrm{max}}=0$ is sufficient for quantitative agreement with the MD data. This is consistent with the Jose-Baalrud kinetic theory of strongly magnetized plasmas~\cite{jose-2020, jose-2023, jose-2025}. In this approximation,
  \begin{equation}
  \label{eq:c011}
      c_{01}^{(1)}(z) =\frac{1}{z-i\omega_c-\Lambda_{01,01}^{(1)}(z)}.
  \end{equation}
In Appendix~\ref{app:bfield}, it is shown that
\begin{multline}
    \Lambda_{01,01}^{(1)}(t)=    -\frac{n}{2m}\iint d\bm \rho d\vq p_\rho\, f_{\M\mu}(p_\rho) g^\prime_{\eq}(\rho)   \\ \times \left[\left(\frac{\rho_x}{\rho} + i \frac{\rho_y}{\rho}\right)(F_x(t) - i F_y(t))\right],
\end{multline}
  where time-dependence in the bare (Coulomb) forces $F_x(t)$ and $F_y(t)$ is generated by the two-particle Newton-Lorentz equations of motion in an external magnetic field $\vq B=B\hat{\vq z}$, with interactions mediated by the potential of mean force and initial conditions set by $d\bm \rho d\vq p_\rho$. The integral is evaluated using Monte Carlo integration with importance sampling of $\vq p_\rho$ according to the Maxwellian weight and $\bm \rho$ according to the $\rho^2 g'_{eq}(\rho) \sin \theta_\rho$ weight. The result is Fourier transformed to obtain $\Lambda_{01,01}^{(1)}(\omega)$, which using Eq.~(\ref{eq:zperp_c}) and Eq.(\ref{eq:c011}), is used to solve for $\tilde{D}_\perp(\omega)$. 
  
\begin{figure}
    \centering
\includegraphics{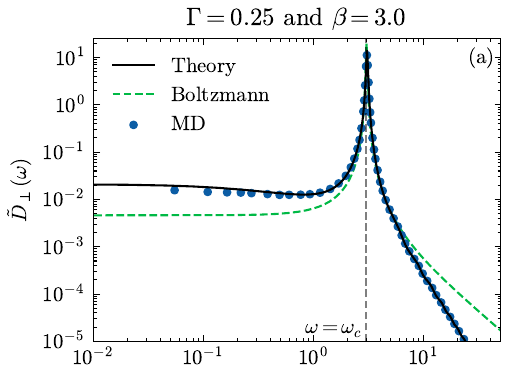}
\includegraphics{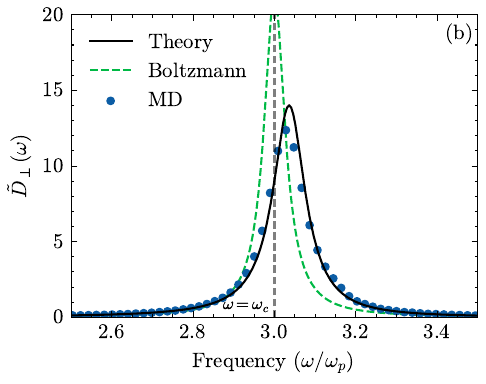}

    \caption{Dynamic, dimensionless perpendicular self-diffusion coefficient $\tilde{D}_\perp(\omega)$ at $\Gamma = 0.25$, $\beta=3$ in an OCP as computed from MD (blue data points), our theory (black solid line) and the Boltzmann equation (green dashed line). Plot (a) spans low to high frequencies and plot (b) is zoomed in around the gyrofrequency to demonstrate a shift in the peak of $\tilde{D}_\perp(\omega)$ to slightly above the gyrofrequency.}
    \label{fig:mag}
\end{figure}

    A comparison between the model prediction, MD simulation, and the prediction of the Boltzmann equation for $\tilde{D}_\perp(\omega)$ at $\Gamma = 0.25$ and $\beta = 3.0$ in the strongly magnetized OCP is shown in Fig.~\ref{fig:mag}. Figure~\ref{fig:mag}(a), shows good agreement between the theory and MD across all frequencies. The Boltzmann equation fails at high frequencies due to the neglect of memory effects and at low frequencies due to the neglect of $\vq B$ in the collision operator. Of course, it is not meant to work in either of these regimes so this is not surprising. In Fig.~\ref{fig:mag}(b), the peak of $D_\perp(\omega)$ around $\omega_c$ is shown. Notably, there is a slight shift in the position of the peak to above the gyrofrequency, which is captured by our theory but not by the Boltzmann equation. This shift has been previously observed when computing the drag force in a strongly magnetized plasma, and was referred to as ``gyrofriction''~\cite{JosePOP2021}. 

The quantitatively accurate prediction of $D_\perp(\omega)$ shown here is a novel result even in the limit $\omega \to 0$. To understand why retaining memory is necessary for this calculation, it is helpful to express $D_\perp \equiv \lim_{\omega \to 0} D_\perp(\omega)$ in terms of the mean-squared displacement of a particle's perpendicular position~\cite{hansen-mcdonald}
\begin{equation}
    D_\perp = \lim_{t\to \infty} \frac{\langle | \vq r_\perp(t) -\vq r_\perp(0)|^2\rangle}{4t}.
\end{equation}
The perpendicular position can be decomposed into a guiding center $\vq R_{\mathrm{gc},_\perp}$ and gyroradius vector $\vq r_c$ as
\begin{equation}\label{eq:brelations}
    \vq r_\perp(t) = \vq R_{\mathrm{gc}, \perp}(t) + \vq r_c(t).
\end{equation}
where
\begin{equation}
    \vq r_c(t) \equiv \frac{\hat{\vq z}\times \vq v_\perp(t)}{\omega_c}.
\end{equation}
Let $\Delta A(t) \equiv A(t) - A^{(0)}(t)$ be the deviation of any quantity $A(t)$ from its value along a non-interacting cyclotron trajectory $A^{(0)}(t)$ and note that the unperturbed guiding center satisfies $\vq R_{\mathrm{gc},\perp}^{(0)}(t) = \vq R_{\mathrm{gc},\perp}^{(0)}(0)$. 
Since $|\vq r_c(t)|$ is bounded for all times, it follows that 
\begin{equation}
    D_\perp = \lim_{t\to \infty} \frac{\langle |\Delta \vq R_{\mathrm{gc},\perp}(t) |^2\rangle}{4t}. 
\end{equation}
Subtracting the unperturbed trajectory from Eq.~(\ref{eq:brelations}) isolates two mechanisms by which a particle's guiding center moves across magnetic field lines:
\begin{align}\label{eq:rgc-spatial}
  \Delta \vq R_{\mathrm{gc},\perp}(t) =& \Delta \vq r_\perp(t) - \Delta \vq r_c(t) \\ \label{eq:rgc-velo}
  =& \int_0^{t} \Delta \vq v_\perp(t') dt' + \frac{\Delta \vq v_\perp(t)\times \hat{\vq b}}{\omega_c},
\end{align}
In a binary collision, $\Delta \vq r_\perp(t)$ arises from an $\vq E\times \vq B$ drift that is accumulated \textit{during} an encounter, whereas $\Delta \vq r_c(t)$ arises from collisional perpendicular velocity scattering. Accounting for both contributions simultaneously requires either a non-local collision operator that tracks the spatial shifts in Eq.~(\ref{eq:rgc-spatial}), or, as done in this work, a non-Markovian collision operator that tracks the time-history of $\Delta \vq v_\perp(t)$ during an encounter [Eq.~(\ref{eq:rgc-velo})]. 

Previous Markovian theories of strongly magnetized plasmas naturally isolate one of the two contributions to perpendicular diffusion. First, the generalized Boltzmann theory of Jose \textit{et al}~\cite{jose-2020} incorporates the magnetic field directly into binary collision trajectories for input to a Markovian, spatially local collision operator. In this framework, perpendicular diffusion arises solely from the velocity shift between pre- and post-collision states. This accounts for the velocity scattering contribution $\Delta \vq r_c(t)$, while leaving out the spatial shift $\Delta \vq r_\perp(t)$ that becomes dominant at strong magnetization. Accounting for the spatial shift in a Markovian model requires a non-local description that tracks these spatial jumps. 

Dubin developed such a model, focusing on the limits of extreme magnetization and weak coupling~\cite{Dubin-1997}.  He took a guiding center limit for the collisional dynamics, meaning the evolution of a particle's perpendicular guiding center $\vq R_{\mathrm{gc},\perp}^{\mathrm{GC}}$ in a collision with a second particle with guiding center $\vq R_{\mathrm{gc}}^{\prime\mathrm{GC}}$ is
\begin{equation}\label{eq:gceq}
   \dot{ \vq R}_{\mathrm{gc},\perp}^{\mathrm{GC}} \approx \frac{\vq E_\perp(\vq R_{\mathrm{gc}}^{\mathrm{GC}}-\vq R_{\mathrm{gc}}^{\prime\mathrm{GC}}) \times \vq B}{B^2},
\end{equation}
where the perpendicular Coulomb electric field $\vq E_\perp$ depends only on the guiding center separation. This approach captures $\Delta \vq r_\perp(t)$ for collisions with impact parameter $b\gg r_c$, which are dominant in repulsive interacting systems at extreme magnetization, while omitting the gyroradius shift $\Delta \vq r_c(t)$. Therefore, Dubin's model is applicable to extreme magnetization rather than moderate magnetization ($\beta \sim 1$), where both velocity scattering and spatial shifts contribute comparably. 

\begin{figure}
    \centering
    \includegraphics{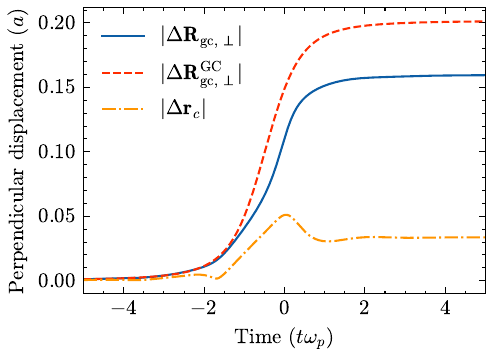}
    \caption{Time evolution of the perpendicular guiding-center displacement $|\Delta \vq R_{\mathrm{gc},\perp}|$ and gyroradius vector displacement $|\Delta \vq r_c|$ (measured relative to the unperturbed cyclotron orbit) for one particle during a representative strongly magnetized binary collision at $\Gamma = 0.25$ and $\beta = 3.0$. Shown are $|\Delta \vq R_{\mathrm{gc},\perp}|$ computed from the exact two-body equations of motion (solid blue line) and from the guiding-center limit $|\Delta \vq R_{\mathrm{gc,\perp}}^{\mathrm{GC}}|$[Eq.~(\ref{eq:gceq})] (dashed red line), alongside $|\Delta \vq r_c|$ from the exact equations of motion (dash-dotted orange line). The collision is initialized with a guiding-center impact parameter of $1a$, a relative parallel speed of $1.5v_{th}$, perpendicular speeds of $1.5v_{th}$ for both particles, and an initial gyrophase difference of $\pi/2$. Time $t=0$ corresponds to the instant of closest approach.}
    \label{fig:mag-coll}
\end{figure}

The present theory builds upon this previous work by accounting for both velocity scattering and spatial shifts within a single collision operator. Specifically, because the collision operator retains the full time history of an encounter, it accounts for both terms in Eq.~(\ref{eq:rgc-velo}). To illustrate this point, Fig.~\ref{fig:mag-coll} compares the perpendicular guiding-center displacement $|\Delta \vq R_{\mathrm{gc},\perp}(t)|$ obtained from the exact two-body equations of motion and the guiding-center limit [Eq.~(\ref{eq:gceq})], alongside the gyroradius shift $|
\Delta \vq r_c(t)|$ from the exact dynamics, for a particle undergoing a typical strongly magnetized collision. The Jose theory essentially sums the squared asymptotic velocity scattering shifts $\lim_{t\to \infty }|\Delta \vq r_c(t)|^2$ to calculate $D_\perp$, whereas Dubin's theory sums the squared asymptotic guiding-center displacement in the guiding center limit $\lim_{t\to \infty}|\Delta \vq R_{\mathrm{gc},\perp}^{\mathrm{GC}}(t)|^2$. By retaining memory, the present formulation captures the exact guiding-center displacement. As Fig.~\ref{fig:mag-coll} illustrates, neither the guiding-center limit (Dubin) nor asymptotic velocity scattering shift (Jose) reproduces the exact guiding-center displacement, and therefore account of both contributions is necessary for moderate magnetization to strong magnetization strengths. An in-depth comparison between these theories will be published in a forthcoming work. 

\subsection{Dynamic electrical conductivity in a two-component plasma \label{sec:dynamic-cond}}
In this section, we calculate the dynamic (AC) electrical conductivity in a classical two-component plasma. This quantity governs how a plasma interacts with electromagnetic waves, and its real part is directly related to the bremsstrahlung spectrum~\cite{ichimaru-text}.  A comparison with molecular dynamics simulations is made and excellent agreement is obtained. It is also shown how the most common approximation for the low-frequency AC conductivity, the Drude model, emerges as a first approximation to the dynamic conductivity in the Markovian limit. Higher order corrections, even in the Markovian limit, lead to a non-Drude prediction as they contain information on the shape of the electron velocity distribution function, including contributions from both electron-ion and electron-electron collisions. This generalized (non-Drude) model is significant at weak coupling and is a simple frequency-dependent generalization of the well-known Spitzer correction~\cite{spitzer-1953}. 

The electrical conductivity autocorrelation function is defined by~\cite{hansen-mcdonald}
\begin{equation}
    Z_\sigma(t) \equiv \frac{V}{3k_\B T}\langle \vq j(t) \cdot \vq j(0)\rangle_{\eq},
\end{equation}
where the electrical current density is
\begin{equation}
    \vq j(t) = \frac{1}{V}\sum_{i=1}^N q_i \vq v_i(t).
\end{equation}
In terms of our kinetic equation, the Laplace transform in time of $Z_\sigma(t)$ is found using Eq.~(\ref{eq:oba-cf}) to be
\begin{equation}
    \sigma(z) = \frac{n}{3k_B T}\langle \frac{q}{m}\vq p | \frac{1}{z-\Lambda(z)}|\frac{q}{m}\vq p\rangle.
\end{equation}
Here $n$ is the total density, and we remind the reader that $\Lambda$ is a two-by-two matrix defined by Eq.~(\ref{eq:tot-col}), and the inner product defined by Eq.~(\ref{eq:innerproduct}) contains a sum over both species weighted by their concentration. 

It is convenient to rewrite this in terms of the projected kets and basis functions,
\begin{equation}
\label{eq:cond_basis}
    \sigma(z) = n \sum_{\alpha,\beta} \frac{q_\alpha q_\beta}{\sqrt{m_\alpha m_\beta}} \langle 0|_\alpha \frac{1}{z-\Lambda(z)}|0\rangle_\beta \equiv \sum_{\alpha \beta} \sigma_{\alpha \beta}(z),
\end{equation}
where in analogy with Sec.~\ref{sec:vacf_ultracold}, $|0\rangle_\alpha \equiv |010\rangle_\alpha$.
In writing this, we have made use of spherical symmetry, which implies
\begin{equation}
    [\Lambda^\Gamma_{\alpha \beta}(z),\bm J] = 0 = [\Lambda^{\gprime}_{\alpha \beta}(z),\bm J]
\end{equation}
for all $\alpha, \beta$, and therefore the matrix elements of the reduced propagator are diagonal in $l$ and $m$ and entirely independent of the latter. 

Each $\sigma_{\alpha \beta}(z)$ may be solved via the Galerkin method. Explicitly,
\begin{equation} \label{eq:sigmaalphabeta}
    \sigma_{\alpha \beta}^{(n_{\mathrm{max}})}(z) =  \frac{n_\alpha q_\alpha q_\beta}{\sqrt{m_\alpha m_\beta}} c^{(n_{\mathrm{max}})}_{\alpha \beta,0}(z)
\end{equation}
where $c^{(n_{\mathrm{max}})}_{\alpha \beta,0}(z)$ is found from the system of equations
\begin{equation}
\label{eq:cond_system}
   \delta_{\alpha \beta} \delta_{n^\prime 0} = \sum_\gamma \sum_{n=0}^{n_{\mathrm{max}}}  [z\delta_{nn^\prime}\delta_{\alpha \gamma} - x_\alpha^{-1}\Lambda_{\alpha \gamma}^{n^\prime n}(z)]c^{(n_{\mathrm{max}})}_{\gamma \beta,n}(z),
\end{equation}
where
\begin{equation}
    \Lambda_{\alpha \beta}^{n^\prime n}(z) \equiv \langle n^\prime|_\alpha\Lambda(z)|n\rangle_\beta
\end{equation}
are the matrix elements of the collision operator with respect to the projected kets.
Here, as usual, $n^\prime$ can take values of $0,1,\dots,n_{\mathrm{max}}$. We have chosen to explicitly label the order $n_{\mathrm{max}}$ because we will be comparing the $n_{\mathrm{max}}=0$ and $n_{\mathrm{max}}=1$ approximations.
In terms of the bracket integrals,
\begin{equation}
    \Lambda_{\alpha \beta}^{n^\prime n}(z) = \delta_{\alpha \beta}\sum_\gamma [n^\prime, n]^\Gamma_{\alpha \gamma}(z)+[n^\prime, n]^{\gprime}_{\alpha \beta}(z).
\end{equation}
By leaving out the $\vq k$ argument, the bracket integrals are understood to be evaluated at $\vq k = 0$.

At this point, the prescription for computing $\sigma(z)$ is complete. The system defined by Eq.~(\ref{eq:cond_system}) is solved for $c_{\alpha \beta,0}^{n_{\mathrm{max}}}(z)$ in terms of bracket integrals and used to evaluate $\sigma_{\alpha \beta}(z)$. This is repeated for each $\alpha,\beta$ and the sum over each $\sigma_{\alpha \beta}(z)$ yields $\sigma(z)$.

We will now specialize to the case of a two-component, equal density ion-electron plasma. The large mass disparity between ions and electrons enables two simplifications: $\sigma(z) \approx \sigma_{ee}(z)$ where subscript ``$e$'' denotes the electron species and perturbations to the ion distribution function can be neglected. The system from Eq.~(\ref{eq:cond_system}) reduces to 
\begin{equation}
  \delta_{n^\prime 0} =  \sum_{n=0}^{n_{\mathrm{max}}}  [z\delta_{nn^\prime} - 2\Lambda_{ee}^{n^\prime n}(z)]c^{(n_{\mathrm{max}})}_{ee,n}(z),
\end{equation}
where we have used $x_e=1/2$. Solving this system and substituting the result into Eq.~(\ref{eq:sigmaalphabeta}) yields
\begin{equation}
    \sigma^{(n_{\mathrm{max}})}(z) = \frac{n_ee^2}{m_e} \frac{1}{z-2\Lambda_{ee}^{00}(z) - \Sigma^{(n_\mathrm{max})}(z)},
\end{equation}
where $\Sigma^{(0)}=0$ and 
\begin{equation}
    \Sigma^{(1)}(z) = \frac{4\Lambda_{ee}^{10}(z)\Lambda_{ee}^{01}(z)}{z - 2\Lambda_{ee}^{11}(z)}.
\end{equation}
Higher order approximations can be written as increasingly large continued fractions. 

It is illustrative to write out these expressions in terms of the bracket integrals, due to their simple physical interpretation (see Sec.~\ref{sec:matrix_elements}). To show this, first note the identity  
\begin{equation}
    [\vq p, \Psi]^\Gamma_{\alpha \beta}(z) + [\vq p, \Psi]^{\gprime}_{\beta \alpha}(z) =0,
\end{equation}
which was proven en route to momentum conservation in Appendix~\ref{app:cons_mom}, and 
\begin{equation}
    [\Psi, \vq p]^\Gamma_{\alpha \beta}(z) + [ \Psi, \vq p]^{\gprime}_{\alpha \beta}(z) =0,
\end{equation}
which follows immediately from Eqs.~(\ref{eq:backprop_gam}) and (\ref{eq:backprop_gam2}). These properties lead to
\begin{equation}
     \Lambda_{ee}^{n^\prime n}(z) = [n^\prime,n]^\Gamma_{ei}(z) \quad \mathrm{if} \quad n^\prime \mathrm{\,or\,\,}n = 0.
\end{equation}
With this, one finds
\begin{equation}
    \sigma^{(0)}(z) = \frac{n_ee^2}{m_e} \frac{1}{z-2[0,0]_{ei}^\Gamma(z)},
\end{equation}
and
\begin{equation}
    \sigma^{(1)}(z) = \frac{n_ee^2}{m_e} \frac{1}{z-2[0,0]_{ei}^\Gamma(z) -  \Sigma^{(1)}(z)} ,
\end{equation}
where
\begin{equation}
    \Sigma^{(1)}(z) = \frac{4[1,0]^\Gamma_{ei}(z)\,\,[0,1]^\Gamma_{ei}(z)}{z - 2[1,1]^\Gamma_{ee}(z)-2[1,1]^\Gamma_{ei}(z)-2[1,1]^{\gprime}_{ee}(z)}.
\end{equation}
Simplified expressions for all of the relevant bracket integrals are given in Appendix~\ref{sec:app-cond}.

Notably, the first approximation to the dynamic conductivity, $\sigma^{(0)}(z)$, depends only on ion-electron collisions. If one takes $z\to0$ (Markovian limit) in the bracket integral, the Drude form of dynamic conductivity is recovered. The higher order approximation, $\sigma^{(1)}(z)$, includes contributions from electron-electron collisions and predicts a more complicated frequency dependence even in the Markovian limit. 

To facilitate comparison with classical molecular dynamics simulations, it is necessary to consider an ion-positron rather than ion-electron system. Classical MD simulations with an attractive Coulomb potential are numerically unstable due to Coulomb collapse. This does not change any of the preceding analysis, but simply modifies the bare Coulomb force and radial distribution function in the bracket integrals. 

\begin{figure}
    \centering
    \includegraphics{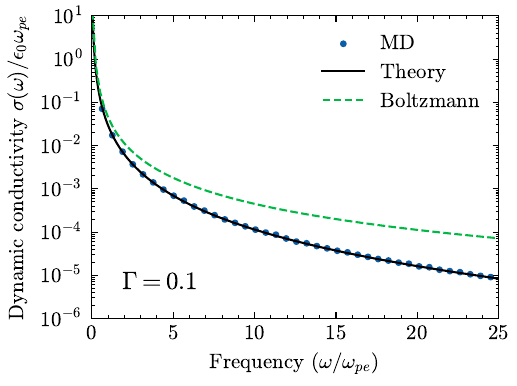}
\includegraphics{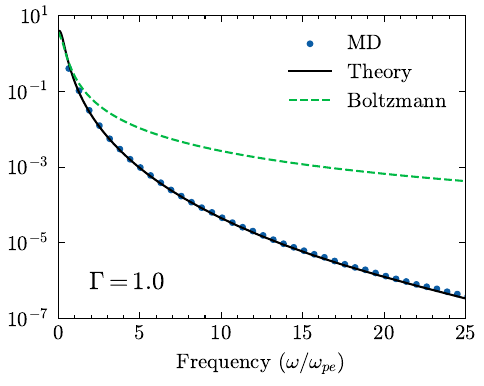}
    \caption{The real part of the dynamic (AC) electrical conductivity in an ion-positron plasma as computed from MD simulations (blue points), the present theory (black solid line), and the Boltzmann equation (green dashed line). Data is presented for a system with total Coulomb strength $\Gamma = 0.1$ (a) and $\Gamma = 1$ (b).}
    \label{fig:cond}
\end{figure}

A comparison between our theory, molecular dynamics data, and the Boltzmann equation for the real part of the dimensionless dynamic electrical conductivity 
\begin{equation}
    \tilde \sigma(\omega) \equiv \Re \frac{\sigma(z)}{\epsilon_0 \omega_{pe}}|_{z=-i\omega + 0^+},
\end{equation}
in an ion-positron system is shown in Fig.~\ref{fig:cond}. The MD simulations were run in the same manner as Ref.~\cite{damman-2026} and are shown at two values of the total Coulomb coupling strength, $\Gamma = 0.1$ and $\Gamma = 1$. Here total Coulomb coupling strength means the total density, rather than individual species, is used in the definition of the average inter-particle spacing. Only the lowest order theory evaluations (from $\sigma^{(0)}(z)$) are shown because $\Sigma^{(1)}(z)\to 0$ at high frequencies and thus the higher order correction is indistinguishable on the scale plotted. Excellent agreement between our theory and MD is observed, while the Boltzmann equation, which predicts a Drude frequency dependence at this order, is incapable of describing high frequency behavior.

\begin{figure}
    \centering
    \includegraphics[]{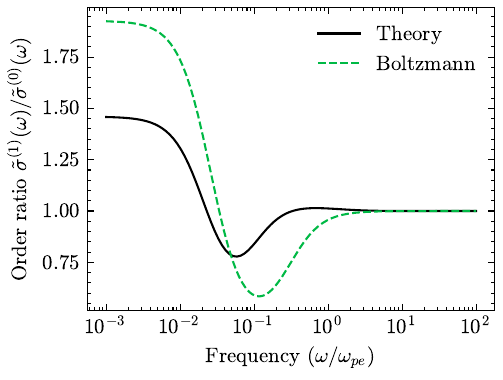}
    \caption{Ratio of the dynamic electrical conductivity calculated to order $n_{\mathrm{max}}=1$ versus  $n_{\mathrm{max}}=0$ from our theory (black solid line) and the Boltzmann equation (green dashed line) at a total Coulomb coupling strength of $\Gamma = 0.1$. }
    \label{fig:order}
\end{figure}

It is interesting to examine the impact of the higher order (Spitzer) correction ($\sigma^{(1)}(z)$) at low frequencies. A meaningful MD comparison cannot be made for low frequencies due to the difficulty and computational expense of obtaining well-resolved data in the ion-positron system~\footnote{See, for example, the noisy decay of the conductivity correlation function in Fig.~1 of Ref.~\cite{damman-2026} or the noisy low-frequency data in Fig.~1 of Ref.~\cite{kinney-2024}, both of which are ion-positron systems. }. However, the ratio $\sigma^{(1)}(z)/\sigma^{(0)}(z)$ can be calculated from the kinetic theory and the Boltzmann equation to examine their importance. This is shown in Fig.~\ref{fig:order} for a total Coulomb coupling strength of $\Gamma = 0.1$. 

The ratio computed from the Boltzmann equation approaches the Spitzer correction in the low-frequency limit, dips below the lowest order conductivity prediction at finite frequencies, before eventually plateauing to $1$ at roughly $1\omega_{pe}$. The theory developed here shows a similar qualitative trend, but differs quantitatively because the Coulomb coupling strength is too large even at $\Gamma = 0.1$ for the Boltzmann equation to be accurate~\cite{damman-2026}. Finally, we note that as the coupling strength increases, the $n_{\mathrm{max}}=1$ correction predicted by our theory becomes smaller (though the Boltzmann equation ratio is independent of $\Gamma$). This is consistent with previous theories of strongly coupled plasmas~\cite{levan-2026}.

\section{Conclusions \label{sec:conclusions}}
In this work, a kinetic equation was derived that retains memory effects and is therefore accurate across all timescales. The equation applies to Coulomb coupling strengths of order unity and from weak to strong magnetization, the regimes in which memory is most significant. Our treatment of these effects differs from existing approaches. Specifically, the extension to moderate coupling strengths is obtained by preserving the exact static correlations in the BBGKY hierarchy and the extension to strong magnetization by retaining the magnetic field in the collision operator and making no assumptions regarding the collision volume. The equation was used to calculate equilibrium time correlation functions in moderately coupled and strongly magnetized plasmas, and quantitative agreement with experimental data and molecular dynamics simulations was obtained. Future work will explore applications to radiation transport and x-ray scattering, as well as a more in-depth study of transport in strongly magnetized plasmas. 

\begin{acknowledgements}
The authors thank Briggs Damman and Julian Kinney for providing some of the molecular dynamics data used in this study. This work was supported by the DOE NNSA Stockpile Stewardship Graduate Fellowship through Cooperative Agreement No. DE-NA0004185 and by award No. DE-NA0004148. 
\end{acknowledgements}

\appendix
\begin{widetext}

\section{Proof that $\overline{\vq F}$ is generated by the potential of mean force \label{app:pmf}}
Here, it is shown that the mean force from Eq.~(\ref{eq:mf}) is generated by the potential of mean force defined in Eq.~(\ref{eq:mf3}). We begin by considering the equilibrium limit of the multi-species BBGKY hierarchy at the $n=2$ level:
\begin{multline}
    \left(\frac{\vq p_\alpha^i}{m_\alpha}\cdot \frac{\partial}{\partial \vq r_\alpha^i} + \frac{\vq p_\beta^j}{m_\beta}\cdot \frac{\partial}{\partial \vq r_\beta^j} - \vq F_{\alpha \beta}^{ij} \cdot \frac{\vq p_\alpha^i}{m_\alpha k_\B T}- \vq F_{\beta \alpha}^{ji} \cdot \frac{\vq p_\beta^j}{m_\beta k_\B T}\right) g_{\eq,\alpha \beta}^{ij} \\ = \frac{\vq p_\alpha^i}{m_\alpha k_\B T}\cdot \sum_\gamma n_\gamma\int \vq F^{ik}_{\alpha\gamma}g_{\eq,\alpha\beta\gamma}^{ijk}  d\vq r^{k}_\gamma  + \frac{\vq p_\beta^j}{m_\beta k_\B T}\cdot \sum_\gamma n_\gamma\int \vq F^{jk}_{\beta\gamma}g_{\eq,\alpha\beta\gamma}^{ijk} d\vq r^{k}_\gamma .
\end{multline}
This is obtained from Eq.~(\ref{eq:bbgky_mixture}) by plugging in the equilibrium distribution functions and factoring out the Maxwellian terms. Clearly this equation can be written in form $\vq p_\alpha^i \cdot \vq Q_\alpha + \vq p_\beta^j \cdot \vq Q_\beta=0$ for some $\vq Q_\alpha$ and $\vq Q_\beta$ independent of the momenta. Because this expression must be true for all possible $\vq p_\alpha^i$ and $\vq p_\beta^j$, it follows directly that $\vq Q_\alpha=0$ and $\vq Q_\beta=0$. Hence, on multiplying by $m_\alpha k_\B T$ and dividing through by $g_{\eq,\alpha \beta}^{ij}$, the statement $\vq Q_\alpha=0$ yields
\begin{equation}
    k_\B T \nabla_{\vq r_\alpha^i} \ln g_{\eq,\alpha \beta}^{ij} = \vq F_{\alpha \beta}^{ij} + \sum_\gamma n_\gamma \int d\vq r_\gamma^k \frac{g_{\eq,\alpha \beta \gamma}^{ijk}}{g_{\eq,\alpha \beta}^{ij}} \vq F_{\alpha \gamma}^{ik}.
\end{equation}
 The potential of mean force is defined as $\phi_{\textrm{MF},\alpha \beta}^{ij} \equiv - k_\B T \ln g_{\eq,\alpha \beta}^{ij}$, so the left-hand side is simply the mean force $\overline{\vq F}_{\alpha \beta}^{ij} = -\nabla_{\vq r_\alpha^i}\phi_{\textrm{MF},\alpha \beta}^{ij}$. This completes the proof.

\section{The collision operators in Fourier-Laplace space \label{app:FLproof}}
The Fourier transform of a linear, translationally invariant operator $L$ acting on a function $f$ is
\begin{equation}
\label{eq:opft}
    \int d\vq r e^{-i \vq k \cdot \vq r} [Lf](\vq r) = L_{\vq k} f(\vq k) \quad \mathrm{where} \quad L_{\vq k} = e^{-i \vq k \cdot \vq r} L e^{i \vq k \cdot \vq r}.
\end{equation}
For proof of translational invariance, it is sufficient to show that $e^{-i \vq k \cdot \vq r} L e^{i \vq k \cdot \vq r}$ is independent of $\vq r$ for all $\vq k$.

These arguments will be applied to the collision operators. Consider the action of $e^{-i \vq k \cdot \vq r} \Lambda_\alpha^\Gamma(t) e^{i \vq k \cdot \vq r}$ on an arbitrary function $B(\vq k, \vq p;t^\prime)$:
\begin{multline}
     [e^{-i \vq k \cdot \vq r} \Lambda_\alpha^\Gamma(t) e^{i \vq k \cdot \vq r} B(\vq k, t^\prime)](\vq p) =  \sum_\beta n_\beta e^{-i \vq k \cdot \vq r}\int d\bm \gprime\, f_{\M,\beta}(\vq p') g_{\eq,\alpha \beta}(|\vq r - \vq r'|)\left[\vq F_{\alpha \beta}(\vq r- \vq r') \cdot \frac{\partial}{\partial \vq p}- \frac{\vq p \cdot \vq F_{\alpha \beta}(\vq r-\vq r')}{m_\alpha k_\B T}\right] \\ \times e^{-i \overline{\mathcal{L}}_{\alpha \beta}t} \, e^{i \vq k \cdot \vq r} \overline{\vq F}_{\alpha \beta}(\vq r- \vq r') \cdot \frac{\partial B_\alpha(\vq k,\vq p;t^\prime)}{\partial \vq p}.
\end{multline}
We must show that $  [e^{-i \vq k \cdot \vq r} \Lambda_\alpha^\Gamma(t) e^{i \vq k \cdot \vq r} B(\vq k, t^\prime)](\vq p)$ is independent of $\vq r$ to use Eq.~(\ref{eq:opft}). To show this, we make use of a property of the propagator, that $e^{-i \overline{\mathcal{L}}_{\alpha \beta}t} F(\vq r, \vq p) = F(\vq r(-t), \vq p(-t))$, where the time-dependence is generated by the Newton-Lorentz equations of motion for two particles interacting through the mean force, subject to the initial conditions $\vq r(0)=\vq r,\vq p(0)=\vq p, \vq r'(0)=\vq r', \vq p'(0)=\vq p'$.  Therefore, 
\begin{multline}
      [e^{-i \vq k \cdot \vq r} \Lambda_\alpha^\Gamma(t) e^{i \vq k \cdot \vq r} B(\vq k, t^\prime)](\vq p) =  \sum_\beta n_\beta e^{-i \vq k \cdot \vq r}\int d\bm \gprime\, f_{\M,\beta}(\vq p') g_{\eq,\alpha \beta}(|\vq r - \vq r'|)\left[\vq F_{\alpha \beta}(\vq r- \vq r') \cdot \frac{\partial}{\partial \vq p}- \frac{\vq p \cdot \vq F_{\alpha \beta}(\vq r-\vq r')}{m_\alpha k_\B T}\right] \\ \times e^{i \vq k \cdot \vq r(-t)} \overline{\vq F}_{\alpha \beta}(\vq r(-t)- \vq r'(-t)) \cdot \frac{\partial B_\alpha(\vq k,\vq p;t^\prime)}{\partial \vq p}|_{\vq p = \vq p(-t)}.
\end{multline}
In terms of the relative position,
\begin{multline}
\label{eq:gam_rind}
     [e^{-i \vq k \cdot \vq r} \Lambda_\alpha^\Gamma(t) e^{i \vq k \cdot \vq r} B(\vq k, t^\prime)](\vq p) =  \sum_\beta n_\beta \iint d\bm \rho \, d\vq p^\prime \, f_{\M,\beta}(\vq p') g_{\eq,\alpha \beta}(\rho)\left[\vq F_{\alpha \beta}(\bm \rho) \cdot \frac{\partial}{\partial \vq p}- \frac{\vq p \cdot \vq F_{\alpha \beta}(\bm \rho)}{m_\alpha k_\B T}\right] \\ e^{i \vq k \cdot \Delta \vq r(-t)} \overline{\vq F}_{\alpha \beta}(\bm \rho(-t)) \cdot \frac{\partial B_\alpha(\vq k,\vq p;t^\prime)}{\partial \vq p}|_{\vq p = \vq p(-t)},
\end{multline}
where the displacement is $\Delta \vq r(t) \equiv \vq r(t) - \vq r$. Each term in this expression is independent of $\vq r$. From the two-body Newton-Lorentz equations of motion, it is straightforward to show that $\Delta \vq r(t)$, and any function of $\bm \rho (t)$ and $\vq p(t)$, depend \textit{only} on the initial momenta of the two particles and their relative position. In the former case, one has the relation
\begin{equation}
    \Delta \vq r(t) =  \frac{1}{m_\alpha + m_\beta} \int_0^t (\vq p(\tau)+\vq p^\prime(\tau)) d\tau + \frac{m_\beta}{m_\alpha + m_\beta} [\bm \rho(t) - \bm \rho(0)].
\end{equation}
The operator $\Lambda_{\alpha \beta}^{\gprime}$ defined in Eq.~(\ref{eq:coll-gprime}) can be handled almost identically. One finds
\begin{multline}
\label{eq:gamp_rind}
     [e^{-i \vq k \cdot \vq r}\Lambda_{\alpha \beta}^{\gprime}(t) e^{i \vq k \cdot \vq r} B(\vq k, t^\prime)](\vq p) =   -n_\beta \iint d\bm \rho \, d\vq p^\prime \, f_{\M,\beta}(\vq p') g_{\eq,\alpha \beta}(\rho)\left[\vq F_{\alpha \beta}(\bm \rho) \cdot \frac{\partial}{\partial \vq p}- \frac{\vq p \cdot \vq F_{\alpha \beta}(\bm \rho)}{m_\alpha k_\B T}\right] \\ e^{i \vq k \cdot ( \vq r^\prime(-t)-\vq r)} \overline{\vq F}_{ \alpha \beta}(\bm \rho(-t)) \cdot \frac{\partial B_\beta(\vq k,\vq p^\prime;t^\prime)}{\partial \vq p^\prime}|_{\vq p^\prime = \vq p^\prime(-t)},
\end{multline}
where one has the relation
\begin{equation}
    \vq r^\prime(t)-\vq r(0) = \frac{1}{m_\alpha + m_\beta} \int_0^t (\vq p(\tau)+\vq p^\prime(\tau)) d\tau - \frac{m_\alpha}{m_\alpha + m_\beta}\bm \rho(t)- \frac{m_\beta}{m_\alpha + m_\beta}\bm \rho(0),
\end{equation}
to prove independence of $\vq r$.

While we may take Eq.~(\ref{eq:gam_rind}) and Eq.~(\ref{eq:gamp_rind}) to define $\Lambda_{\alpha,\vq k}^{\Gamma}(t)$ and $\Lambda_{\alpha\beta,\vq k}^{\gprime}(t)$, a more intuitive and convenient form can be obtained by simply exploiting the $\vq r$ independence to write
\begin{equation}
    \Lambda_{\alpha,\vq k}^\Gamma(t) = e^{-i \vq k \cdot \vq r} \Lambda_{\alpha}^\Gamma(t) e^{i \vq k \cdot \vq r} = \frac{1}{V}\int d\vq r e^{-i \vq k \cdot \vq r} \Lambda_{\alpha}^\Gamma(t) e^{i \vq k \cdot \vq r},
\end{equation}
and similarly for $\Lambda_{\alpha\beta,\vq k}^{\gprime}$. The Laplace transform is then trivial because all time-dependence of the collision operator is in the propagator. Therefore, the Fourier-Laplace transform of the collision operators can be written
\begin{multline}
     [ \Lambda_{\alpha,\vq k}^\Gamma(z) B(\vq k, z)](\vq p) =  \sum_\beta \frac{n_\beta}{V}\iint d\vq r\, d\bm \gprime\, e^{-i \vq k \cdot \vq r} f_{\M,\beta}(\vq p') g_{\eq,\alpha \beta}(|\vq r - \vq r'|)\left[\vq F_{\alpha \beta}(\vq r- \vq r') \cdot \frac{\partial}{\partial \vq p}- \frac{\vq p \cdot \vq F_{\alpha \beta}(\vq r-\vq r')}{m_\alpha k_\B T}\right] \\ \times \overline{\mathcal{G}}_{\alpha \beta}(z) \, e^{i \vq k \cdot \vq r} \overline{\vq F}_{\alpha \beta}(\vq r- \vq r') \cdot \frac{\partial B_\alpha(\vq k,\vq p;z)}{\partial \vq p},
\end{multline}
and
\begin{multline}
     [ \Lambda_{\alpha\beta,\vq k}^{\gprime}(z) B(\vq k, z)](\vq p) = -\frac{n_\beta}{V}\iint d\vq r\, d\bm \gprime\, e^{-i \vq k \cdot \vq r} f_{\M,\beta}(\vq p') g_{\eq,\alpha \beta}(|\vq r - \vq r'|)\left[\vq F_{\alpha \beta}(\vq r- \vq r') \cdot \frac{\partial}{\partial \vq p}- \frac{\vq p \cdot \vq F_{\alpha \beta}(\vq r-\vq r')}{m_\alpha k_\B T}\right] \\ \times \overline{\mathcal{G}}_{\alpha \beta}(z) \, e^{i \vq k \cdot \vq r^\prime} \overline{\vq F}_{\alpha \beta}(\vq r- \vq r') \cdot \frac{\partial B_\beta(\vq k,\vq p^\prime;z)}{\partial \vq p^\prime}.
\end{multline}
These forms are used predominantly throughout the paper.

\section{Derivation of various bracket integral properties\label{app:invar}}
\subsection{Different forms of the bracket integrals}
Written out, the bracket integrals are given by
    \begin{gather}
        [ \chi, \Psi]_{\alpha\beta}^{\Gamma}(\vq k,z) \equiv \frac{1}{N}  \iint  d\bm \Gamma d \bm{\gprime} \, f_{\eq,\alpha\beta} \,e^{-i \vq k \cdot \vq r}\chi_\alpha^*(\vq p)\cdot \left[\vq F_{\alpha \beta} \cdot \frac{\partial}{\partial \vq p}- \frac{\vq p \cdot \vq F_{\alpha \beta}}{m_\alpha k_\B T}\right]  \mathcal{G}_{\alpha \beta}(z) \, e^{i \vq k \cdot \vq r} \left( \overline{\vq F}_{\alpha \beta}\cdot \frac{\partial \Psi_\alpha(\vq p)}{\partial \vq p} \right),\\
        [ \chi, \Psi]_{\alpha\beta}^{\gprime}(\vq k,z) \equiv  - \frac{1}{N}\iint  d\bm \Gamma d \bm{\gprime}\, f_{\eq,\alpha\beta} \,e^{-i \vq k \cdot \vq r}\chi_\alpha^*(\vq p)\cdot \left[\vq F_{\alpha \beta} \cdot \frac{\partial}{\partial \vq p}- \frac{\vq p \cdot \vq F_{\alpha \beta}}{m_\alpha k_\B T}\right] \mathcal{G}_{\alpha \beta}(z) \, e^{i \vq k \cdot \vq r^\prime}\left( \overline{\vq F}_{\alpha \beta}\cdot \frac{\partial \Psi_\beta(\vq p^\prime)}{\partial \vq p'} \right),
    \end{gather}
    where $f_{\eq,\alpha\beta} = n_\alpha n_\beta f_{\M,\alpha} f_{\M,\beta} \, g_{\eq,\alpha \beta}$ is the equilibrium two-particle distribution function. 
    Many of the function arguments have been suppressed for the sake of brevity. One should remember functions with a $\beta$ subscript are functions of the primed variables, while those with a $\alpha$ subscript are of unprimed variables. A momentum gradient of the propagators is difficult to evaluate, so a more useful form is found by integrating by parts:
    \begin{gather}
    \label{eq:backprop_gam}
        [ \chi, \Psi]_{\alpha\beta}^\Gamma(\vq k, z)=    -\frac{1}{N}\iint  d\bm \Gamma d \bm{\gprime}\, f_{\eq,\alpha\beta} \, \, \left(e^{-i \vq k \cdot \vq r}\,\vq F_{\alpha \beta} \cdot \frac{\partial \chi_\alpha^*}{\partial \vq p}\right) \cdot \mathcal{G}_{\alpha \beta}(z) \left(e^{i \vq k \cdot \vq r}\,\overline{\vq F}_{\alpha \beta}\cdot \frac{\partial \Psi_\alpha}{\partial \vq p} \right),\\    \label{eq:backprop_gam2}
        [ \chi, \Psi]_{\alpha\beta}^{\gprime}(\vq k, z)=    \frac{1}{N}\iint  d\bm \Gamma d \bm{\gprime}\, f_{\eq,\alpha\beta} \, \left(e^{-i \vq k \cdot \vq r}\,\vq F_{\alpha \beta} \cdot \frac{\partial \chi_\alpha^*}{\partial \vq p}\right) \cdot\mathcal{G}_{\alpha \beta}(z)  \left(e^{i \vq k \cdot \vq r^\prime}\,\overline{\vq F}_{ \alpha \beta}\cdot \frac{\partial \Psi_\beta}{\partial \vq p'} \right).
    \end{gather}
    This form is the most useful for analyzing the collisional invariants. However, numerical evaluation is easiest in the time domain. Inverting the Laplace transform yields
    \begin{gather}
        [ \chi, \Psi]_{\alpha\beta}^\Gamma(\vq k, t)=    -\frac{1}{N}\iint  d\bm \Gamma d \bm{\gprime}\, f_{\eq,\alpha\beta} \, \, \left(e^{-i \vq k \cdot \vq r}\,\vq F_{\alpha \beta} \cdot \frac{\partial \chi_\alpha^*}{\partial \vq p}\right) \cdot e^{-i \overline{\mathcal{L}}_{\alpha \beta}t} \left(e^{i \vq k \cdot \vq r}\,\overline{\vq F}_{\alpha \beta}\cdot \frac{\partial \Psi_\alpha}{\partial \vq p} \right),\\
        [ \chi, \Psi]_{\alpha\beta}^{\gprime}(\vq k, t)=    \frac{1}{N}\iint  d\bm \Gamma d \bm{\gprime}\, f_{\eq,\alpha\beta} \, \left(e^{-i \vq k \cdot \vq r}\,\vq F_{\alpha \beta} \cdot \frac{\partial \chi_\alpha^*}{\partial \vq p}\right) \cdot e^{-i \overline{\mathcal{L}}_{\alpha \beta}t}  \left(e^{i \vq k \cdot \vq r^\prime}\,\overline{\vq F}_{\alpha \beta}\cdot \frac{\partial \Psi_\beta}{\partial \vq p'} \right).
    \end{gather}
    
    An expression in terms of the forward propagator can be obtained by exploiting $\overline{\mathcal{L}}_{\alpha \beta} f_{\eq,\alpha \beta}=0$, leading to
    \begin{gather}\label{eq:gam_fprop}
        [ \chi, \Psi]_{\alpha\beta}^\Gamma(\vq k, t)=    -\frac{1}{N}\iint  d\bm \Gamma d \bm{\gprime}\, f_{\eq,\alpha\beta} \,  \left(e^{i \vq k \cdot \vq r}\,\overline{\vq F}_{\alpha \beta}\cdot \frac{\partial \Psi_\alpha}{\partial \vq p} \right)\cdot e^{i \overline{\mathcal{L}}_{\alpha \beta}t} \left(e^{-i \vq k \cdot \vq r}\,\vq F_{\alpha \beta} \cdot \frac{\partial \chi_\alpha^*}{\partial \vq p}\right) \, ,\\
        [ \chi, \Psi]_{\alpha\beta}^{\gprime}(\vq k, t)=    \frac{1}{N}\iint  d\bm \Gamma d \bm{\gprime}\, f_{\eq,\alpha\beta} \left(e^{i \vq k \cdot \vq r^\prime}\,\overline{\vq F}_{\alpha \beta}\cdot \frac{\partial \Psi_\beta}{\partial \vq p'} \right) \cdot e^{i \overline{\mathcal{L}}_{\alpha \beta}t} \, \left(e^{-i \vq k \cdot \vq r}\,\vq F_{\alpha \beta} \cdot \frac{\partial \chi_\alpha^*}{\partial \vq p}\right).
    \end{gather}
    This form is easiest to evaluate numerically. To evaluate the effect of the propagator, one solves the Newton-Lorentz equations subject to the initial condition set by the differential $d\bm \Gamma d\bm \Gamma^\prime$. In present form, this is a $12$D integral, but symmetry arguments can be used to reduce the dimensionality to as few as $3$ dimensions when dealing with an isotropic system. This is shown in Appendix~\ref{sec:reduced} for three different physical problems.
    
    \subsection{Collisional invariants: mass}
    The statement that mass is a collisional invariant is
    \begin{equation}
     \label{eq:appsum}
        \langle m|\Lambda_{\vq k}(z)|\Psi\rangle = \sum_{\alpha,\beta}\Bigl([ m, \Psi]_{\alpha\beta}^\Gamma+ [ m, \Psi]_{\alpha\beta,}^{\gprime}\Bigr) = 0.
    \end{equation}
    If $\chi$ is independent of $\vq p$, then $[ \chi, \Psi]_{\alpha\beta,}^{\Gamma}$ and  $[ \chi, \Psi]_{\alpha\beta,}^{\gprime}$ are zero. Thus $[ m, \Psi]_{\alpha\beta,}^{\Gamma}=[ m, \Psi]_{\alpha\beta,}^{\gprime}=0$.
    This states that the elastic collisions considered in this work do not create or destroy particles of either species. 
    
    \subsection{Collisional invariants: momentum \label{app:cons_mom}}
    Here we show that momentum is a collisional invariant in the limit $\vq k \rightarrow 0$:
    \begin{equation}
    \label{eq:appsum}
        \lim_{\vq k \to 0}\langle p_j |\Lambda_{\vq k}(z)|\Psi\rangle =  \lim_{\vq k \to 0}\sum_{\alpha,\beta}\Bigl([ p_j , \Psi]_{\alpha\beta}^\Gamma + [ p_j , \Psi]_{\alpha\beta}^{\gprime}\Bigr) = 0,
    \end{equation}
    where $p_j$ is the momentum in Cartesian direction $j$.
    
    Using Eq.~(\ref{eq:backprop_gam}),
       \begin{multline}
        [ p_j, \Psi]_{\alpha\beta}^\Gamma =  - \frac{n_\alpha n_\beta}{N} \iint  d\bm \Gamma d\bm \gprime\, e^{-i \vq k \cdot \vq r}f_{\M,\alpha} (\vq p)f_{\M,\beta}(\vq p') \, g_{\eq,\alpha \beta} (|\vq r - \vq r'|)\, F_{\alpha \beta,j}(\vq r, \vq r')\frac{1}{z+i \overline{\mathcal{L}}_{\alpha \beta}(\bm \Gamma, \bm \gprime)} \left(e^{i \vq k \cdot \vq r}\overline{\vq F}_{\alpha \beta}(\vq r, \vq r')\cdot \frac{\partial \Psi_\alpha(\bm \Gamma)}{\partial \vq p} \right).
    \end{multline}
    It will now be shown that each $[ p_j, \Psi]_{\alpha\beta}^\Gamma$ cancels with $[ p_j , \Psi]_{\beta\alpha}^{\gprime}$ in the limit that $\vq k \rightarrow 0$. Note that this is a physically intuitive statement, since $[ p_j , \Psi]_{\alpha\beta}^\Gamma+[ p_j , \Psi]_{\beta\alpha}^{\gprime}$ tracks the change in  the total momentum of species $\alpha$ and species $\beta$ due to collisions between the two, for a given perturbed $\alpha$ distribution function $\Phi_\alpha = \Psi_\alpha$.  
    
    By definition,
      \begin{multline}
        [ p_j, \Psi]_{\beta\alpha}^{\gprime} =  \frac{n_\alpha n_\beta}{N} \iint  d\bm \Gamma d\bm \gprime\, e^{-i \vq k \cdot \vq r}f_{\M,\beta} (\vq p)f_{\M,\alpha}(\vq p') \, g_{\eq,\beta \alpha} (|\vq r - \vq r'|)\, F_{\beta \alpha,j}(\vq r, \vq r')\frac{1}{z+i \overline{\mathcal{L}}_{\beta \alpha}( \bm{\Gamma}, \bm \gprime)} \left(e^{i \vq k \cdot \vq r^\prime}\overline{\vq F}_{\beta \alpha}(\vq r, \vq r')\cdot \frac{\partial \Psi_\alpha(\bm \gprime)}{\partial \vq p'} \right).
    \end{multline}
    The trick to proving the two integrals cancel is to swap the dummy indices in the integrand. The result of swapping primed and unprimed variables in  $[ p_j, \Psi]_{\beta\alpha}^{\gprime}$
     is
    \begin{equation}
        [ p_j , \Psi]_{\beta\alpha}^{\gprime} = \frac{n_\alpha n_\beta}{N} \iint  d\bm \Gamma d \bm \gprime\, e^{-i \vq k \cdot \vq r'}f_{\M,\beta} (\vq p')f_{\M,\alpha}(\vq p) \, g_{\eq,\alpha \beta}(|\vq r-\vq r'|) \, F_{\alpha \beta,j}(\vq r, \vq r')  \frac{1}{z+i \overline{\mathcal{L}}_{\alpha \beta}(\bm \Gamma, \bm \gprime)} \left(e^{i \vq k \cdot \vq r}\overline{\vq F}_{\alpha \beta}(\vq r, \vq r')\cdot \frac{\partial \Psi_\alpha(\bm \Gamma)}{\partial \vq p} \right),
    \end{equation}
    where we have used $g_{\eq,\alpha \beta} = g_{\eq,\beta \alpha}$, $\vq F_{\alpha \beta}(\vq r, \vq r') = \vq F_{\beta \alpha}(\vq r, \vq r') = - \vq F_{\beta \alpha}(\vq r', \vq r)=- \vq F_{\alpha \beta}(\vq r', \vq r)$ since species properties enter only through the charges, and that $\overline{\mathcal{L}}_{\beta \alpha}(\bm \gprime, \bm \Gamma) = \overline{\mathcal{L}}_{\alpha \beta}(\bm \Gamma, \bm \gprime) $. Therefore, 
    \begin{multline}
        [ p_je^{i \vq k \cdot \vq r}, \Psi]_{\alpha\beta}^\Gamma +  [ p_je^{i \vq k \cdot \vq r}, \Psi]_{\beta\alpha}^{\gprime}=   -\frac{1}{ N}\iint  d\bm \Gamma d\bm \gprime\,( e^{-i \vq k \cdot \vq r} - e^{-i\vq k \cdot \vq r'})f_{\eq,\alpha \beta}(\bm \Gamma, \bm \gprime)\,  \\ \times F_{\alpha \beta,j}(\vq r, \vq r') \frac{1}{z+i \overline{\mathcal{L}}_{\alpha \beta}(\bm \Gamma, \bm \gprime)} \left(e^{i \vq k \cdot \vq r}\overline{\vq F}_{\alpha \beta}(\vq r, \vq r')\cdot \frac{\partial \Psi_\alpha(\bm \Gamma)}{\partial \vq p} \right).
    \end{multline}
    This vanishes in the limit $\vq k \rightarrow 0$. Thus each term in the sum in Eq.~(\ref{eq:appsum}) cancels in this limit. This proves the conservation of momentum statement.

    \subsection{Collisional invariants: kinetic energy}
    Here it is proven that kinetic energy is a collisional invariant in the low-frequency and long-wavelength limit:
    \begin{equation}
        \lim_{\substack{\vq k \to 0 \\z\to 0}}\langle \frac{p^2}{2m}|\Lambda_{\vq k}(z)|\Psi\rangle =  \lim_{\substack{\vq k \to 0 \\z\to 0}}\sum_{\alpha,\beta}\Bigl([ \frac{p^2}{2m}, \Psi]_{\alpha\beta}^\Gamma + [ \frac{p^2}{2m}, \Psi]_{\alpha\beta}^{\gprime}\Bigr) = 0.
    \end{equation}
   Similar to the momentum, it will be shown that each term $[ \frac{p^2}{2m}, \Psi]_{\alpha\beta}^\Gamma$ cancels with $[ \frac{p^2}{2m}, \Psi]_{\beta\alpha}^{\gprime}$ in these limits. The conservation of energy statement is then that energy lost by species $\alpha$ due to collisions with species $\beta$ is gained by species $\beta$, and vice versa, in the low-frequency long-wavelength limit. 
   We start from
    \begin{multline}
       \lim_{\substack{\vq k \to 0 \\z\to 0}} [ \frac{p^2}{2m}, \Psi]_{\alpha\beta}^\Gamma = \\ -\frac{n_\alpha n_\beta}{Nm_\alpha} \iint  d\bm \Gamma d\bm \gprime\, f_{\M,\alpha} (\vq p)f_{\M,\beta}(\vq p') \, g_{\eq,\alpha \beta} (|\vq r - \vq r'|)\,  [\vq F_{\alpha \beta}(\vq r, \vq r') \cdot \vq p][i \overline{\mathcal{L}}_{\alpha \beta}(\bm \Gamma, \bm \gprime)]^{-1} \, \left(\overline{\vq F}_{\alpha \beta}(\vq r, \vq r')\cdot \frac{\partial \Psi_\alpha(\bm \Gamma)}{\partial \vq p} \right).
    \end{multline}
    It should be noted here that $\overline{\mathcal{L}}_{\alpha \beta}$ has a nontrivial kernel consisting of functions that are conserved under two-body dynamics mediated by the potential of mean force. The inverse is understood to be defined only on the subspace orthogonal to this kernel, which in principle sets a restriction on the possible forms of $\Psi_{\alpha}$. However, this does not appear to be an issue for any $\Psi_\alpha$ of physical relevance.
    
    Using the property $\overline{\mathcal{L}}_{\alpha \beta} f_{\eq,{\alpha \beta}}=0$, one may prove by integration by parts that this is also
    \begin{multline}
        \lim_{\substack{\vq k \to 0 \\z\to 0}} [ \frac{p^2}{2m}, \Psi]_{\alpha\beta}^\Gamma = \\ \frac{n_\alpha n_\beta}{Nm_\alpha} \iint  d\bm \Gamma d\bm {\gprime}\, f_{\M,\alpha} (\vq p)f_{\M,\beta}(\vq p') \, g_{\eq,\alpha \beta} (|\vq r - \vq r'|)\,\left(\overline{\vq F}_{\alpha \beta}(\vq r, \vq r')\cdot \frac{\partial \Psi_\alpha(\bm \Gamma)}{\partial \vq p} \right) [i \overline{\mathcal{L}}_{\alpha \beta}(\bm \Gamma, \bm \gprime)]^{-1}  [\vq F_{\alpha \beta}(\vq r, \vq r') \cdot \vq p] .
    \end{multline}
    Similarly,
    \begin{multline}
         \lim_{\substack{\vq k \to 0 \\z\to 0}} [ \frac{p^2}{2m}, \Psi]_{\beta \alpha}^{\gprime} = \\ \frac{ n_\alpha n_\beta}{Nm_\beta} \iint  d\bm \Gamma d\bm \gprime\, f_{\M,\beta} (\vq p)f_{\M,\alpha}(\vq p') \, g_{\eq,\alpha \beta} (|\vq r - \vq r'|)\,\left(\overline{\vq F}_{\alpha \beta}(\vq r', \vq r)\cdot \frac{\partial \Psi_\alpha(\bm \Gamma')}{\partial \vq p'} \right) [i \overline{\mathcal{L}}_{\beta \alpha}(\bm \Gamma, \bm \gprime)]^{-1}  [\vq F_{\beta \alpha}(\vq r, \vq r') \cdot \vq p],
    \end{multline}
    and on exchanging dummy indices
    \begin{multline}
        \lim_{\substack{\vq k \to 0 \\z\to 0}}  [ \frac{p^2}{2m}, \Psi]_{\beta \alpha}^{\gprime} = \\ \frac{n_\alpha n_\beta}{Nm_\beta} \iint  d\bm \Gamma d\bm \gprime\, f_{\M,\alpha} (\vq p)f_{\M,\beta}(\vq p') \, g_{\eq,\alpha \beta} (|\vq r - \vq r'|)\,\left(\overline{\vq F}_{\alpha \beta}(\vq r, \vq r')\cdot \frac{\partial \Psi_\alpha(\bm \Gamma)}{\partial \vq p} \right) [i \overline{\mathcal{L}}_{\alpha \beta}(\bm \Gamma, \bm \gprime)]^{-1}  [\vq F_{\beta \alpha}(\vq r', \vq r) \cdot \vq p'].
    \end{multline}
    Therefore, 
    \begin{multline}
          \lim_{\substack{\vq k \to 0 \\z\to 0}} \left( [ \frac{p^2}{2m}, \Psi]_{\alpha\beta}^\Gamma +  [\frac{p^2}{2m}, \Psi]_{\beta \alpha}^{\gprime}\right) = \\  \frac{n_\alpha n_\beta}{N} \iint  d\bm \Gamma d\bm \gprime\, f_{\M,\alpha} (\vq p)f_{\M,\beta}(\vq p') \, g_{\eq,\alpha \beta} (|\vq r - \vq r'|)\,\left(\overline{\vq F}_{\alpha \beta}(\vq r- \vq r')\cdot \frac{\partial \Psi_\alpha(\bm \Gamma)}{\partial \vq p} \right) [i \overline{\mathcal{L}}_{\alpha \beta}(\bm \Gamma, \bm \gprime)]^{-1} \vq F_{\alpha \beta}(\vq r- \vq r') \cdot [\frac{\vq p}{m_\alpha} - \frac{\vq p'}{m_\beta}].
    \end{multline}
    The integral can be shown to vanish by recognizing that 
    \begin{equation}
        \vq F_{\alpha \beta}(\vq r-\vq r') \cdot [\frac{\vq p}{m_\alpha} - \frac{\vq p'}{m_\beta}] = -i \overline{\mathcal{L}}_{\alpha \beta} \, \phi_\textrm{C}(|\vq r- \vq r'|) ,
    \end{equation}
    where $\phi_\textrm{C}$ is the bare interaction potential. Therefore
    \begin{multline}
       \lim_{\substack{\vq k \to 0 \\z\to 0}} \left( [ \frac{p^2}{2m}, \Psi]_{\alpha\beta}^\Gamma +  [\frac{p^2}{2m}, \Psi]_{\beta \alpha}^{\gprime}\right)  = \\ -\frac{n_\alpha n_\beta}{N} \iint  d\bm \Gamma d\bm \gprime\, f_{\M,\alpha} (\vq p)f_{\M,\beta}(\vq p') \, g_{\eq,\alpha \beta} (|\vq r - \vq r'|)\,\left(\overline{\vq F}_{\alpha \beta}(\vq r- \vq r')\cdot \frac{\partial \Psi_\alpha(\bm \Gamma)}{\partial \vq p} \right) \phi_\textrm{C}(|\vq r- \vq r'|) .
    \end{multline}
    On eliminating the $\vq r'$ integral in favor of the relative position $\vq r - \vq r'$, one finds that the relative position integral vanishes by spherical symmetry. This completes the proof.

    \subsection{Reduction to the Boltzmann bracket integral\label{app:boltzmann}}
    Here, it is shown that the bracket integrals reduce to a Boltzmann-like form in the low density, $\vq k \to 0$, $z \to 0$ limits. Only the $\Gamma$ bracket integral will be shown in detail because $\gprime$ is treated identically. Starting from the definition
    \begin{gather}
        [ \chi, \Psi]_{\alpha\beta}^\Gamma(\vq k, t)=    -\frac{1}{N}\iint  d\bm \Gamma d \bm{\gprime}\, f_{\eq,\alpha\beta} \,  \left(e^{i \vq k \cdot \vq r}\,\overline{\vq F}_{\alpha \beta}\cdot \frac{\partial \Psi_\alpha}{\partial \vq p} \right)\cdot e^{i \overline{\mathcal{L}}_{\alpha \beta}t} \left(e^{-i \vq k \cdot \vq r}\,\vq F_{\alpha \beta} \cdot \frac{\partial \chi_\alpha}{\partial \vq p}\right),
    \end{gather}
    the limit $\vq k \to 0$ can be taken with no trouble. It is assumed, as is typical in Boltzmann kinetic theories, that $\chi$ and $\Psi$ are real and depend only on $\vq p$, and that there is no magnetic field in the collision operator. At low densities, $\overline{\vq F} \approx \vq F$. Rather than replacing $\overline{\vq F}$ with $\vq F$, we will actually make the reverse substitution so that the property $i \overline{\mathcal{L}}_{\alpha \beta} f_{\eq,\alpha \beta}=0$ is preserved. The low density limit of the entire expression will be taken later. We therefore have
     \begin{gather}
        [ \chi, \Psi]_{\alpha\beta}^\Gamma(t)=    -\frac{1}{N}\iint  d\bm \Gamma d \bm{\gprime} \, f_{\eq,\alpha \beta}  \left({\overline{\vq F}}_{\alpha \beta}\cdot \frac{\partial \Psi_\alpha}{\partial \vq p} \right)\cdot e^{i \overline{{\mathcal{L}}}_{\alpha \beta}t} \left(\overline{\vq F}_{\alpha \beta} \cdot \frac{\partial \chi_\alpha}{\partial \vq p}\right) 
    \end{gather}
    This is equal to 
    \begin{gather}
        [ \chi, \Psi]_{\alpha\beta}^\Gamma(t)=    -\frac{1}{N} \frac{\partial}{\partial t}\iint  d\bm \Gamma d \bm{\gprime} \, f_{\eq,\alpha \beta}  \left({\overline{\vq F}}_{\alpha \beta}\cdot \frac{\partial \Psi_\alpha}{\partial \vq p} \right)\cdot e^{i \overline{{\mathcal{L}}}_{\alpha \beta}t} \chi_\alpha(\vq p),
    \end{gather}
    which on utilizing $i \overline{\mathcal{L}}_{\alpha \beta} f_{\eq,\alpha \beta}=0$ and integrating by parts is
    \begin{equation}
        [ \chi, \Psi]_{\alpha\beta}^\Gamma(t)=    \frac{1}{N} \frac{\partial}{\partial t}\iint  d\bm \Gamma d \bm{\gprime} \,   \Psi_\alpha(\vq p) \cdot \overline{\vq F}_{\alpha \beta} \cdot \frac{\partial}{\partial \vq p}e^{i {\overline{\mathcal{L}}}_{\alpha \beta}t} \, f_{\eq,\alpha \beta}\, \chi_\alpha(\vq p).
    \end{equation}
    This is equal to
    \begin{equation}
        [ \chi, \Psi]_{\alpha\beta}^\Gamma(t)=    \frac{1}{N} \frac{\partial^2}{\partial t^2}\iint  d\bm \Gamma d \bm{\gprime} \,   \Psi_\alpha(\vq p) \cdot e^{i {\overline{\mathcal{L}}}_{\alpha \beta}t} \, f_{\eq,\alpha \beta}\, \chi_\alpha(\vq p),
    \end{equation}
    since all other gradients which drop down from the time derivative of the propagator are boundary terms which yield zero. The property $i \overline{\mathcal{L}}_{\alpha \beta} f_{\eq,\alpha \beta}=0$ is again applied to move the equilibrium weight to the front of the integrand. The low density limit is then taken ($f_{\eq,\alpha \beta}\to n_\alpha n_\beta f_{\M\alpha} f_{\M\beta}$, $\overline{\vq F} \to \vq F$, and $\overline{\mathcal{L}} \to \mathcal{L}$) to find
    \begin{equation}
        [ \chi, \Psi]_{\alpha\beta}^\Gamma(t)=    \frac{n_\alpha n_\beta}{N} \frac{\partial^2}{\partial t^2}\iint  d\bm \Gamma d \bm{\gprime} \, f_{\M\alpha}(\vq p) f_{\M\beta}(\vq p^\prime)   \Psi_\alpha(\vq p) \cdot  \chi_\alpha(\vq p(t)).
    \end{equation}
    Here, it is understood that the time-dependence stems from the two-particle propagator (without screening).

    The Laplace transform of this expression is
    \begin{equation}
        [ \chi, \Psi]_{\alpha\beta}^\Gamma(z)=    \frac{n_\alpha n_\beta}{N}z^2 \int_0^\infty dt e^{-zt}\iint  d\bm \Gamma d \bm{\gprime} \, f_{\M\alpha}(\vq p) f_{\M\beta}(\vq p^\prime)   \Psi_\alpha(\vq p) \cdot  [\chi_\alpha(\vq p(t)) - \chi_\alpha(\vq p)].
    \end{equation}
    From this point, manipulations are standard. We integrate out the center of mass position to yield a factor of $V$, and express the relative position in cylindrical coordinates defined by $d\bm \rho = d\xi bdb d\epsilon$ where $\xi$ is the axis defined to be in the direction of the initial relative velocity, $b$ is the radial coordinate (impact parameter), and $\epsilon$ the azimuthal angle. Note that $\chi_\alpha(\vq p(t)) - \chi_\alpha(\vq p)=0$ if no collision has occurred up to time $t$. For a collision to have occurred, it must be that $\xi \sim |\vq p/m_\alpha - \vq p'/m_\beta|t$. Making these replacements yields
    \begin{equation}
        [ \chi, \Psi]_{\alpha\beta}^\Gamma(z)=    \frac{n_\alpha n_\beta}{n}z^2 \int_0^\infty dt e^{-zt}\iiiint f_{\M\alpha}(\vq p) f_{\M\beta}(\vq p^\prime) \Psi_\alpha(\vq p) \cdot  [\chi_\alpha(\hat{\vq p}) - \chi_\alpha(\vq p)] \Bigl | \frac{\vq p}{m_\alpha} - \frac{\vq p^\prime}{m_\beta}\Bigr | t\, b\, db\, d\epsilon\, d\vq p d\vq p^\prime ,
    \end{equation}
    where $\hat{\vq p}$ denotes the momentum after a collision has been completed. Then, time integration may be performed trivially to yield the final result
    \begin{equation}
        [ \chi, \Psi]_{\alpha\beta}^\Gamma=    \frac{n_\alpha n_\beta}{n}\iiiint f_{\M\alpha}(\vq p) f_{\M\beta}(\vq p^\prime) \Psi_\alpha(\vq p) \cdot  [\chi_\alpha(\hat{\vq p}) - \chi_\alpha(\vq p)] g \,b\, db\, d\epsilon\, d\vq p d\vq p^\prime ,
    \end{equation}
    where $g \equiv |\vq p/m_\alpha - \vq p'/m_\beta|$ is the relative velocity. Up to an overall sign and density prefactor, which we have chosen as a convenient normalization, this is simply the first partial bracket integral usually defined in Boltzmann kinetic theories~\cite{ferziger-kaper}. The other bracket integral may be treated with identical manipulations.

    \section{Dimensionality reduction of various collision integrals\label{sec:reduced}}
    \subsection{Collision integral for VACF in an ultracold plasma\label{app:coll_ultracold}}
    Using $|010\rangle = \sqrt{2} \tilde{p}_z$ and $\langle 010|\Lambda^\Gamma(z)|010\rangle = \lim_{\vq k \to 0} [010,010]^\Gamma(\vq k, z)$, we have from Eq.~(\ref{eq:gam_fprop}) in the time domain that
    \begin{equation}
        \langle 010|\Lambda^\Gamma(t)|010\rangle = -\frac{n^2}{mk_\B TN}\iint  d\bm \Gamma d \bm{\gprime}\, f_{\M}( p) f_\M(p^\prime) g_{\eq}(|\vq r-\vq r^\prime|) \,  \overline{F}_z(\vq r - \vq r^\prime)    F_z (\vq r(t) - \vq r^\prime(t))
    \end{equation}
    where the time-dependence is understood to stem from the propagator $e^{i \overline{\mathcal{L}}(\bm \Gamma, \bm{\gprime})t}$. Recall that this means $\vq r(t)$ and $\vq r^\prime(t)$ can be evaluated by solving the Newton-Lorentz-equations of motion mediated by the potential of mean force, subject to the initial condition set by $d\bm \Gamma d\bm{\gprime}$. Since there is spherical symmetry
    \begin{equation}
        \langle 010|\Lambda^\Gamma(t)|010\rangle = -\frac{n^2}{3 mk_\B TN}\iint  d\bm \Gamma d \bm{\gprime}\, f_{\M}( p) f_\M(p^\prime) g_{\eq}(|\vq r-\vq r^\prime|) \,  \overline{\vq F}(\vq r - \vq r^\prime) \cdot   \vq F (\vq r(t) - \vq r^\prime(t)).
    \end{equation}
    To reduce the dimensionality of this integral, we first transform to relative and center of mass coordinates: 
    \begin{equation}
    \label{eq:relcom}
    \vq R \equiv \frac{1}{2} (\vq r + \vq r^\prime), \quad \quad \vq P = \vq p + \vq p^\prime, \quad \quad \bm \rho = \vq r - \vq r^\prime, \quad \quad \vq p_{\rho} = \frac{1}{2}(\vq p - \vq p^\prime),
\end{equation}
which define the center-of-mass position, center-of-mass momentum, relative position, and relative momentum respectively. Noting that $\bm \rho(t)$ depends only on $\bm \rho(0)$ and $\vq p_\rho(0)$ because Newton's equations of motion for the relative position is $\ddot{\rho}(t) = \frac{2}{m}\overline{\vq F}(\bm \rho(t))$, the resulting integrand is independent of $\vq R$ and depends only on $\vq P$ through the Maxwellians. Integrating both $\vq R$ and $\vq P$ out yields
\begin{equation}
          \langle 010|\Lambda^\Gamma(t)|010\rangle=    - \frac{n}{3mk_\B T} \iint  d\bm \rho \, d\vq p_\rho \,  f_{\M\mu}(p_\rho) g_{\eq}(\rho)   \overline{\vq F}(\bm \rho) \cdot  \vq F (\bm \rho(t)),
    \end{equation}
    where
    \begin{equation}
        f_{\M\mu}(p_\rho) = \left( 2\pi \mu k_\B T\right)^{-3/2} \exp(-p_\rho^2/2\mu k_\B T),
    \end{equation}
    is a Maxwellian in the reduced mass and relative momentum. The reduced mass here is $\mu = m/2$.

    To reduce further,  $\bm \rho$ is written in spherical coordinates with the polar axis in the $\hat{\vq z}$ direction and $\vq p_\rho$ in spherical coordinates with the polar axis in the initial $\hat{\bm \rho}(0)$ direction:
    \begin{equation}
    \bm \rho = \rho (\sin \theta_\rho \cos \phi_\rho \hat{\vq x}+ \sin \theta_\rho \sin \phi_\rho \hat{\vq y}+ \cos \theta_\rho \hat{\vq z}) \quad \mathrm{and} \quad  \vq p_{\rho} = p_\rho(\sin \theta \cos \phi \hat{\vq e}_1 + \sin \theta \sin \phi \hat{\vq e}_2 + \cos \theta \hat{\bm \rho}(0)),
\end{equation}
with the accompanying change from the Jacobian
\begin{equation}
    d \bm \rho d\vq p_{\rho} = \rho^2 p_{\rho}^2 \sin\theta_\rho \sin \theta d\rho d\theta_\rho d \phi_\rho  dp_{\rho} d\theta d\phi.
\end{equation}
The advantage of this coordinate system is that motion in a central force problem is confined to a 2D plane fixed by $\hat{\bm \rho}(0)$ and $\hat{\vq p}_\rho(0)$, and on that plane, the equations of motion are characterized entirely by $\rho(0), p_\rho(0)$, and $\theta(0)$. This means that we can write
\begin{equation}
    \bm \rho(t) = a(t) \hat{\bm \rho}(0) + b(t) [\hat{\vq p}_\rho(0) - (\hat{\vq p}_\rho(0)\cdot \hat{\bm \rho}(0)) \hat{\bm \rho}(0)]
\end{equation}
where $a(t)$ and $b(t)$ are functions of $\rho(0), p_\rho(0)$, and $\theta(0)$ only. Then with
\begin{equation}
     \overline{\vq F}(\bm \rho) \cdot  \vq F (\bm \rho(t)) = \overline{F}(\rho) F(\rho(t))  [\hat{\bm \rho}(0) \cdot \hat{\bm \rho}(t)] = \frac{a(t)}{\rho(t)} \overline{F}(\rho) F(\rho(t)),
\end{equation}
the only dependence of the integrand on $\theta_\rho$, $\phi_\rho$, and $\phi$ stem from the Jacobian. Integrating these out leads to a factor of $8\pi^2$, so
\begin{equation}
          \langle 010|\Lambda^\Gamma(t)|010\rangle=    - \frac{8\pi^2 n}{3mk_\B T}\iiint  d\rho dp_\rho d\theta \, f_{\M\mu}(p_\rho) g_{\eq}(\rho)   \rho^2 p_\rho^2 \sin \theta \,  \overline{\vq F}(\bm \rho) \cdot \vq F ( \bm \rho(t)).
    \end{equation}
    This is the result quoted in Sec.~\ref{sec:vacf_ultracold}. 
    Note that $\vq F(\rho(t))$ is the bare force evaluated along a trajectory generated by the mean force.

    \subsection{Collision integral for VACF in a strongly magnetized one-component plasma \label{app:bfield}}
    
    By definition, in the time domain
    \begin{equation}
         \Lambda_{01,01}^{(1)}(t)=    -\frac{n^2}{2mk_\B TN}\iint  d\bm \Gamma d \bm{\gprime}\, f_\M(p)f_\M(p^\prime) g_{\eq}(|\vq r - \vq r^\prime|)   (\overline{F}_x + i \overline{F}_y)(F_x(t) - i F_y(t)),
    \end{equation}
    where $F_x$ and $F_y$ are understood to be the $x$ and $y$ components of the force between the unprimed and primed particles, and the time-dependence stems from the two-particle Newton-Lorentz equations of motion. Transforming to relative and center of mass coordinates as defined in Eq.~(\ref{eq:relcom}), the former of which obeys the equation of motion
    \begin{equation}
        \frac{d\vq p_\rho(t)}{dt} = \overline{\vq F}(\bm \rho(t)) + \frac{q}{m}\vq p_\rho(t) \times \vq B.
    \end{equation}
    The integrand is therefore completely independent of the center of mass coordinates. Integrating them out yields
    \begin{equation}
         \Lambda_{01,01}^{(1)}(t)=    -\frac{n}{2mk_\B T}\iint d\bm \rho d\vq p_\rho\, f_{\M\mu}(p_\rho) g_{\eq}(\rho)   (\overline{F}_x + i \overline{F}_y)(F_x(t) - i F_y(t)).
    \end{equation}
    By definition of the mean force, this is also
    \begin{equation}
         \Lambda_{01,01}^{(1)}(t)=    -\frac{n}{2m}\iint d\bm \rho d\vq p_\rho\, f_{\M\mu}(p_\rho) g^\prime_{\eq}(\rho)   \left[\left(\frac{\rho_x}{\rho} + i \frac{\rho_y}{\rho}\right)(F_x(t) - i F_y(t))\right].
    \end{equation}
    This integral is evaluated numerically using a Monte Carlo algorithm where $\vq p_\rho$ is sampled from a Maxwellian distribution and $\bm \rho$ from the $\rho^2 g'_{\eq}(\rho) \sin \theta_\rho$ weight. It is actually possible to eliminate one additional dimension from this integral ($\phi_\rho$), but the 6D form here is straightforward to evaluate.

    \subsection{Bracket integrals in the Sonine-spherical harmonic basis for an isotropic system \label{sec:app-cond}}
    This section presents the lowest order bracket integrals in the Sonine-spherical harmonic basis for an isotropic system. These are needed for the order $n_{\mathrm{max}}=1$ calculation of the velocity autocorrelation function in Sec.~\ref{sec:vacf_ultracold} and dynamic electrical conductivity in Sec.~\ref{sec:dynamic-cond}. The presence of an additional species (necessary for conductivity) offers no real complication, so the reduction follows an identical procedure to that of the lowest order, single-species case in Appendix~\ref{app:coll_ultracold}. For the sake of generality, we present results for two arbitrary (not necessarily distinct) species, $\alpha$ and $\beta$. The reduced mass is $\mu \equiv m_\alpha m_\beta/(m_\alpha + m_\beta)$ and total mass $M=m_\alpha + m_\beta$. For shorthand, it is convenient to introduce the quantity
    \begin{equation}
        \vq G(\vq p, \vq F) \equiv (5\mu k_\B T - p^2) \vq F - 2 (\vq p \cdot \vq F) \vq p.
    \end{equation}
    Furthermore, it is to be understood in the following that $\vq F \equiv \vq F_{\alpha \beta}(\vq r- \vq r')$ and likewise for $\overline{\vq F}$.
    
    The bracket integral results are listed below:
    \begin{equation}
        [010, 010]_{\alpha \beta}^\Gamma(t) = - \frac{8\pi^2 n_\alpha n_\beta}{3m_\alpha nk_\B T} \iiint d\rho dp_\rho d(\cos\theta) f_{\M\mu}(p_\rho) g_{\eq,\alpha \beta}(\rho) \rho^2 p_\rho^2 \, \overline{\vq F} \cdot \vq F(t)
    \end{equation}
    \begin{equation}
        [010,110]_{\alpha \beta}^\Gamma(t) = - \frac{4\sqrt{10}\pi^2 n_\alpha n_\beta}{15nm_\alpha^2(k_\B T)^2 } \iiint d\rho dp_\rho d(\cos\theta) f_{\M\mu}(p_\rho) g_{\eq,\alpha \beta}(\rho)\rho^2 p_\rho^2 \, \vq G(\vq p_\rho, \overline{\vq F})\cdot \vq F(t) 
    \end{equation}
    \begin{equation}
        [110,010]_{\alpha \beta}^\Gamma(t) = - \frac{4\sqrt{10}\pi^2 n_\alpha n_\beta}{15nm_\alpha^2(k_\B T)^2 } \iiint d\rho dp_\rho d(\cos\theta) f_{\M\mu}(p_\rho) g_{\eq,\alpha \beta}(\rho)\rho^2 p_\rho^2 \, \overline{\vq F} \cdot \vq G(\vq p_\rho(t), \vq F(t)) 
    \end{equation}
   \begin{multline}
        [110,110]_{\alpha \beta}^\Gamma(t) = - \frac{4\pi^2 n_\alpha n_\beta}{15nm_\alpha^3(k_\B T)^3  }\iiint d\rho dp_\rho d(\cos\theta) f_{\M\mu}(p_\rho) g_{\eq,\alpha \beta}(\rho)\rho^2 p_\rho^2 \, \Biggl[\vq G(\vq p_\rho, \overline{\vq F}) \cdot \vq G(\vq p_\rho(t), \vq F(t)) \\ + \frac{m_\alpha^2 k_\B T}{M} \Biggl( \left( \frac{30m_\alpha^2 k_\B T}{M} + 8 \vq p_\rho \cdot \vq p_\rho(t)\right) \overline{\vq F} \cdot \vq F(t) + 28 (\overline{\vq F} \cdot \vq p_\rho)(\vq F(t) \cdot \vq p_\rho(t)) + 8(\overline{\vq F} \cdot \vq p_\rho(t))(\vq F(t) \cdot \vq p_\rho)\Biggr)\Biggr]
    \end{multline}
   \begin{multline}
        [110,110]_{\alpha \beta}^{\gprime}(t) = + \frac{4\pi^2 n_\alpha n_\beta}{15n(m_\alpha m_\beta)^{3/2}(k_\B T)^3  }\iiint d\rho dp_\rho d(\cos\theta) f_{\M\mu}(p_\rho) g_{\eq,\alpha \beta}(\rho)\rho^2 p_\rho^2 \, \Biggl[\vq G(\vq p_\rho, \overline{\vq F}) \cdot \vq G(\vq p_\rho(t), \vq F(t)) \\ + 30 (\mu k_B T)^2 \overline{\vq F} \cdot \vq F(t) - \mu k_B T \Biggl( 8 (\vq p_\rho \cdot \vq p_\rho(t)) (\overline{\vq F} \cdot \vq F(t)) + 28 (\overline{\vq F} \cdot \vq p_\rho)(\vq F(t) \cdot \vq p_\rho(t)) + 8(\overline{\vq F} \cdot \vq p_\rho(t))(\vq F(t) \cdot \vq p_\rho)\Biggr)\Biggr]
    \end{multline}
\end{widetext}
\bibliography{apssamp}% Produces the bibliography via BibTeX.

\end{document}